\RequirePackage{fix-cm}
\documentclass[fleqn,usenatbib]{mnras}

\usepackage{newtxtext,newtxmath}

\usepackage[T1]{fontenc}

\DeclareRobustCommand{\VAN}[3]{#2}
\let\VANthebibliography\thebibliography
\def\thebibliography{\DeclareRobustCommand{\VAN}[3]{##3}\VANthebibliography}

\usepackage{graphicx}	
\usepackage{amsmath}	
\usepackage{multicol}
\usepackage{verbatim}
\usepackage{natbib}

\title[Semi-RMHD equations in PLUTO]{An implementation of the Semi-RMHD equations in the PLUTO code}

\author[S. Yeole et al.]{
Saurabh Yeole,$^{1}$\thanks{E-mail: saurabh.yeole@iucaa.in}
Dipanjan Mukherjee,$^{1}$ 
Andrea Mignone,$^{2}$
Gianluigi Bodo,$^{3}$ and Ameya Uday Nagdeo$^{4}$ 
\\
$^{1}$ Inter-University Centre for Astronomy $\&$ Astrophysics, Post Bag 4, Ganeshkhind, Pune 411007, India\\
$^{2}$ Dipartimento di Fisica, Universit\`a degli Studi di Torino, Via Pietro Giuria 1, I-10125 Torino, Italy\\
$^{3}$ INAF, Osservatorio Astrofisico di Torino, Strada Osservatorio 20, I-10025 Pino Torinese, Italy\\
$^{4}$ Indian Institute Of Astrophysics, 2nd Block, Koramangala, Bangalore 560034, India
}

\date{Accepted XXX. Received YYY; in original form ZZZ}

\pubyear{\the\year{}}

\begin{document}
\label{firstpage}
\pagerange{\pageref{firstpage}--\pageref{lastpage}}
\maketitle

\begin{abstract}
We present an implementation of the semi-relativistic magnetohydrodynamic (Semi-RMHD) equations in the PLUTO code for simulating dynamics of plasmas with relativistic Alfvén speeds but non-relativistic bulk and sound speeds. We implement HLL and a novel HLLC Riemann solver for Semi-RMHD, and derive the HLLC intermediate states for both non-zero and vanishing normal magnetic field. The numerical implementation is validated through a series of 1D and 2D tests, with comparisons against the magnetohydrodynamic (MHD) and relativistic magnetohydrodynamic (RMHD) formulations in PLUTO. A wide parameter study of the Alfvén wave test and the Fast and Slow wave test demonstrates that Semi-RMHD solutions approach RMHD solutions in the high Alfvén speed regime, while remaining closer to MHD solutions at low Alfvén speeds. The new HLLC solver reduces numerical diffusion relative to the HLL solver. The 2D cylindrical blast wave tests show that Semi-RMHD provides solutions closer to RMHD than MHD, while requiring less computational time in the cases considered. We also investigate the Boris simplification of the Semi-RMHD equations and compare its results with Semi-RMHD through 1D tests.  We find that the Boris simplification can produce significant deviations from RMHD in pressure, density and normal velocity profiles compared to the full Semi-RMHD formulation in the high Alfvén-speed regime. Additionally, we also present results using an artificially reduced speed of light ($c_r < 1$) for the Semi-RMHD formulation.  
\end{abstract}




\section{Introduction}

Semi-relativistic magnetohydrodynamics (hereafter Semi-RMHD) combines a non-relativistic treatment of fluid dynamics with a fully relativistic treatment of electrodynamics. This formulation is particularly suitable for high magnetization regions in which the MHD Alfv\'en speed $V_{A}$ is relativistic while the bulk speed $v$ and sound speed $a$ are non-relativistic. In MHD simulations, the presence of highly magnetized, low-density regions can result in excessively large $V_{A}$, leading to inaccurate temporal evolution of physical variables and imposing severe restrictions on the timestep through the CFL condition. This can significantly increase the computational cost of simulations. Semi-RMHD provides a relatively accurate description of the plasma dynamics in such regions while limiting the maximum characteristic wave speeds, thereby allowing larger time steps and reducing computational costs.

This was first investigated  by \cite{boris1970physically}, who showed how the inclusion of the displacement current  limits the wave speeds of the modified equations to the speed of light, in the plasma frame. \cite{boris1970physically} extended this  further by introducing a framework for incorporating a reduced speed of light approximation, in turn modifying the maximum wave speeds and thus accelerating the explicit numerical schemes. Subsequent publications following this work refer to it as Boris corrections. 

The Semi-RMHD formulation, including the Boris corrections for reduced speed of light was later investigated in greater detail by \citet[hereafter GG02]{Gombosi_2002}. The authors calculated the wave speeds for the  Semi-RMHD equations. Additionally, they  also investigated the simplification of the Semi-RMHD equations suggested by \cite{boris1970physically} (called the Boris Simplification) and the reduced Lorentz force method. GG02 demonstrated several tests using the three methods, compared and tabulated the results for the same. 

Semi-RMHD equations or Boris simplification of the equations along with Boris corrections have been widely used in several astrophysical applications such as space weather modelling \citep{lyon2004,Toth_2012}, solar physics \citep{rempel2017,piyali2020} and accretion disks \citep{Miller2000,Parkin2014}. Several codes have incorporated these equations. To model the global magnetosphere of earth in
the SWMF (Space Weather Modelling Framework), the Block Adaptive Tree Solar-wind-type Roe Upwind Scheme (BAT-SRUS) global magnetohydrodynamic (MHD) model (\cite{Powell1999},GG02) uses the Semi-RMHD equations. The BATSRUS code has been widely used in literature to model Earth's magnetosphere and other planetary magnetospheres. \cite{rempel2017} incorporated semirelativistic corrections to the MHD equations in the radiative MHD code MURaM using an extra force term in the RHS of momentum equations, by modifying the wave speeds and using an artificially reduced speed of light. The semirelativistic corrections implemented in the PENCIL code by \cite{piyali2020} were similar to \cite{rempel2017} but with certain modifications. \cite{matsumoto2019} derived an HLLD solver for the Boris simplification method of Semi-RMHD equations and performed several tests on it. 

This work aims to quantify the accuracy of the solutions using Semi-RMHD equations and its Boris simplification by comparing them to the solutions using the PLUTO code's RMHD \citep{plutopaper} framework in the relevant parameter space. This work also aims to reduce the numerical diffusion of the solutions using Semi-RMHD equations by introducing a new HLLC Riemann solver in PLUTO. Furthermore, we perform a series of tests to understand the validity of these methods currently used to deal with relativistic $V_{A}$. In this work, we mostly follow GG02 to investigate the Semi-RMHD equations and various other methods used to simplify and solve them. We have developed and tested an HLL Riemann solver \citep{harten1983upstream} for Semi-RMHD equations with reduced speed of light in PLUTO. Additionally, we have derived, developed and tested a new HLLC Riemann solver for the Semi-RMHD equations with the reduced speed of light in PLUTO. 

The Semi-RMHD equations with reduced speed of light are described in Section \ref{semirmhd_solver}. Derivation of the HLLC solver is described in Appendix \ref{hllc_solver}. Boris Simplification method is described in Section \ref{boris_simpl} and we only use an HLL solver for this method. GG02 did not find favourable results for the reduced Lorentz force method and it has not been used widely in literature. Thus, we do not investigate this method. Several tests performed to compare all the methods and the new solvers are given in Section \ref{tests}.  

\section{Semi-RMHD equations}\label{semirmhd_solver}
Let the density of the fluid, velocity vector of the fluid, momentum vector of the fluid, lab frame magnetic field vector, lab frame electric field vector, gas pressure, energy, total pressure, ratio of specific heats and the true speed of light be denoted by $\rho$, $\mathbf{v}$, $\mathbf{m}$, $\mathbf{B}$, $\mathbf{E}$, $P$, $e$, $P_{\rm tot}$, $\Gamma$ and $c$ respectively. The Semi-RMHD equations were derived by \cite{Gombosi_2002} in SI units. We rewrite the equations in cgs units.

\textit{Semi-RMHD equations in conservative form:} \begin{equation}\label{conserv_eqn}
    \frac{\partial \mathbf{U}}{\partial t} + \nabla \cdot \mathbf{F(U)} = 0 
\end{equation}

where 

\begin{equation}\label{U}
    \mathbf{U} = 
    \begin{pmatrix}
        \rho\\[0.6em]
        \rho \mathbf{v} + \frac{1}{4\pi c} \mathbf{(E \times B)}  \\[0.6em]
        \mathbf{B}\\[0.6em]
        \frac{1}{2} \rho v^{2} + \frac{P}{\Gamma - 1} + \frac{1}{8\pi} \left(B^{2} + E^{2} \right) 
    \end{pmatrix}
\end{equation}
and
\begin{equation}\label{FU}
    \mathbf{F(U)} = 
    \begin{pmatrix}
        \rho \mathbf{v}\\[0.6em]
        \rho \mathbf{v} \mathbf{v} + \left(P + \frac{1}{8\pi} \left(B^{2} + E^{2} \right) \right) \mathbf{I} - \frac{1}{4\pi} \mathbf{B B} - \frac{1}{4\pi} \mathbf{E E} \\[0.6em]
        \mathbf{v}\mathbf{B} - \mathbf{B}\mathbf{v}\\[0.6em]
        \left(\frac{1}{2} \rho v^{2} + \frac{\Gamma P}{\Gamma - 1} \right) \mathbf{v} + \frac{c}{4\pi} \mathbf{(E \times B)} 
    \end{pmatrix}^{T}.
\end{equation}
In the ideal MHD limit, assuming infinite conductivity and zero electric field in the plasma frame,
\begin{equation}\label{inf_conduc_eqn}
    \mathbf{E} = - \frac{\mathbf{v}}{c} \times \mathbf{B}.
\end{equation} 
This system is further completed by the divergence constraint equation
\begin{equation}\label{div_const_eqn} 
    \nabla \cdot \mathbf{B} = 0
\end{equation}
and the equation of state (EOS). Semi-RMHD equations modify the MHD equations by including the electric force term in the momentum equation and the displacement current in Ampere's law. Thus, the Semi-RMHD momentum and energy densities in eq.~(\ref{U}) account for the additional contributions of the Poynting momentum and electric field energy to their respective MHD counterparts. Similarly, the Semi-RMHD momentum flux incorporates electric-field contributions into the MHD momentum flux as given in eq.~(\ref{FU}). Thus, equations \ref{conserv_eqn}, \ref{inf_conduc_eqn}, \ref{div_const_eqn} and equation of state (EOS) form a closed set of Semi-RMHD equations.

Defining the conserved momentum density as
\begin{equation}\label{mom_cgs}
    \mathbf{m} = \rho \mathbf{v} + \frac{1}{4\pi c} \mathbf{(E \times B)}
\end{equation}
and energy density as
\begin{equation}\label{energy_cgs}
    e = \frac{1}{2} \rho v^{2} + \frac{P}{\Gamma - 1} + \frac{1}{8\pi} \left(B^{2} +  E^{2} \right).
\end{equation}
Total pressure can be written in the following way after rearranging the normal momentum flux terms,
\begin{equation}
    P_{\rm tot} = P + \frac{1}{8\pi} \left(B^{2} - E^{2} \right).
\end{equation}
Thus, $\mathbf{U}$ and $\mathbf{F(U)}$ from eq.~ (\ref{conserv_eqn}) can also be written in the following form  
\begin{equation}\label{U_new}
    \mathbf{U} = (\rho, \mathbf{m}, \mathbf{B}, e)
\end{equation}

\begin{equation}\label{FU_new}
    \mathbf{F(U)} = 
    \begin{pmatrix}
        \rho \mathbf{v}\\[0.6em]
         \mathbf{v}\mathbf{m} + P_{\rm tot} \mathbf{I} - \frac{1}{4\pi} \mathbf{B B} \left(1 - \frac{v^{2}}{c^{2}}\right) - \frac{1}{4 \pi c^{2}} (\mathbf{v}\cdot\mathbf{B})\mathbf{B} \mathbf{v} \\[0.6em]
        \mathbf{v}\mathbf{B} - \mathbf{B}\mathbf{v}\\[0.6em]
        (e + P_{\rm tot})\mathbf{v} -  \frac{1}{4\pi}(\mathbf{v}\cdot\mathbf{B})\mathbf{B} 
    \end{pmatrix}^{T}.
\end{equation}

Finally, the Semi-RMHD equations are rewritten in dimensionless form in Appendix \ref{dimensionless_semirmhd} by normalizing $\rho$, $\mathbf{v}$, $\mathbf{B}$ and $P$ using $\rho_{0}$, $c$, $\sqrt{4\pi\rho_0 c^2}$ and $\rho_0 c^2$ respectively. We introduce a new symbol $c_r$ called the reduced speed of light here, which is expressed in units of $c$. Additionally, we introduce a source term on the right-hand side (RHS) to ensure that the steady state solutions are independent of the value of $c_r$. The Semi-RMHD equations in dimensionless form are
\begin{equation}\label{conserv_eqn_dimensionless}
    \frac{\partial \mathbf{U}}{\partial t} + \nabla \cdot \mathbf{F(U)} = \mathbf{Q} 
\end{equation}
where
$\mathbf{U}$ and $\mathbf{F(U)}$ from eq.~(\ref{U_new}) and eq.~(\ref{FU_new}) are converted to dimensionless units and 
\begin{equation}\label{source_term}
    \mathbf{Q} = \left(0,\left(1 - \frac{1}{c_r^2}\right) \mathbf{E}(\mathbf{\nabla \cdot E}),\mathbf{0},0\right).
\end{equation}
 We can see that as the reduced speed of light tends to the true speed of light ($c_r \to 1$), the source term eq.~(\ref{source_term}) goes to zero. The equations with all the variables in dimensionless units are written in detail in Appendix \ref{dimensionless_semirmhd}. Thus, in this work, we will be solving the following Semi-RMHD eq.~(\ref{conserv_eqn_dimensionless}) (with eq.~(\ref{inf_conduc_eqn}), eq.~(\ref{U_new}) and  eq.~(\ref{FU_new}) in dimensionless units),  
 and eq.~(\ref{div_const_eqn}) with the ideal gas EOS. All the equations after this subsection have been written in dimensionless units.

\textit{Conservative to Primitive transformations:} The recovery of primitive variables from their conservative equations can be performed analytically for the  Semi-RMHD equations, unlike their RMHD counterparts. Density and the magnetic field are obtained directly from the conserved variables. Velocity is computed by inverting eq.~(\ref{eq.momentum}) (i.e. dimensionless eq.~\ref{mom_cgs}) as:
\begin{align}
     \mathbf{v} &= \frac{1}{\rho} \left\lbrack \mathbf{I} + \frac{V_A^2}{c_r^2} \left(\mathbf{I} - \mathbf{b}\mathbf{b}  \right)   \right\rbrack^{-1} \cdot \mathbf{m} = \frac{\gamma^{2}_{A}}{\rho} \left(\mathbf{m} + \frac{(\mathbf{m}\cdot\mathbf{B}) \mathbf{B}}{\rho c_r^2} \right) \label{eq.contoprim_mom}
\end{align}
where
\begin{equation*}
    \mathbf{b} = \frac{\mathbf{B}}{|\mathbf{B}|} \text{,  }
    \gamma^{2}_{A}=\frac{1}{1+\frac{V^{2}_{A}}{c_r^2}} \text{  and  } V^{2}_{A}=\frac{B^{2}}{\rho}. 
\end{equation*}
Eq.~(\ref{eq.contoprim_mom}) uses the matrix inversion \citep{Gombosi_2002,rempel2017}:
\begin{equation}
         \left\lbrack \mathbf{I} + \frac{V_A^2}{c_r^2} \left(\mathbf{I} - \mathbf{b}\mathbf{b} \right)   \right\rbrack^{-1} = \gamma_A^2 \left\lbrack \mathbf{I} + \frac{V_A^2}{c_r^2 } \mathbf{b}\mathbf{b} \right\rbrack. \label{eq.contoprim_matrixinv}
\end{equation}
Although a different form of the above has been used in other works \citep{piyali2020}, we found the above result to be analytically accurate.
Gas pressure can be calculated from the conserved variable total energy ($e$), by inverting eq.~(\ref{energy_cgs})(or its dimensionless equivalent  eq.(~\ref{energy_eqn})).

\subsection{Wave speed estimates}
The speeds of the different waves supported by the Semi-RMHD equations were calculated by \cite{Gombosi_2002}, using the primitive formulation of the Semi-RMHD equations. We refer the reader to section 3 of \cite{Gombosi_2002} for detailed discussions on the properties of the different waves. In the above calculations, the authors had ignored the term $(1/c^2)\mathbf{v}(\mathbf{\nabla \cdot E})$ from the Semi-RMHD  momentum \citep[eq.~34 of][]{Gombosi_2002}. This is equivalent to using the conservative Semi-RMHD eq.~(\ref{conserv_eqn_dimensionless}) with a modified source term (instead of eq.~(\ref{source_term})):
\begin{equation}\label{mod_source_term}
    \mathbf{Q_{g}} = \left(0, \left( - \frac{1}{c_r^2}\right) \mathbf{E}(\mathbf{\nabla \cdot E}) ,\mathbf{0},0 \right).
\end{equation}
This term was dropped by \cite{Gombosi_2002} as its contribution is $(v/c)^2$ smaller relative to the $\nabla \times \mathbf{B}$ term, and neglecting it makes the eigenvalue problem analytically more tractable. However, when $c_r$ has an artificially reduced value, $(v/c_r)^2$ may not be negligible and this approximation is invalid. We have summarised in Appendix~\ref{semirmhd_wave_speeds} the various  wave speeds derived by \cite{Gombosi_2002} in  dimensionless units.

\subsection{Riemann solver}
In this work, we test the performance of the Semi-RMHD equations with two Riemann Solvers: i) the traditional HLL solver, 
\cite{harten1983upstream};  ii) a newly developed HLLC Riemann solver for the Semi-RMHD equations, as illustrated below. 

\subsubsection{HLLC solver}
In this work, we present the HLLC Riemann solver for the Semi-RMHD equations with the reduced speed of light. This has been implemented and tested in the PLUTO MHD code \citep{plutopaper}. The derivation closely follows the method outlined in \citet{mignone_bodo_2006} for a fully relativistic magnetohydrodynamic system, and is described in detail in Appendix \ref{hllc_solver}.  The additional contact wave in the HLLC solver relative to the HLL, results in lower numerical diffusion. While calculating the intermediate state variables at the interface,  the HLLC solver considers both the cases of non-zero normal component ($B_x \neq 0$) of the magnetic field and  $B_x = 0$, respectively. 

\subsubsection{Wave speed prescription}
For both HLL and HLLC solver, the leftmost wave speed ($S_{L}$) and the rightmost wave speeds ($S_R$) at an interface are selected in the following way \citep{davis_1988} 
\begin{equation}
    S_L = \min(\lambda_{f-,L}\quad,\lambda_{f-,R})
\end{equation}
and 
\begin{equation}
    S_R = \max(\lambda_{f+,L}\quad,\lambda_{f+,R}),    
\end{equation}
where the approximate fast magnetosonic wave speeds from eq.~(\ref{fast_eqn}) are used respectively. For the HLLC solver, the contact wave speed is the normal velocity i.e. $S^\ast = v_{x}^\ast$. 

While solving the  Semi-RMHD equations from eq.~(\ref{conserv_eqn_dimensionless}), the original source term described in eq.~(\ref{source_term}) is implemented, rather than the modified form (see eq.~(\ref{mod_source_term})) used for analytically deriving the eigenvalues.  Using the original source term yields favorable results as outlined in a test performed in Appendix \ref{wave_speed_tests}. 

\section{Boris Simplification}\label{boris_simpl}

The Boris simplification proposed by \cite{Gombosi_2002} approximates the Semi-RMHD equations by neglecting the off-diagonal magnetic contribution to the momentum density ($-(1/c_r^2)\mathbf{(v \cdot B)B}$ term from eq.~\ref{eq.momentum}), along with the electric-field contributions to the energy density and momentum flux. In essence, it modifies the MHD momentum density by incorporating the $B^2 \mathbf{v}$ contribution from the Poynting momentum, thereby introducing additional inertia into the fluid momentum. The fluxes remain identical to those of classical MHD. Consequently, the steady-state solutions of the Boris-simplified system are identical to those of MHD, while the reduced wave speeds, resulting from the introduction of an artificially reduced speed of light $c_r$, accelerate numerical convergence towards these steady states.

\subsection{Final equations}
The final dimensionless equations with the reduced speed of light in 3D are written as 

\begin{equation}
    \frac{\partial \mathbf{U}}{\partial t} + \sum_k \frac{\partial \mathbf{F^{k}(U)}}{\partial x^{k}} = 0, 
\end{equation}
 where
\begin{equation}
    \mathbf{U} =(\rho,m_{x},m_{y},m_{z},B_{x},B_{y},B_{z},e)
\end{equation}    
is the vector of conservative variables and $F^{k}$ are the fluxes along the $x^{k} \equiv \{x,y,z\}$ directions. 
\begin{equation}
    F^{x}(U) = 
    \begin{pmatrix}
        \rho v_{x}\\[0.6em]
        \rho v_{x}^2 + P_{\rm tot} - B_{x}^{2} \\[0.6em]
        \rho v_{y} v_{x} - B_{x} B_{y} \\[0.6em]
        \rho v_{z} v_{x} - B_{x} B_{z} \\[0.6em]
        0 \\[0.6em]
        v_{x} B_{y} - B_{x} v_{y}\\[0.6em]
        v_{x} B_{z} - B_{x} v_{z}\\[0.6em]
        (e + P_{\rm tot})v_{x} -(\mathbf{v}\cdot\mathbf{B})B_{x} 
    \end{pmatrix}    
\end{equation}
and similar expressions hold for $F^{y}(U)$ and $F^{z}(U)$ by cyclic permutations of the indices. Here 
\begin{equation}
    \mathbf{m} = \rho \mathbf{v} + \frac{1}{c_r^2} (B^{2}\mathbf{v}),    
\end{equation}
\begin{equation}
    P_{\rm tot} = P + \frac{1}{2} \left(B^{2}  \right),    
\end{equation}
\begin{equation}
    e = \frac{1}{2} \rho v^{2} + \frac{P}{\Gamma - 1} + \frac{1}{2} \left(B^{2} \right).
\end{equation}

\subsection{Wave speed estimates}
\cite{boris1970physically} made estimates of eigenvalues for these equations in the plasma frame. Since, we are using an HLL solver for this method, we write the slow and fast wave speeds in the lab frame as follows 

\begin{equation}\label{slow_boris_eqn}
\lambda_{bs+,bs-} \approx v_x \pm \gamma_A\sqrt{\frac{ a^2 + V_A^2 - \sqrt{(a^2 + V_A^2)^2 - 4 a^2 V_{A,x}^2}}{2}}
\end{equation}

\begin{equation}\label{fast_boris_eqn}
\lambda_{bf+,bf-} \approx v_x \pm \gamma_A\sqrt{\frac{ a^2 + V_A^2 + \sqrt{(a^2 + V_A^2)^2 - 4 a^2 V_{A,x}^2}}{2}}
\end{equation}
where the definitions of terms are similar to the terms given in the  Semi-RMHD equations. We select the leftmost and rightmost wave speeds at the interface according to \citep{davis_1988}

\begin{equation}
    S_L = \min(\lambda_{bf-,L}\quad,\lambda_{bf-,R})
\end{equation}
and 
\begin{equation}
    S_R = \max(\lambda_{bf+,L}\quad,\lambda_{bf+,R}),    
\end{equation}

\section{Numerical Tests}\label{tests} 

In this section, we present numerical tests to compare the new  Semi-RMHD solver ($c_r=1$) in PLUTO with MHD and RMHD solutions, respectively, to understand the range of validity of the  Semi-RMHD solutions. Since  Semi-RMHD equations are constructed to be valid for relativistic Alfv\'en speeds and non-relativistic fluid velocities and sound speeds, most of the tests will have $V_A > 0.1$ (MHD Alfv\'en speed), $v\leq0.1$ (fluid velocity) and $a\leq0.1$ (sound speed). 
The Boris Simplification method ($c_r=1$) with an HLL solver has also been compared with the other solutions. Additionally, tests have been performed for both Semi-RMHD and Boris Simplification method for an artificially reduced speed of light. We also present comparison of the new HLLC solver for the  Semi-RMHD equations with the HLL solver in some cases. Some tests are performed exclusively using the Semi-RMHD HLLC solver to further assess its numerical performance. 

\subsection{1D general tests}\label{1d_general_tests}

 In this subsection, both the Alfv\'en wave and Fast and Slow wave tests are performed for $400$ cases primarily to compare Semi-RMHD equations with the MHD and RMHD equations in the relevant broad ranges of $V_{A}$, $a$ and $v$. The Fast and Slow wave test also helps in establishing the clear advantage of the  Semi-RMHD equations over the Boris-simplified equations. Additionally, we perform the static equilibrium test to demonstrate the numerical diffusion shown by the different kinds of equations and also by the HLL and HLLC solvers. All the tests in this subsection have been performed with LINEAR reconstruction and RK2 timestepping. VANLEER limiter is used for all the variables. CFL used for these tests is $0.5$. The initial conditions for all the tests are described in Table \ref{alfven_table}. In Table \ref{alfven_table}, $L$ and $R$ denote the states to the left and right of the initial discontinuity, respectively.

\begin{table}
\caption{Initial conditions for three 1D general tests - Alfv\'en wave (A), Fast and Slow wave (F) and Static equilibrium (S) tests are noted here.}
\label{alfven_table}
\begin{center}
\begin{tabular}{|c|c|c|c|c|c|c|c|c|}
\hline
 Test & $\rho$ & $P$ & $v_x$ & $v_y$ & $v_z$ & $B_x$ & $B_y$ & $B_z$ \\ 
 \hline\hline
A-L & $1$ & $a^2/\Gamma$ & $v_x$ & $0$ & $0.01$ & $V_A/\sqrt{2}$ & $V_A/\sqrt{2}$ & $0$  \\
A-R & $1$ & $a^2/\Gamma$ & $v_x$ & $0$ & $-0.01$ & $V_A/\sqrt{2}$ & $V_A/\sqrt{2}$ & $0$ \\
\hline
F-L & $1$ & $a^2/\Gamma$ & $v_{x,L}$ & $0$ & $0$ & $V_A/\sqrt{2}$ & $V_A/\sqrt{2}$ & $0$  \\
F-R & $1$ & $a^2/\Gamma$ & $v_{x,R}$ & $0$ & $0$ & $V_A/\sqrt{2}$ & $V_A/\sqrt{2}$ & $0$ \\
\hline
S-L & $1$ & $4.1$ & $0$ & $0$ & $0$ & $0$ & $40$ & $0$  \\
S-R & $1$ & $0.095$ & $0$ & $0$ & $0$ & $0$ & $40.1$ & $0$ \\
 \hline\hline
\end{tabular}
\end{center}
\end{table}

\subsubsection{Alfv\'en wave (A)}\label{sec.Alfven}

The test setup is similar to the Alfv\'en wave test by \cite{Gombosi_2002}. The domain $-400 < x < 400$ is divided into $800$ cells with outflow boundary conditions at both ends. The adiabatic index is set to $\Gamma = 2$ and sound speed to $a=0.1$. Initial conditions are noted in Table \ref{alfven_table}. An initial discontinuity created in the tangential velocity $v_z$ excites Alfv\'en waves travelling in opposite directions. 
$v_x$ and Alfv\'en speed $V_{A}$ (both $B_{x}$ and $B_{y}$) are varied for different tests. The Alfv\'en wave speed verification and comparisons are discussed in Appendix \ref{wave_speed_tests}. In this subsection, we initially present a single case to demonstrate the test, and then compare the results for $400$ different tests. Following are the results : 
\begin{enumerate}
    \item \emph{Fiducial case} : \ $v_x=0.1, \quad V_A = 0.5$

\begin{figure*}
\begin{multicols}{2}
    \includegraphics[width=0.9\linewidth]{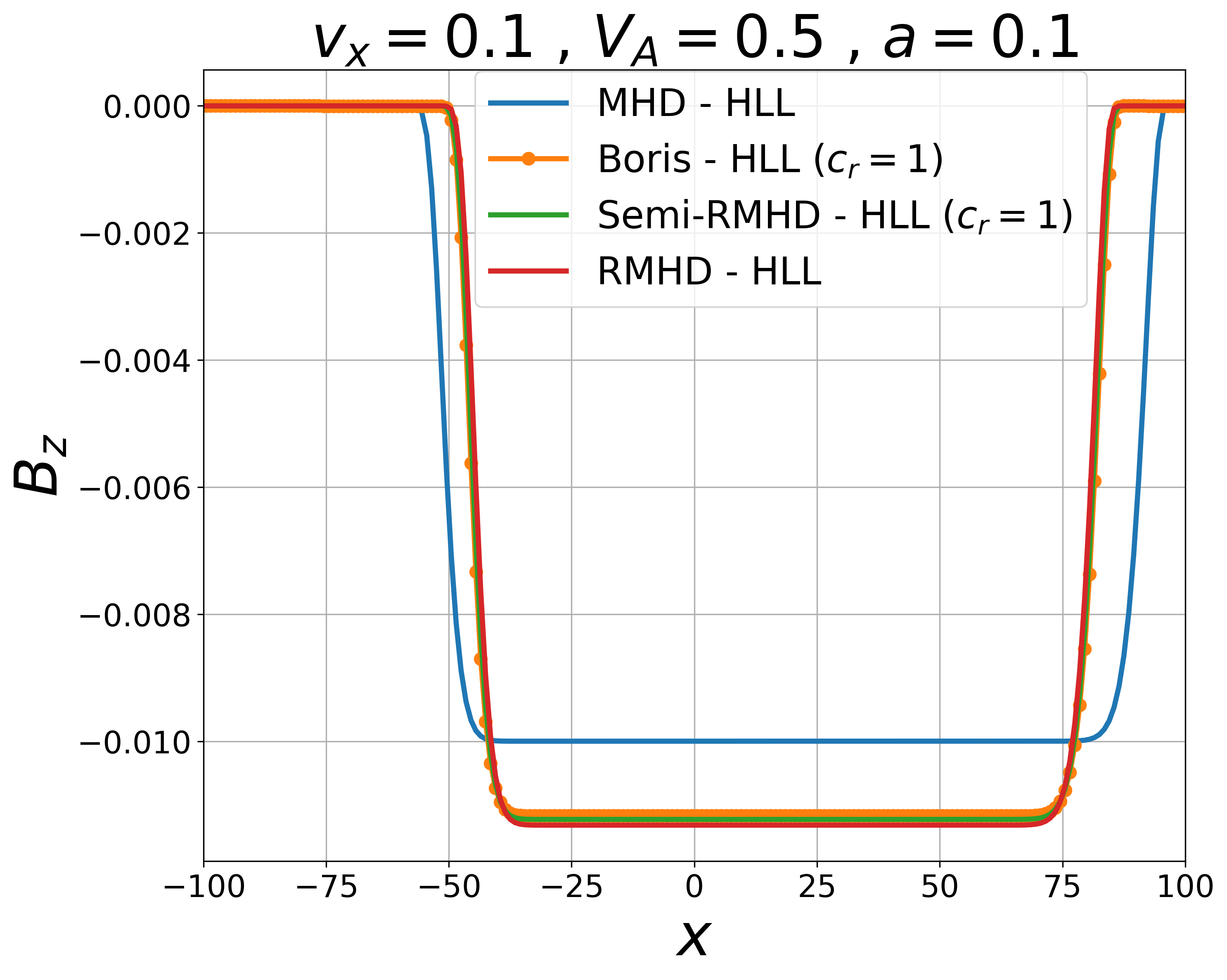}\par 
    \includegraphics[width=0.9\linewidth]{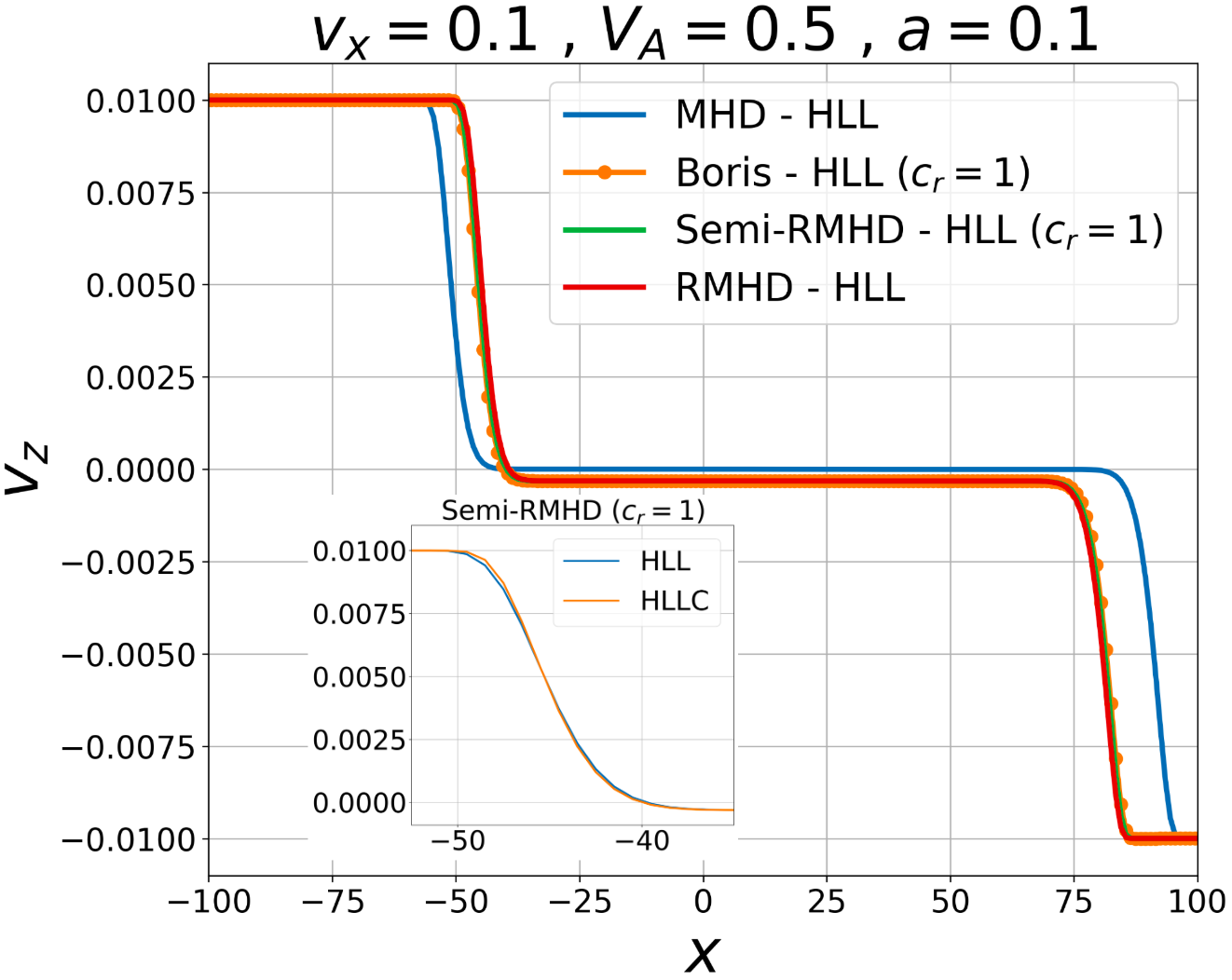}\par 
    \end{multicols}
\caption{Results for the \emph{Alfv\'en wave (A)} test are displayed in this figure. $B_z$ (left plot) and $v_z$ (right plot) at $t=200$ are presented here. Most of the results use HLL solver.  Semi-RMHD (green), Boris-simplified (orange line with filled circles) and RMHD (red) solutions are similar to each other but differ significantly from MHD (blue) solutions. The plot inside the left bottom plot of $v_z$ vs $x$ shows the  Semi-RMHD solutions for HLL solver (blue line) and HLLC solver (orange line).}
\label{alf_vx_0.1}
\end{figure*}
    This case is used simply for plotting and demonstrating the Alfv\'en wave test. The results of this case for MHD, Boris-simplified equations,  Semi-RMHD and RMHD are shown in Fig.~\ref{alf_vx_0.1}. Most of the results in this Figure use HLL solvers unless specified otherwise. The plots show the results of $B_z$ (left) and $v_z$ (right) at $t=200$ for this case. The Boris-simplified,  Semi-RMHD and RMHD solutions are similar, while the MHD solutions significantly differ from them. Comparison of the HLL and HLLC solvers for the  Semi-RMHD equations is presented as an inset in the right plot of Fig.~\ref{alf_vx_0.1}. The  Semi-RMHD HLLC solver shows marginally less numerical diffusion relative to the HLL solver.

    Comparison of the solutions with reduced speed of light (here, $c_r=0.5$) and the true speed of light ($c_r=1$) for both the Boris-simplified and the Semi-RMHD equations is presented in Fig.~\ref{alf_red_light}. 
    Both the Boris-simplified and the Semi-RMHD solutions with $c_r=0.5$ have lower Alfv\'en speeds and different values of $B_z$ and $v_z$ at $x=0$ than their counterparts with $c_r=1$. Additionally, the Boris-simplified and Semi-RMHD solutions for $c_r=0.5$ also differ from each other. However, the corresponding solutions for the two schemes for $c_r=1$ are relatively more similar to each other. These results demonstrate that reducing the speed of light influences not only the Alfv\'en-wave speed but also the resulting magnetic field and velocity profiles.  

\begin{figure*}
\begin{multicols}{2}
    \includegraphics[width=0.9\linewidth]{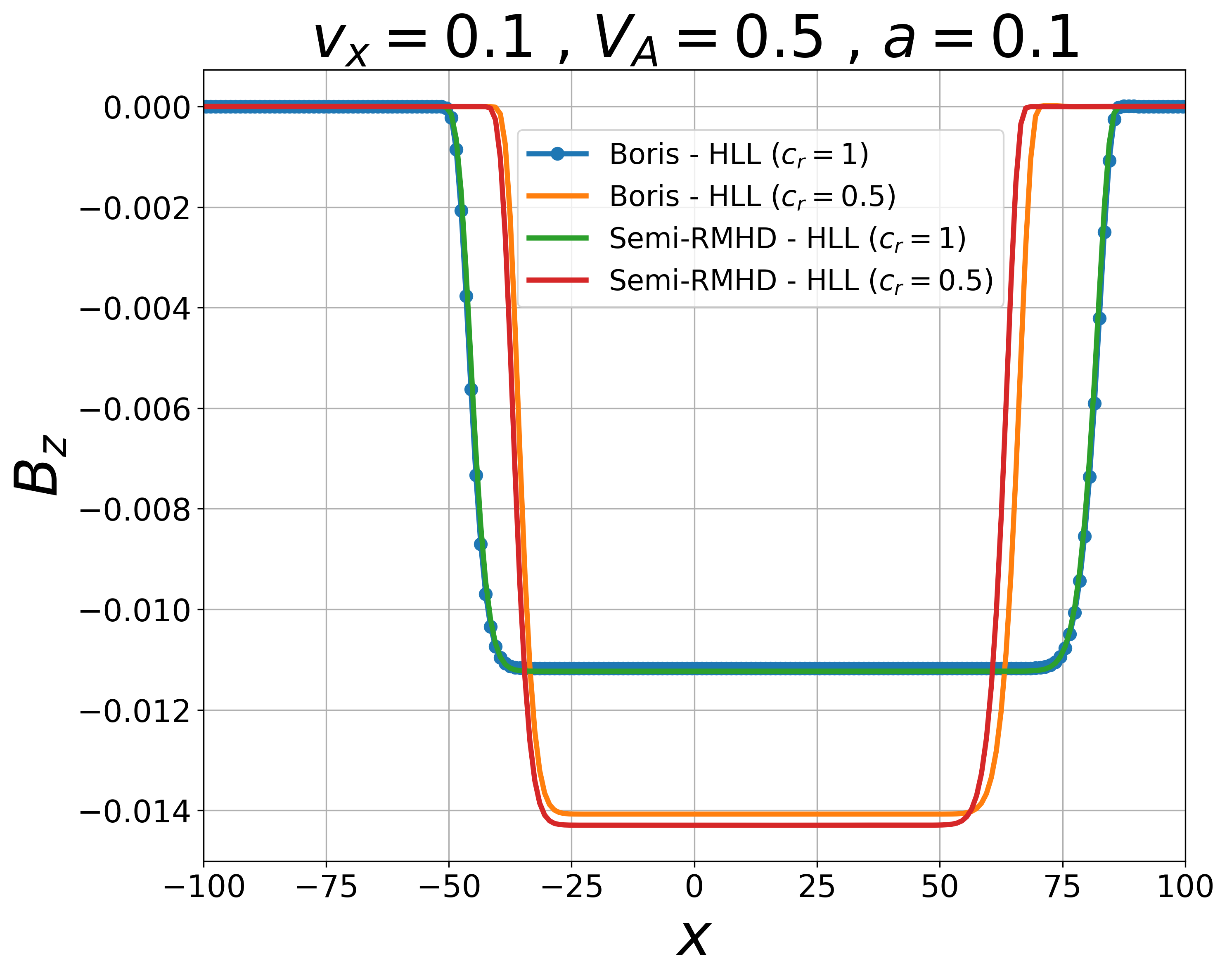}\par
    \includegraphics[width=0.9\linewidth]{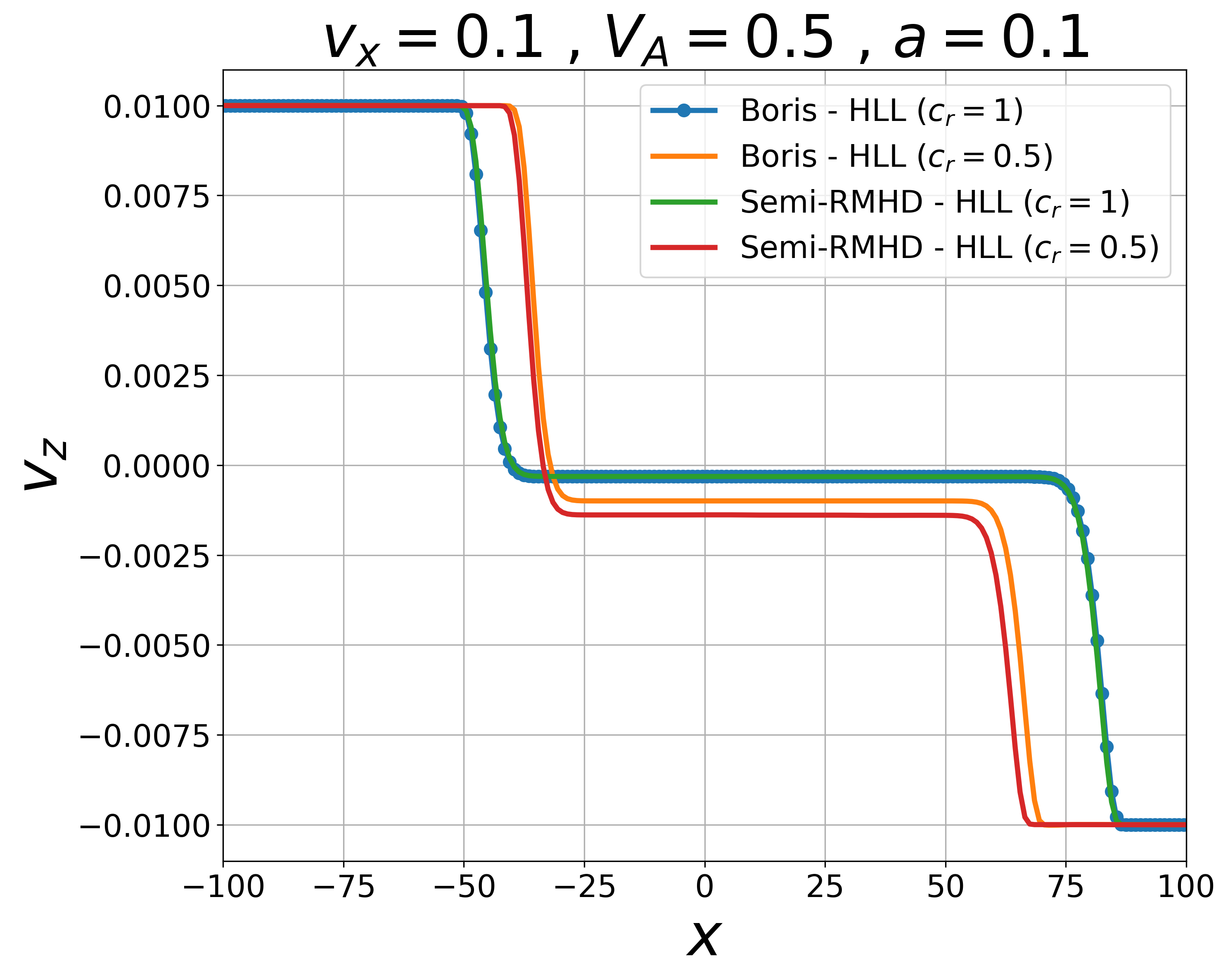}\par
    \end{multicols}
\caption{Results for Boris-simplified equations and  Semi-RMHD equations for both artificially reduced speed of light ($c_r=0.5$) and true speed of light ($c_r=1$) for the \emph{Fiducial case} of \emph{Alfv\'en wave (A)} test are presented here.  $B_z$ (left plot) and $v_z$ (right plot) are plotted at $t=200$. Boris-simplified ($c_r=0.5$) (orange) and  Semi-RMHD ($c_r=0.5$) (red) solutions have lower wave speeds, lower value of $B_z$ and lower value of $v_z$ than the Boris-simplified ($c_r=1$) (blue line with circles) and  Semi-RMHD ($c_r=1$) (green) solutions.}
\label{alf_red_light}
\end{figure*}

    \item \emph{Parameter survey} :
    To explore a wider range of the parameters $v$ (fluid velocity), $V_A$ (MHD Alfv\'en speed) and $a$ (sound speed), we performed the Alfv\'en wave test for a total of $400$ cases ($20$ different values of $V_A$ and $20$ different values of $a$) each for $v_x=0.01$, $v_x=0.1$ and $v_x=0.5$. All the cases are run till a different value of time which is calculated such that the right-going MHD Alfv\'en wave for each case reaches $x=350$. Comparison between MHD,  Semi-RMHD and RMHD is done using $\mathcal{L}^{\rm rel}_2$. For example to compare Alfv\'en wave solutions of $v_z$ between Semi-RMHD and RMHD, the following value is used for comparison :
    \begin{equation}\label{L2}
        \mathcal{L}^{\rm rel}_2 (v_z) = \frac{||(v_z)_{\rm  Semi-RMHD} - (v_z)_{\rm RMHD}||_2}{||(v_z)_{\rm RMHD}||_2}
    \end{equation}
    where
    \begin{equation*}
        ||x||_2 = \sqrt{ \frac{\sum_{i=1}^{N} x_{i}^2}{N} }.
    \end{equation*}

\begin{figure*}
\includegraphics[width=0.9\linewidth]{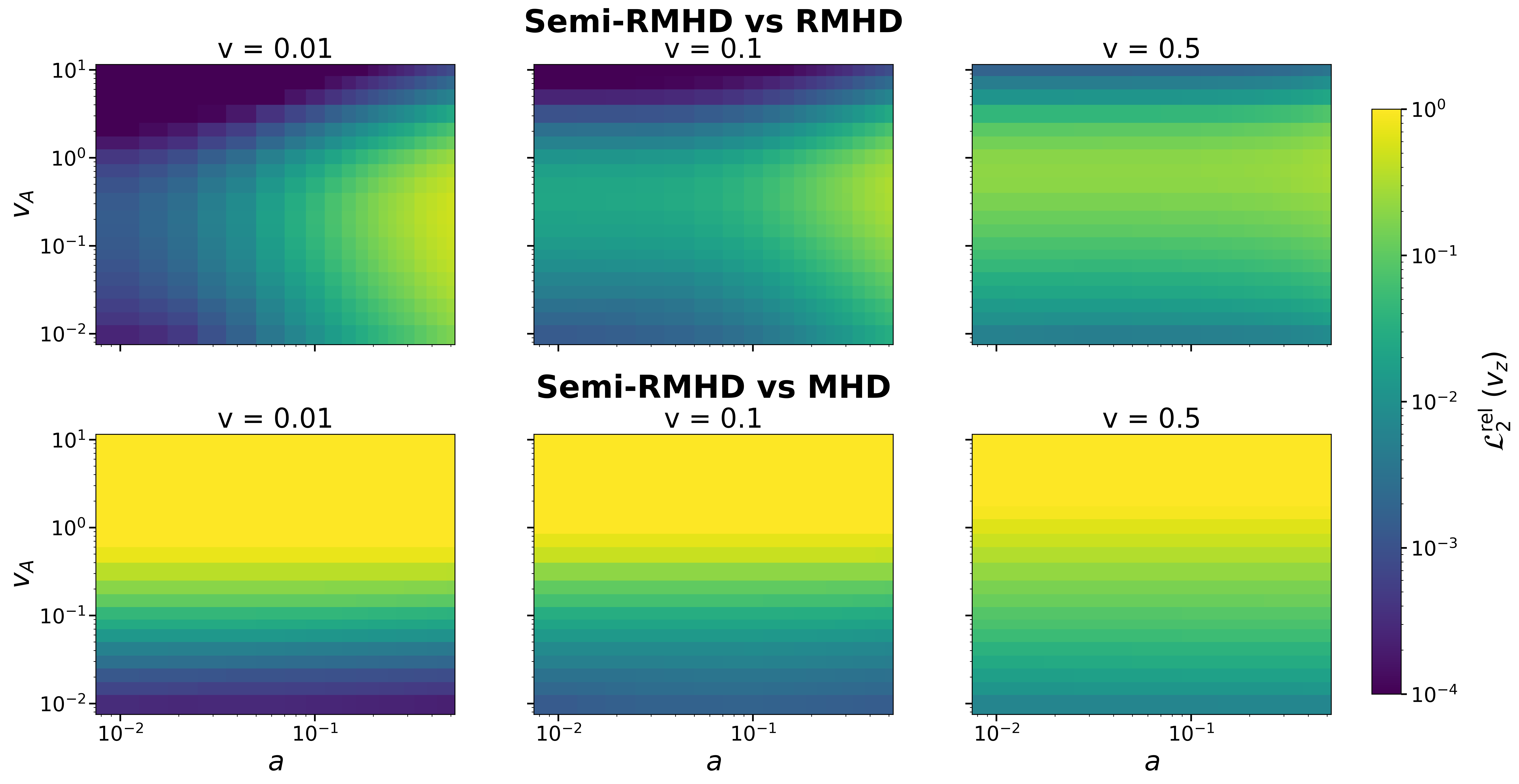}
\caption{$\mathcal{L}^{\rm rel}_2$ ($v_z$) (eq.~\ref{L2}) for the \emph{Alfv\'en wave (A)} test to compare  Semi-RMHD and RMHD (top plots) and to compare  Semi-RMHD and MHD (bottom plots) are shown here. The comparison is done using a colormap of $\mathcal{L}^{\rm rel}_2$ ($v_z$) for a range of parameters $V_A$ ($0.01-10$) and $a$ ($0.01-0.5$). Three different colormaps for $v=0.01$ (left), $v=0.1$ (middle) and $v=0.5$ (right) are plotted here to explore the variation of the differences between the solutions with $v$.}
\label{alf_vz_diff}
\end{figure*}

    Thus, a larger value of $\mathcal{L}^{\rm rel}_2$ shows that solutions being compared differ significantly from each other. Fig.~\ref{alf_vz_diff} shows the $\mathcal{L}^{\rm rel}_2$ ($v_z$) comparison between  Semi-RMHD - RMHD (top plots) and  Semi-RMHD - MHD (bottom plots). 
    From Fig.~\ref{alf_vz_diff}, we can make the following observations :

    \begin{itemize}
        \item \emph{ Semi-RMHD vs MHD} - The $\mathcal{L}^{\rm rel}_2$ ($v_z$) generally increases with increasing $V_A$. It shows little to no dependence on $a$. As $v$ increases, the dependence of $\mathcal{L}^{\rm rel}_2$ ($v_z$) on $V_A$ and $a$ remains qualitatively similar, although the overall magnitude increases.
        \item \emph{Semi-RMHD vs RMHD} - For $V_A \geq 0.1$, $\mathcal{L}^{\rm rel}_2(v_z)$  decreases with increasing $V_A$, except for $v=0.5$. For $V_A < 0.1$, the $\mathcal{L}^{\rm rel}_2(v_z)$  for the  Semi-RMHD--MHD comparison are generally smaller than those for the  Semi-RMHD--RMHD cases, again with the exception of $v=0.5$. The $\mathcal{L}^{\rm rel}_2(v_z)$  increases with increasing $a$, except for $v=0.5$. With increasing $v$, $\mathcal{L}^{\rm rel}_2(v_z)$ also shows a general increasing trend. For $v=0.5$, the $\mathcal{L}^{\rm rel}_2(v_z)$ is generally smaller than the  Semi-RMHD--MHD $\mathcal{L}^{\rm rel}_2(v_z)$ for $V_A>1$, while the two are comparable for $V_A<1$.    
    \end{itemize}

    Thus, we can infer that  Semi-RMHD solutions for this test are similar to RMHD solutions for $V_A > 0.1$ and similar to the MHD solutions for $V_A < 0.1$, as would be expected by design. As the value of $V_A$ increases from $0.1$ to $10$, the difference between the  Semi-RMHD and RMHD solutions reduces. However, with an increase in $a$, the  Semi-RMHD solutions differ more from the RMHD solutions. Similarly, an increase in $v$ also makes the  Semi-RMHD solutions differ more from the RMHD solutions.   
\end{enumerate}

\subsubsection{Fast and Slow wave (F)}
\begin{figure*}
\includegraphics[width=0.9\linewidth]{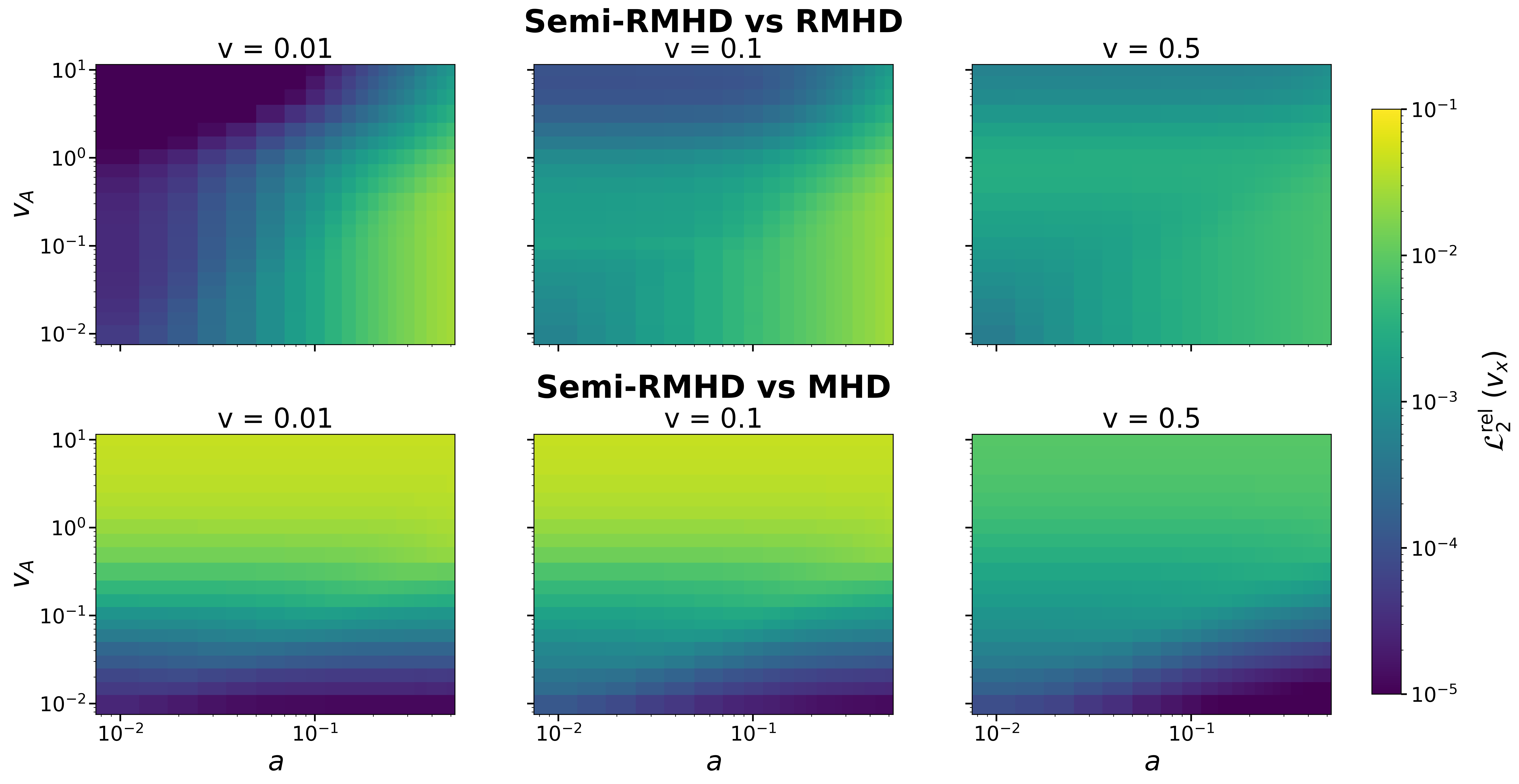}
\caption{$\mathcal{L}^{\rm rel}_2$ ($v_x$) (eq.~\ref{L2}) for the \emph{Fast and Slow wave (F)} test to compare Semi-RMHD and RMHD (top plots) and to compare Semi-RMHD and MHD (bottom plots) are displayed here. The comparison is done using a colormap of $\mathcal{L}^{\rm rel}_2$ ($v_z$) for a range of parameters $V_A$ ($0.01-10$) and $a$ ($0.01-0.5$). Three different colormaps for $v=0.01$ (left), $v=0.1$ (middle) and $v=0.5$ (right) are plotted here to explore the variation of the differences between the solutions with $v$.}
\label{fastslow_vx_diff}
\end{figure*}

The test setup is similar to the Fast and Slow wave test by \cite{Gombosi_2002}. The domain $-400 < x < 400$ is divided into $800$ cells with outflow boundary conditions at both ends. Initial conditions are noted in Table \ref{alfven_table}. An initial discontinuity created in the normal velocity $v_x$ excites slow and fast waves travelling in opposite directions. The adiabatic index is set to $\Gamma = 2$ and sound speed is set to $a=0.1$. 
$v_x$ and Alfv\'en speed $V_{A}$ (thus $B_{x}$ and $B_{y}$) are varied for different tests. In this subsection, we initially present a single case to demonstrate the test, and then compare the results for $400$ different tests. Following are the results :
\begin{enumerate}
    \item \emph{Fiducial case} : This case with the following variable ranges is used simply to demonstrate the Fast and Slow wave test.\\
     $v_x=0.11 \: \forall \: x<0 \:; \: v_x = 0.099 \: \forall \: x>0; \quad V_A = 0.5$

\begin{figure*}
\begin{multicols}{2}
    \includegraphics[width=0.95\linewidth]{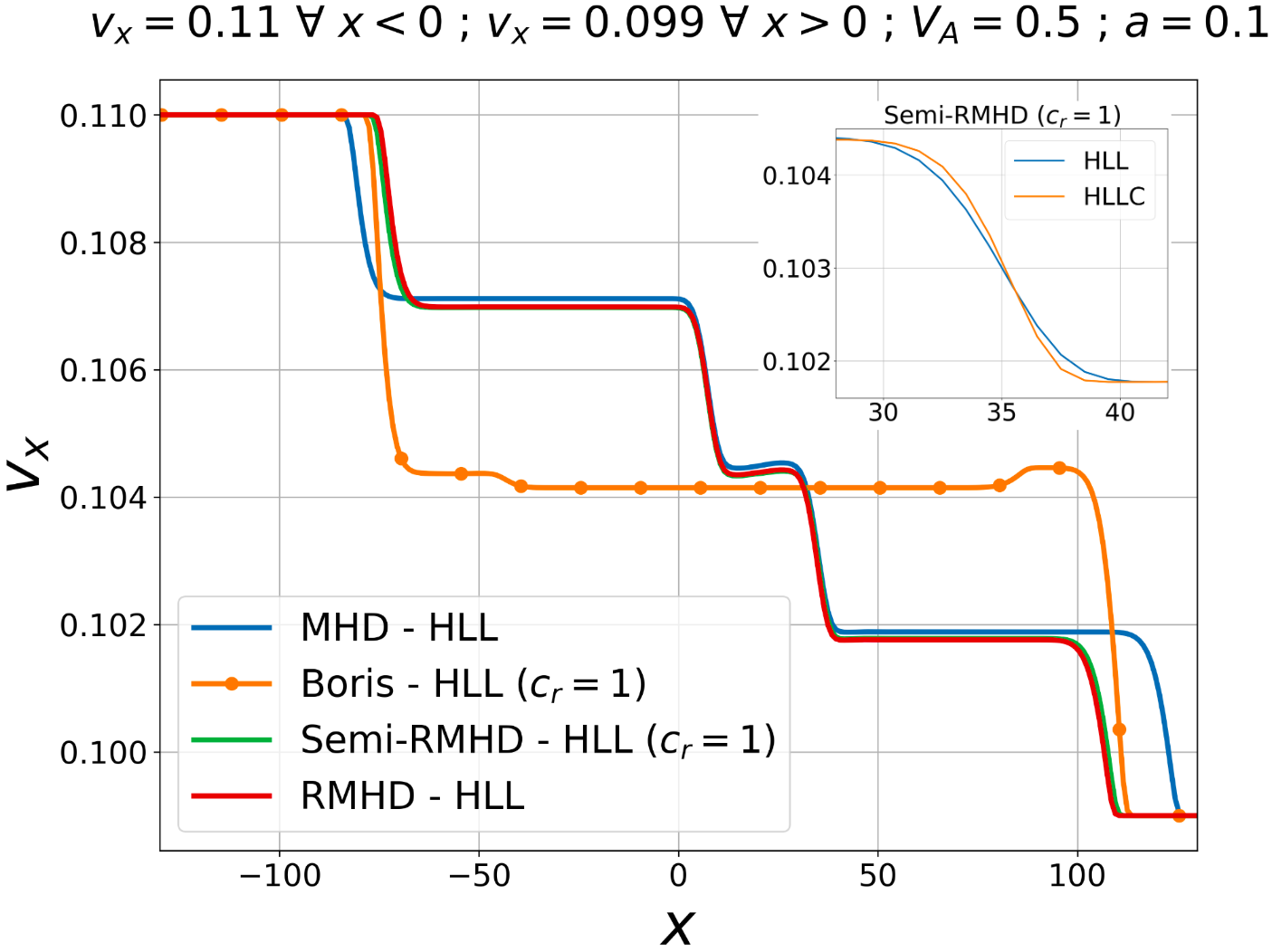}\par 
    \includegraphics[width=0.95\linewidth]{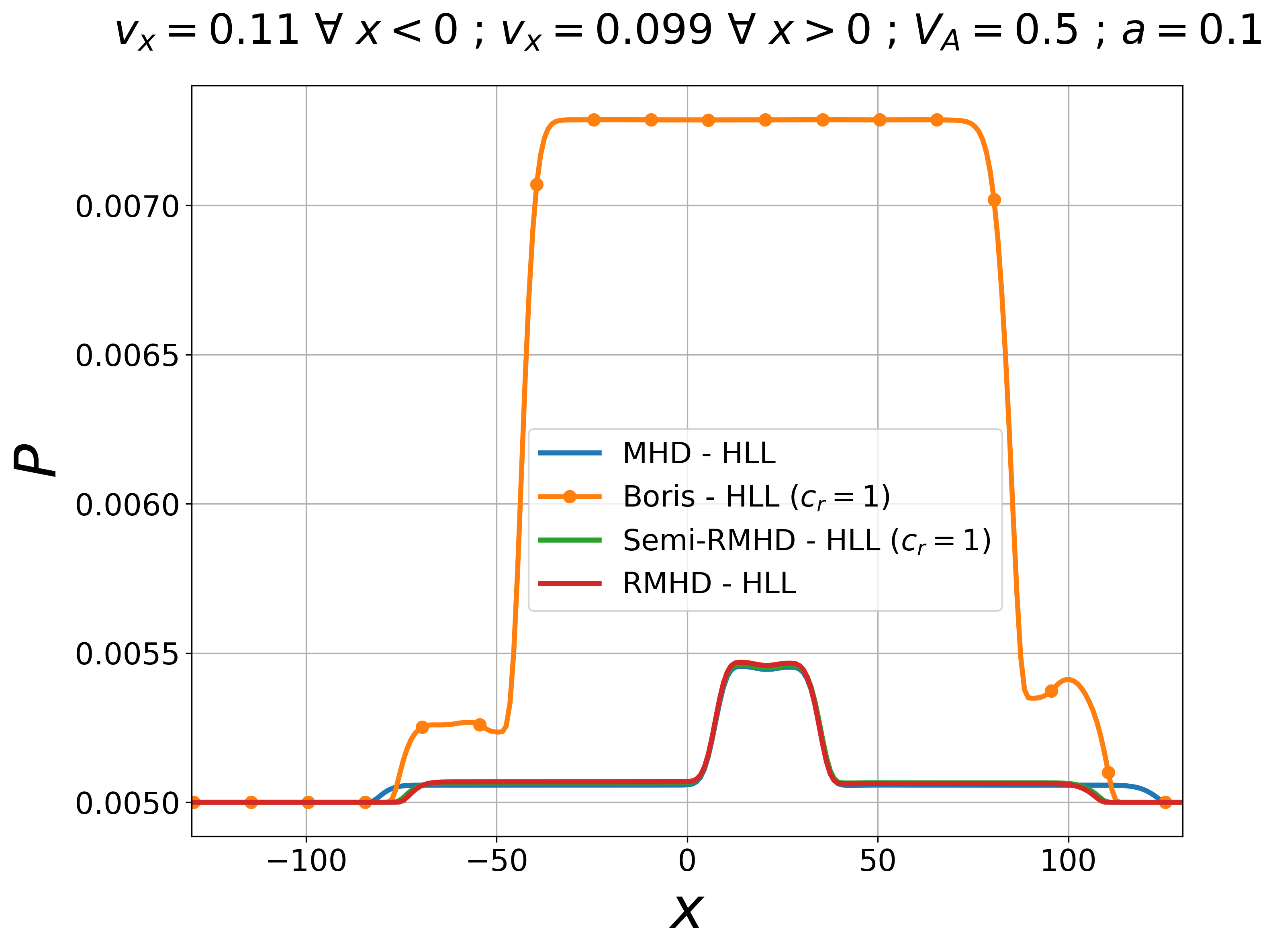}\par 
    \end{multicols}
\caption{Results for the \emph{Fast and Slow wave (F)} test are shown in this figure. Solutions of $v_x$ (left plot) and $P$ (right plot) at $t=200$ are presented here. All the solutions use HLL solver unless specified otherwise. Semi-RMHD (green) and RMHD (red) solutions are similar to each other but differ significantly from MHD (blue) solutions. Boris-simplified (orange with filled circles) solutions differ from all other solutions in wave speeds and $v_x$ and $P$ values. The plot inside the left plot of $v_x$ vs $x$ shows the  Semi-RMHD solutions for HLL solver (blue line) and HLLC solver (orange line).}
\label{fastslow_vx_0.1}
\end{figure*}

    The results of the case for MHD, Boris-simplified equations, Semi-RMHD and RMHD are shown in Fig.~\ref{fastslow_vx_0.1}. All the results in this Figure use HLL solvers unless specified otherwise. The plots show the results of $v_x$ (left) and $P$ (right) at $t=200$ for this case. The Semi-RMHD solutions are similar to the RMHD solutions. The MHD solutions clearly have higher values of fast wave speeds relative to the other solutions, but slow wave speeds are similar to the Semi-RMHD and RMHD solutions. The Boris-simplified solutions have substantially different wave speeds and values of $P$ and $v_x$ from the MHD, Semi-RMHD and RMHD solutions. \emph{The Boris-simplified equations are thus not a good option to model variables like $\rho$, $P$, $v_x$ in high Alfv\'en speed regions.} The comparison of the HLL and HLLC solver for the Semi-RMHD equations for this case is presented as an inset in the left plot of Fig.~\ref{fastslow_vx_0.1}. $v_x$ for the right-going slow wave at $t=200$ is shown here. The Semi-RMHD HLLC solver shows less numerical diffusion relative to the HLL solver.

    The comparison of the solutions with reduced speed of light (here, $c_r=0.5$) and true speed of light ($c_r=1$) for this case and for both Boris-simplified and Semi-RMHD equations is presented in Fig.~\ref{fastslow_red_light}. $v_x$ (left plot) and $P$ (right plot) at time $t=200$ are displayed in this Figure. Both the Boris-simplified and Semi-RMHD solutions with $c_r=0.5$ have lower wave speeds and different values of $P$ and $v_x$ than their counterparts with $c_r=1$. 

\begin{figure*}
\begin{multicols}{2}
    \includegraphics[width=0.95\linewidth]{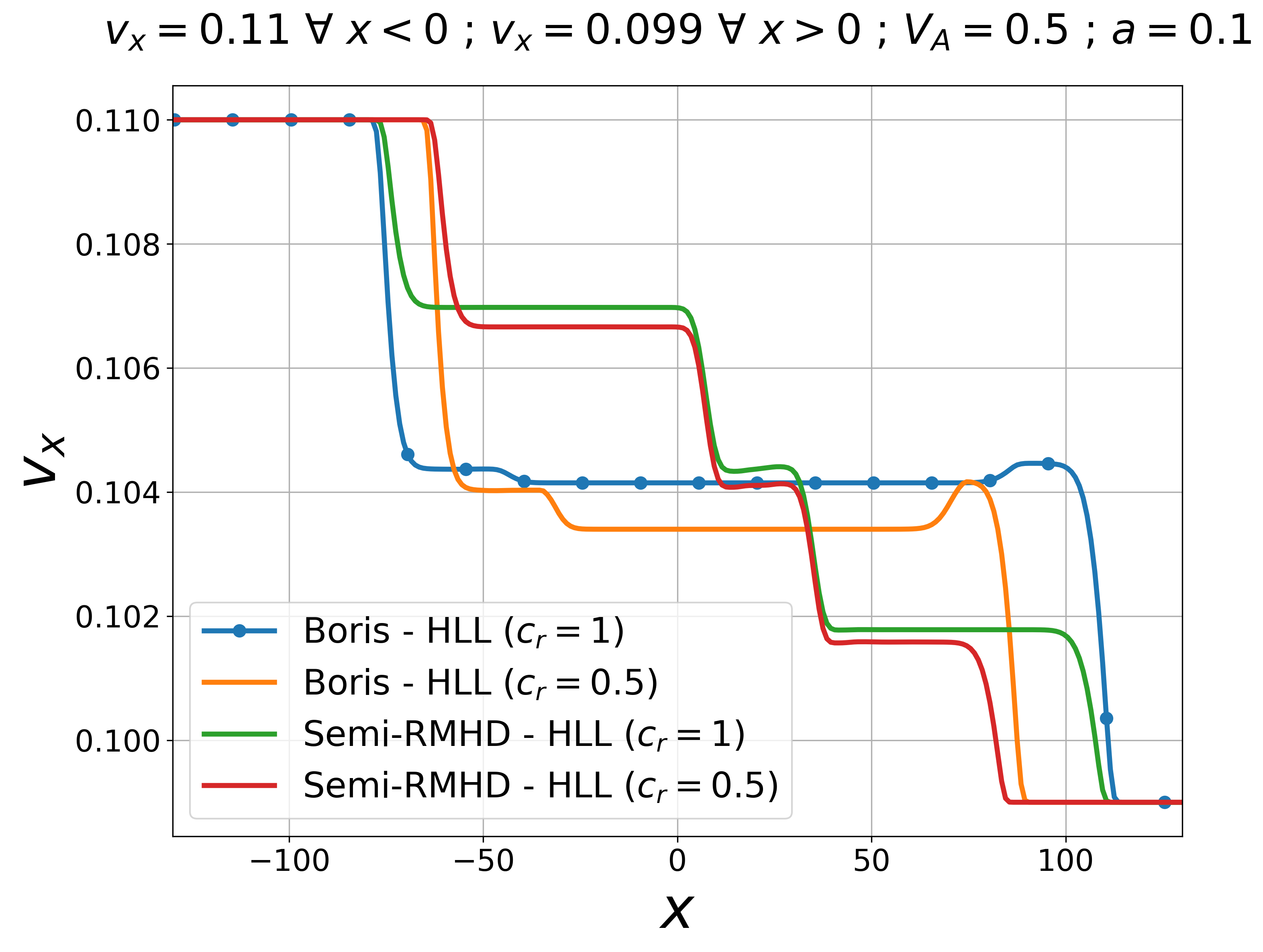}\par 
    \includegraphics[width=0.95\linewidth]{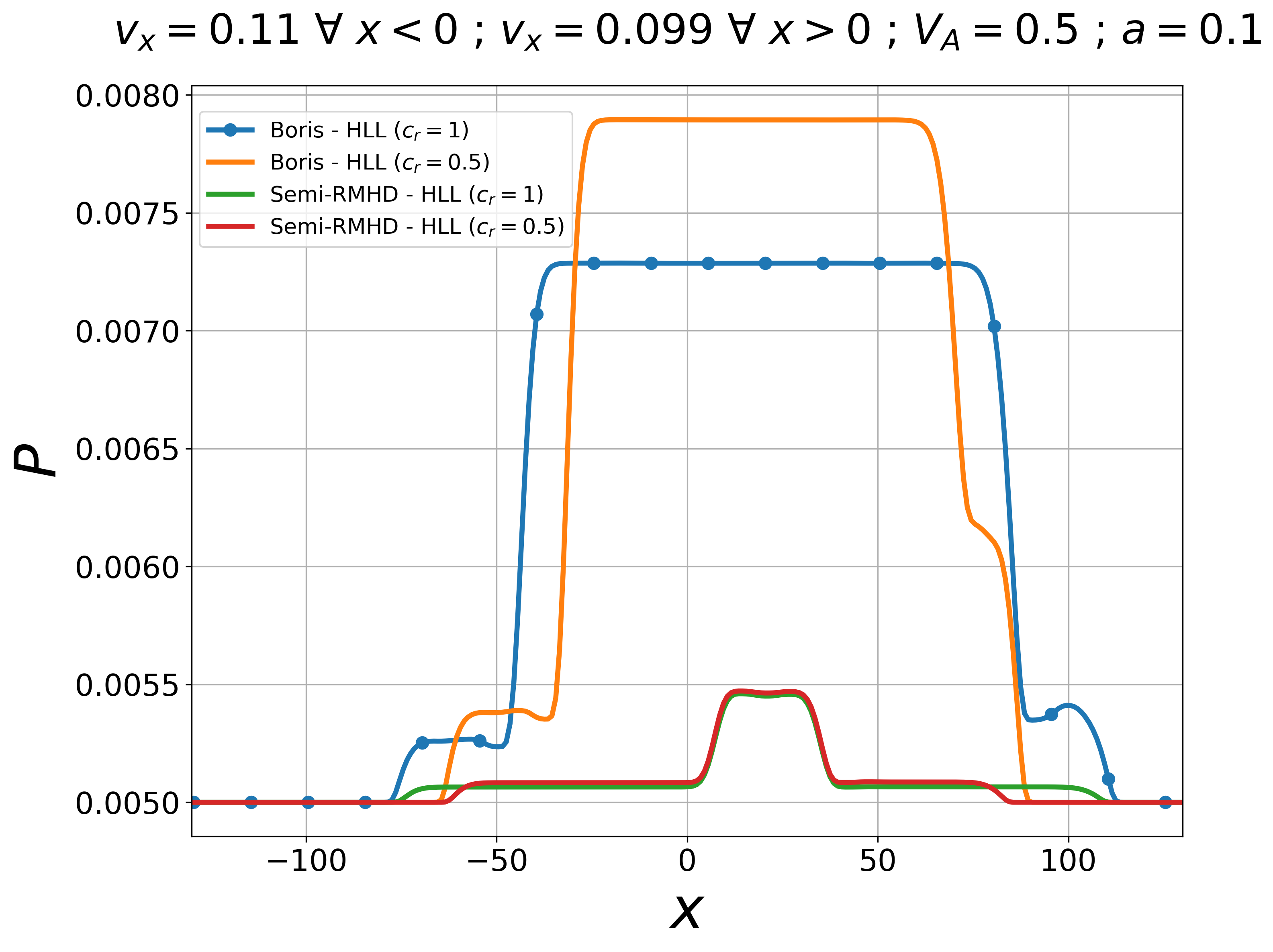}\par 
\end{multicols}
\caption{Results for Boris-simplified equations and Semi-RMHD equations for both artificially reduced speed of light ($c_r=0.5$) and true speed of light ($c_r=1$) for \emph{Fiducial case} of \emph{Fast and Slow wave} test are presented here.  $v_x$ (left plot) and $P$ (right plot) are plotted at $t=200$. Boris-simplified ($c_r=0.5$) (orange) and Semi-RMHD ($c_r=0.5$) (red) solutions have lower wave speeds and significantly different values of $v_x$ and $P$ than the Boris-simplified ($c_r=1$) (blue line with circles) and Semi-RMHD ($c_r=1$) (green) solutions.}
\label{fastslow_red_light}
\end{figure*}

    \item \emph{Parameter survey} : 
    To explore a wider range of the parameters $v$, $V_A$ and $a$, we performed the fast and slow wave test for a total of $400$ cases. Fig.~\ref{fastslow_vx_diff} shows the $\mathcal{L}^{\rm rel}_2$ ($v_x$) comparison between Semi-RMHD - RMHD (top plots) and Semi-RMHD - MHD (bottom plots) for multiple fast and slow wave tests performed. Parameter ranges for $V_A$, $v_x$ and $a$ are similar to the multiple tests described in the Alfv\'en wave subsection (Fig.~\ref{alf_vz_diff}). The inferences from Fig.~\ref{fastslow_vx_diff} are similar to the inferences from the multiple Alfv\'en wave tests performed with results shown in Fig.~\ref{alf_vz_diff}.
\end{enumerate}

\subsubsection{Static equilibrium (S)}

The static equilibrium test is similar to the one set up by \cite{toth2011}. This test sets an initial magnetic field and pressure discontinuity while keeping a constant total pressure across the domain. The domain $-0.5 < x < 0.5$ is divided into $100$ cells with outflow boundary conditions at both ends. Initial conditions are noted in Table \ref{alfven_table}. The adiabatic index is set to $\Gamma = 5/3$. 
The sum of the thermal and magnetic pressures is constant, which makes this an equilibrium solution for all the set of equations considered here. However, numerical diffusion will smooth out the initial $B_{y}$ discontinuity. 

\begin{figure*}
\begin{multicols}{2}
    \includegraphics[width=0.9\linewidth]{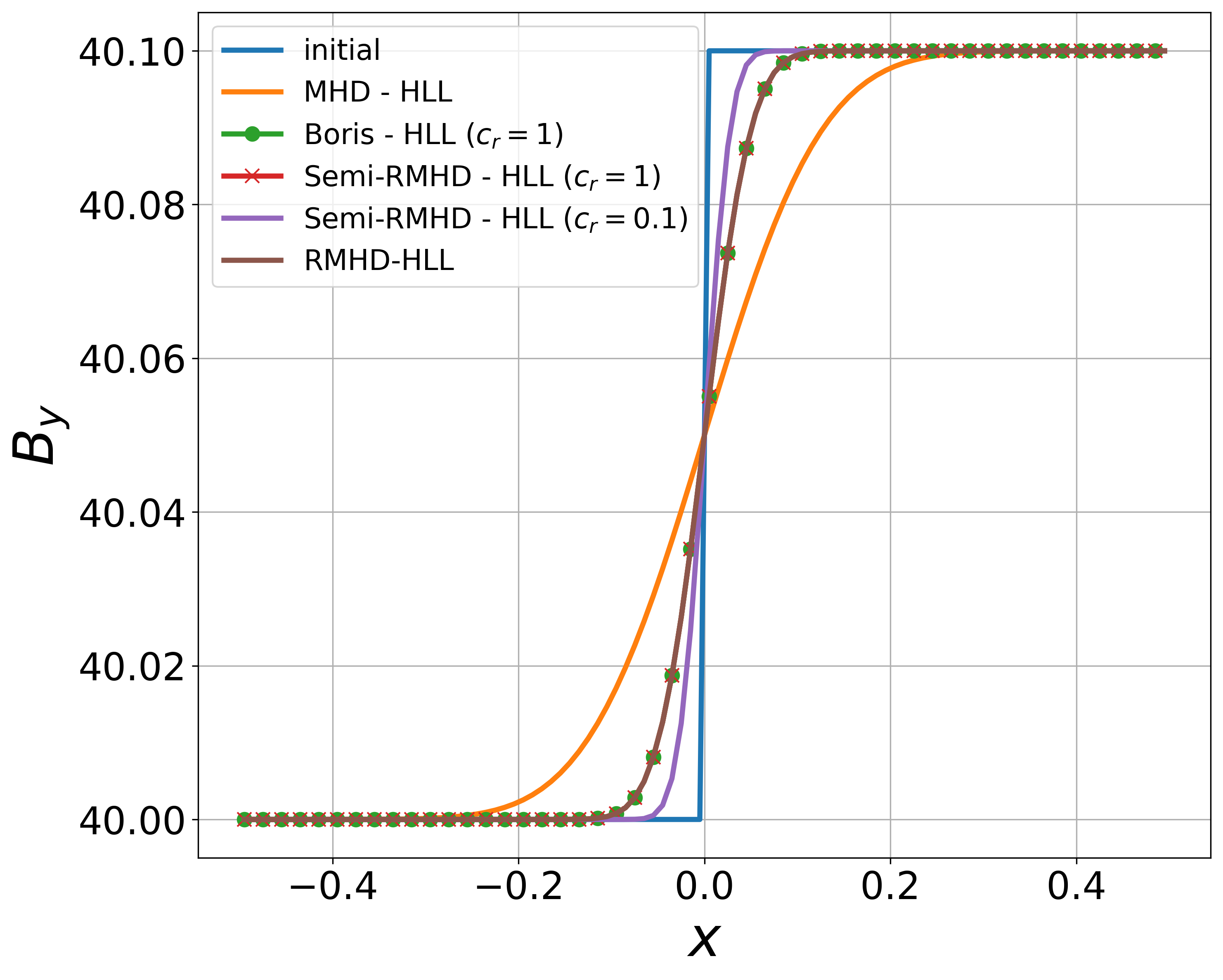}\par 
    \includegraphics[width=0.9\linewidth]{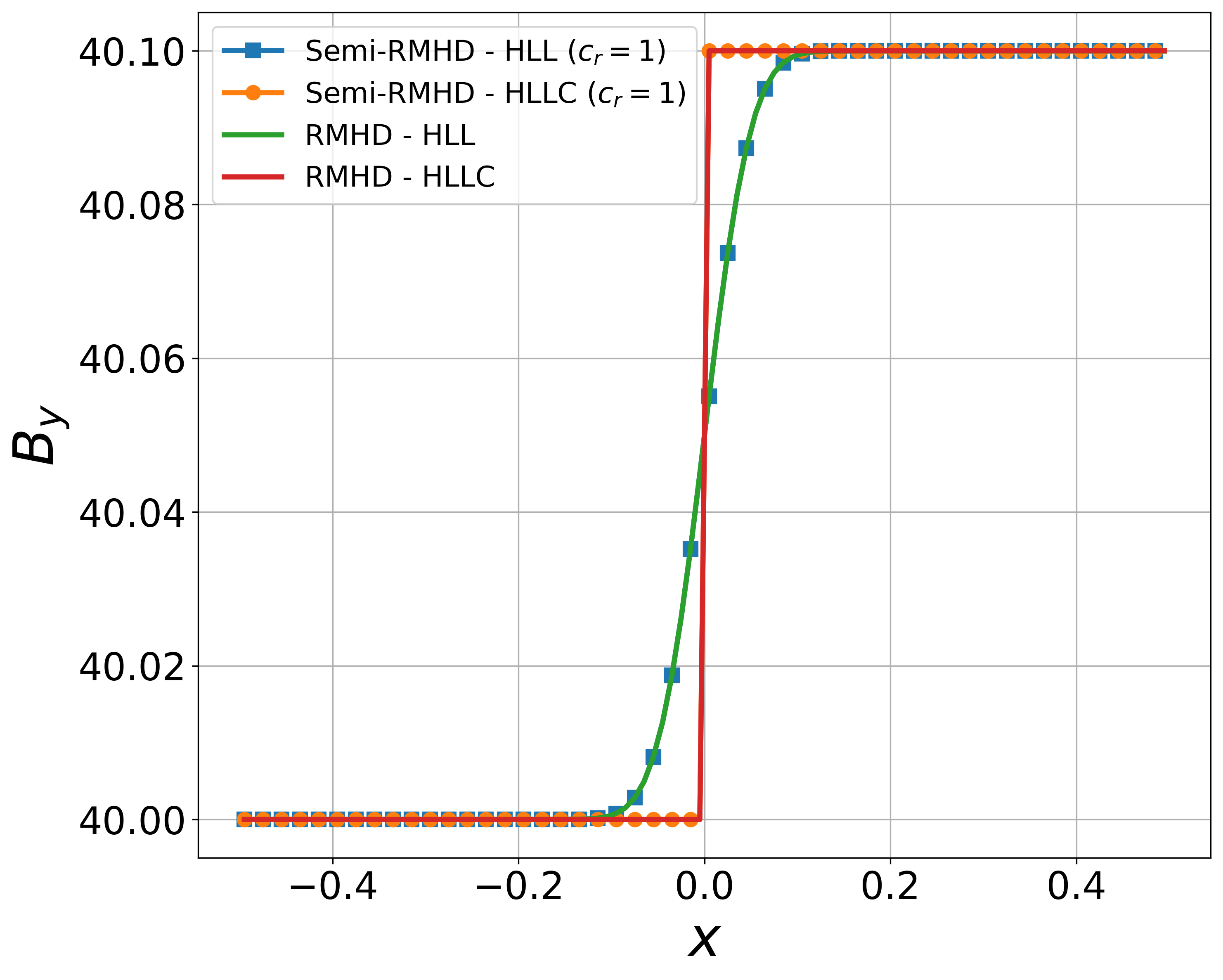}\par 
\end{multicols}
\caption{Both the plots show solutions for the \emph{static equilibrium (S)} test. \\ \textbf{Left plot} - Blue line is the initial condition at $t=0$. All other solutions are presented at $t=5$. All other sets of equations use an HLL solver. The MHD solution i.e. the orange line has the highest numerical diffusion and is thus more spread out. The solutions using Boris-simplified (green line with circles), Semi-RMHD (red line with crosses) and RMHD (brown line) equations have relatively lower diffusion. The Semi-RMHD solution with lowered speed of light $c_r=0.1$ (purple or lavender line) has the least diffusion in this plot. \\ \textbf{Right plot} - The solutions in this plot are also presented at $t=5$. The new Semi-RMHD HLLC solver (orange line with circles) has lower numerical diffusion than the Semi-RMHD HLL solver (blue line with squares) and has diffusion similar to that of the RMHD HLLC solver (red line).}
\label{static_eq}
\end{figure*}

The left plot of Fig.~\ref{static_eq} shows the initial condition for $B_{y}$ and the solution at $t=5$ using various methods with different equations. In this plot, all the different equations use an HLL solver. The MHD solution shows the highest numerical diffusion. The Boris-simplified, Semi-RMHD and RMHD solutions are similar to each other and show relatively lesser diffusion than the MHD solutions. This is expected as the wave speeds for the Boris-simplified, Semi-RMHD, RMHD equations are smaller than the MHD wave speeds, and \cite{lyon2004} showed that the numerical diffusion is approximately proportional to the wave speeds. This result was also highlighted by \cite{toth2011}. Furthermore if the Semi-RMHD equations use an artificially lower speed of light $c_r=0.1$, the wave speeds are further reduced (as shown in the previous two tests in Fig.~\ref{alf_red_light} and Fig.~\ref{fastslow_red_light}) and the numerical diffusion reduces as well. Thus Semi-RMHD ($c_r=0.1$) is the solution with the least diffusion in the left plot.

The right plot of Fig.~\ref{static_eq} shows the difference between the HLL and HLLC solvers for the Semi-RMHD and RMHD equations. The HLLC solutions for both Semi-RMHD and RMHD shows lesser numerical diffusion than the HLL solutions.

\begin{table}
\caption{Shock tube test initial conditions are mentioned in this table. The L shows the variable values for all $x<0.5$ and R shows the variable values for all $x>0.5$.}
\label{table_1}
\begin{center}
\begin{tabular}{|c|c|c|c|c|c|c|c|c|}
\hline
 Test & $\rho$ & $P$ & $v_x$ & $v_y$ & $v_z$ & $B_x$ & $B_y$ & $B_z$ \\ 
 \hline\hline
1L & $1$ & $0.005$ & $0$ & $0$ & $0$ & $1.0$ & $0.1$ & $0$  \\
1R & $0.25$ & $0.00125$ & $0$ & $0$ & $0$ & $1.0$ & $-0.1$ & $0.125$ \\
 \hline 
2L & $1$ & $0.005$ & $0$ & $0$ & $0$ & $0.0$ & $0.1$ & $1.25$  \\
2R & $0.25$ & $0.00125$ & $0$ & $0$ & $0$ & $0.0$ & $-0.1$ & $1.0$ \\
\hline
3L & $1$ & $0.006$ & $0$ & $0$ & $0$ & $1.0$ & $0.7$ & $0.7$  \\
3R & $1$ & $0.001$ & $0$ & $0$ & $0$ & $1.0$ & $0.5$ & $0.5$ \\
 \hline\hline
\end{tabular}
\end{center}
\end{table}

\subsection{1D shock tube tests}

We performed 1D shock tube tests following the test setup of \cite{mignone_bodo_2006} with modifications to the initial conditions such that the physical variables lie in the Semi-RMHD range ($V_A > 0.1$ (Alfv\'en speed), $a<=0.1$ (sound speed) and $v<=0.1$ (fluid velocity)). Initial conditions, however, do not guarantee that the resulting solutions varying with time will have variable values residing within the Semi-RMHD range. The total pressure difference and the magnetic tension terms need to be small enough to ensure non relativistic fluid velocities after a finite time. All the tests here were designed to have sound speed and fluid velocity values (initial and final) closer to $0.1$ to test the limits of Semi-RMHD. The initial conditions for the shock tube tests are described in Table \ref{table_1}. All the tests here have been performed with LINEAR reconstruction and RK2 timestepping. The VANLEER limiter is used for all the variables. CFL used for these tests is $0.8$.

Test 1 has been performed primarily to demonstrate that the HLLC solver resolves the contact wave while the HLL solver does not. The main purpose of Test 2 is to show that the solutions with the case of zero normal magnetic field $B_x=0$ can be handled by the new HLLC solver. Test 3 is an additional shock tube test performed to demonstrate the advantage of the Semi-RMHD equations over the Boris-simplified equations, and it is also the setup for the 2D shock tube test.  

\subsubsection{Test 1}\label{ST_TEST_1}

This test is similar to the test $1$ of \cite{mignone_bodo_2006}. The configuration has a domain $-1.0 <$ x $< 2.0 $, with an outflow boundary condition at both ends. The adiabatic index is set to $\Gamma=2.0$. All solutions are evolved until $t=1.5$. 

\begin{figure*}
\includegraphics[width=0.9\linewidth]{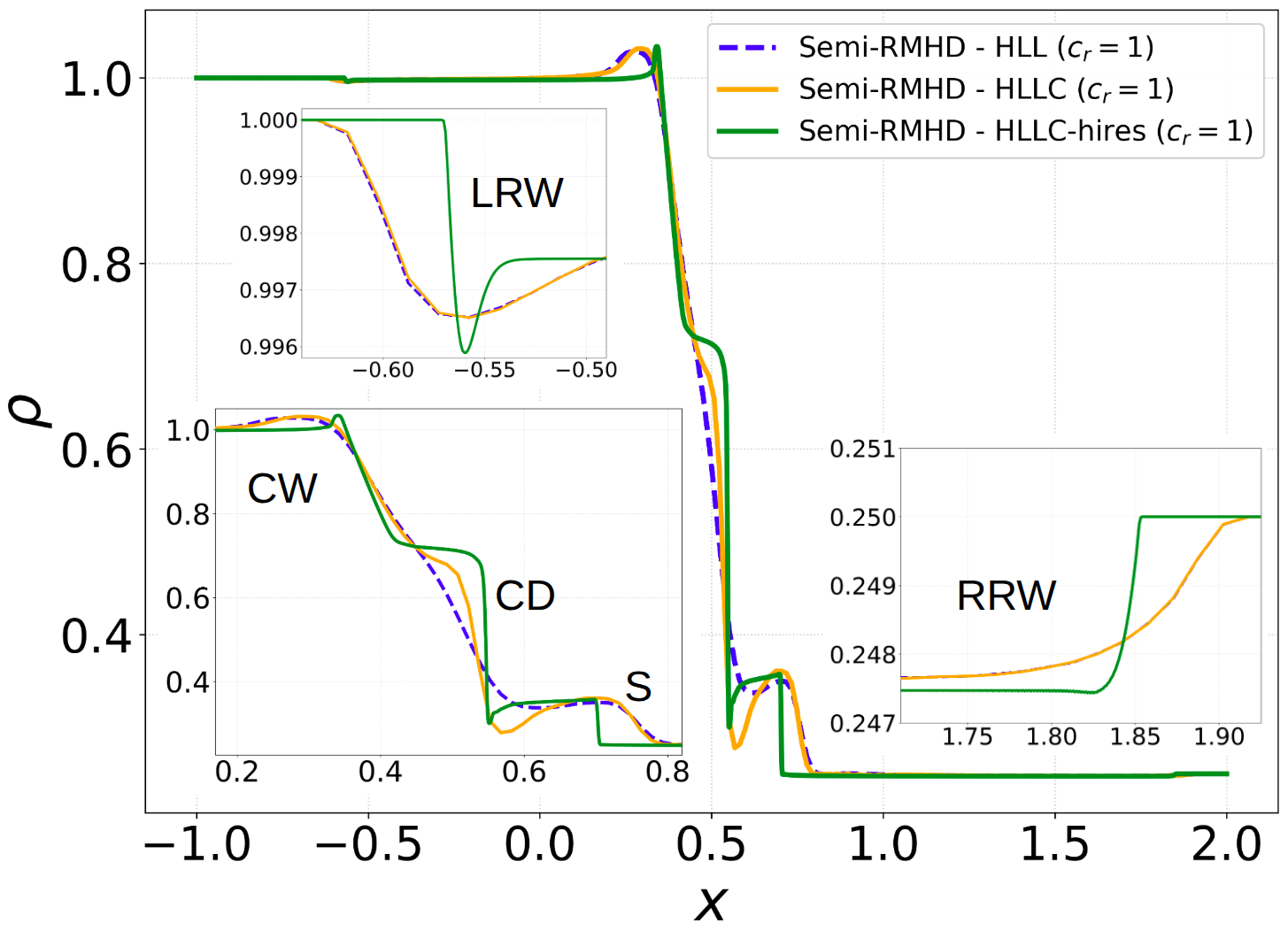}
\caption{Solutions for shock tube \emph{Test $1$} from Table \ref{table_1} using Semi-RMHD equations (and $c_r=1$) for density ($\rho$) vs $x$ after time t$=1.5$ are shown here. Two low resolution solutions with $200$ uniform cells in the domain using the HLL solver (blue dashed line) and the HLLC solver (orange solid line) have been displayed here . A high resolution solution with $3200$ uniform cells in the domain using HLLC solver (green solid line) have also been displayed here. The magnified inset plots resolve the $5$ waves - fast left-going rarfeaction wave (LRW), slow left-going compound wave (CW), contact discontinuity (CD), slow right shock (S) and a fast right-going rarefaction wave (RRW).}
\label{shock_test_1_hllc}
\end{figure*}

\begin{figure*}
\begin{multicols}{3}
    \includegraphics[width=0.99\columnwidth]{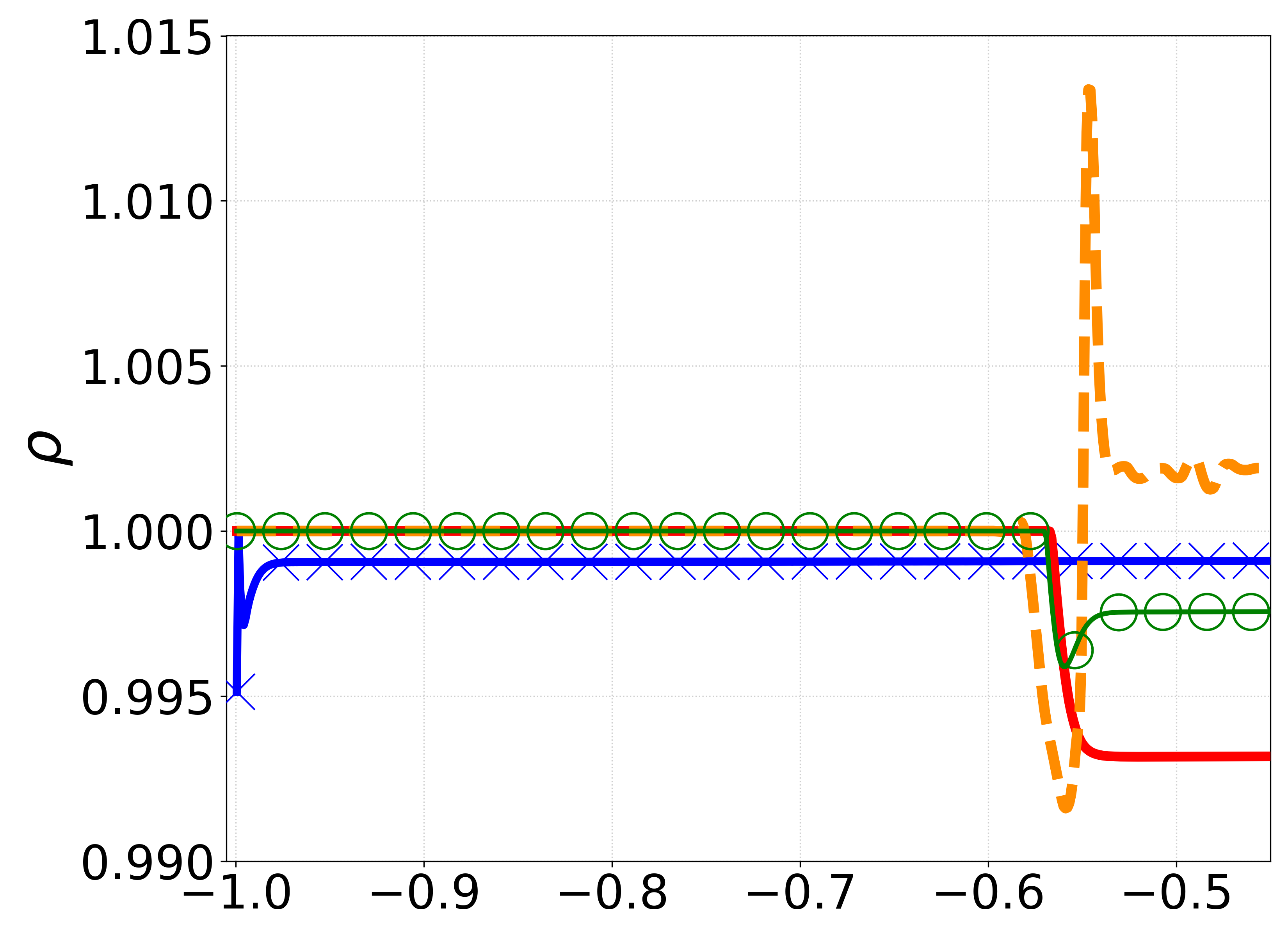}\par 
    \includegraphics[width=0.99\columnwidth]{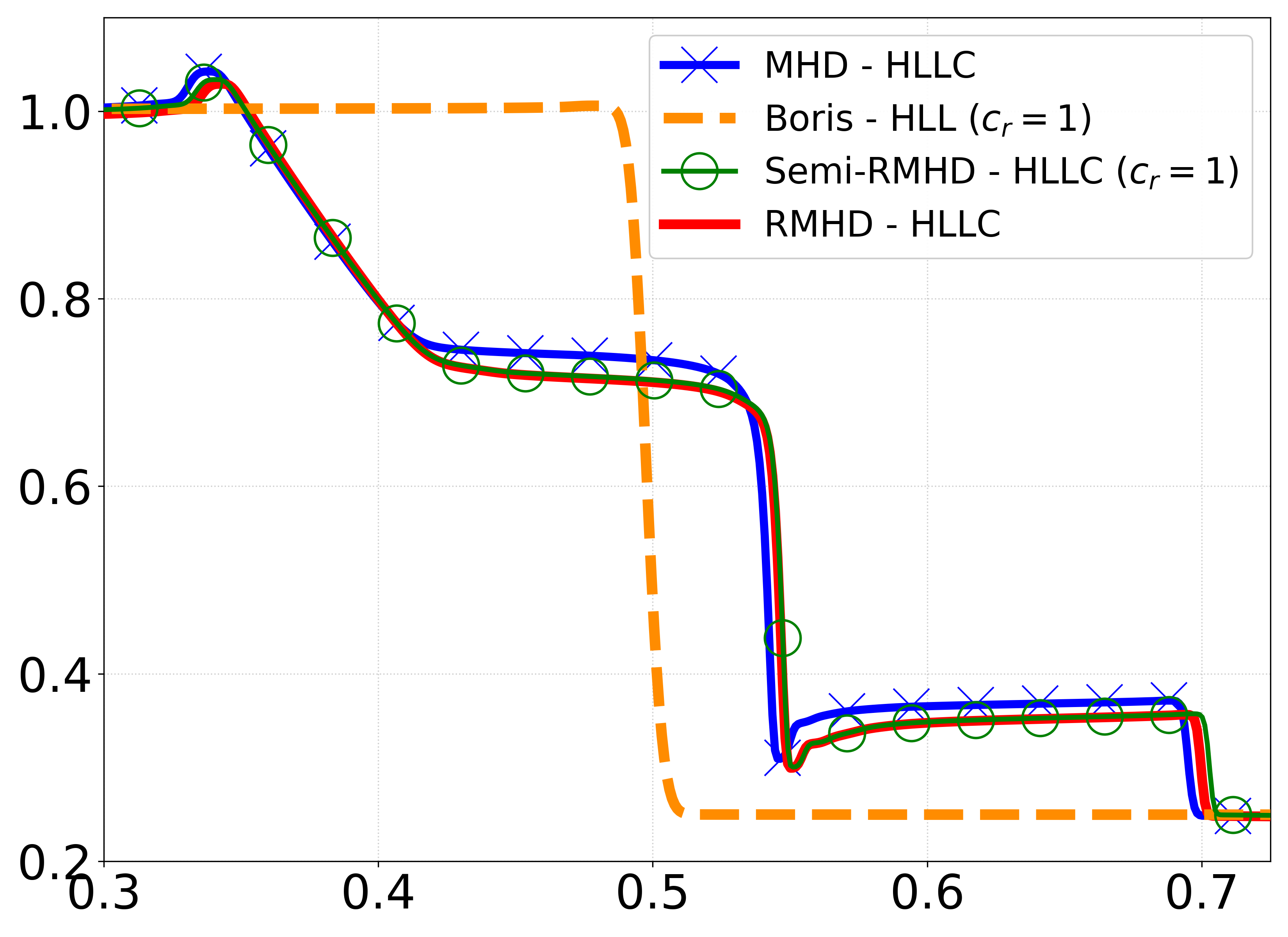}\par 
    \includegraphics[width=0.99\columnwidth]{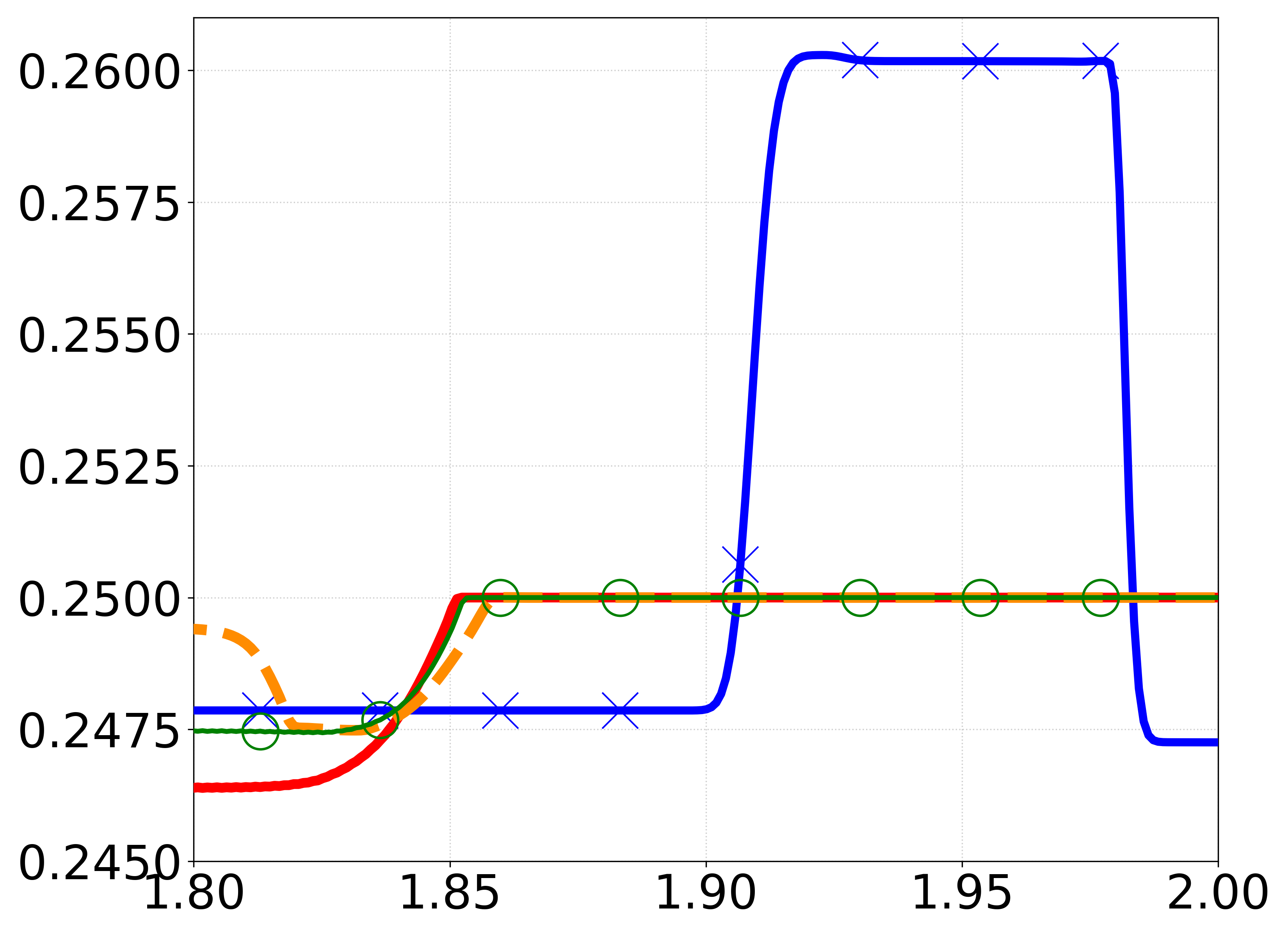}\par     
    \end{multicols}
\begin{multicols}{3}
    \includegraphics[width=0.99\columnwidth]{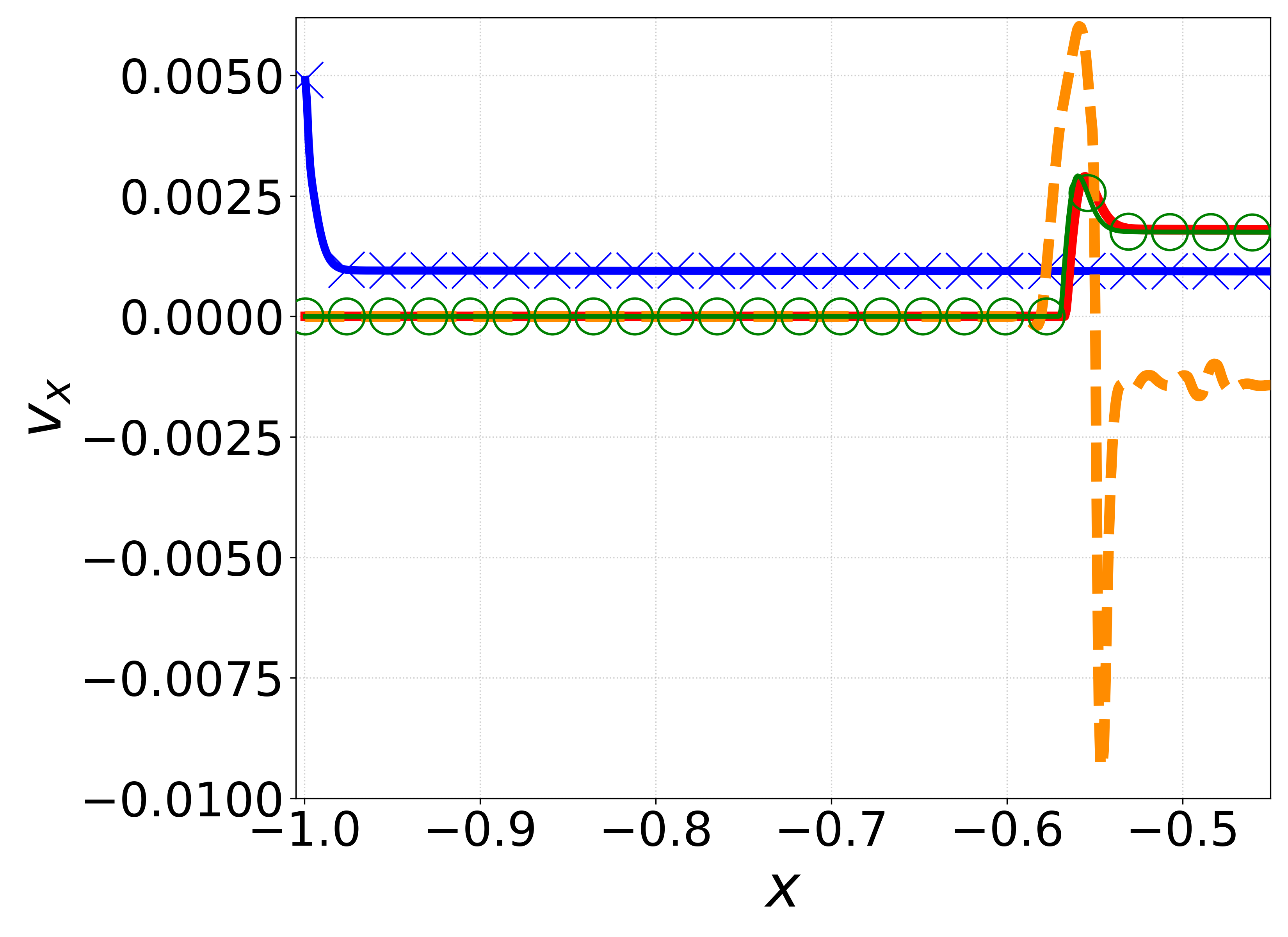}\par
    \includegraphics[width=0.99\columnwidth]{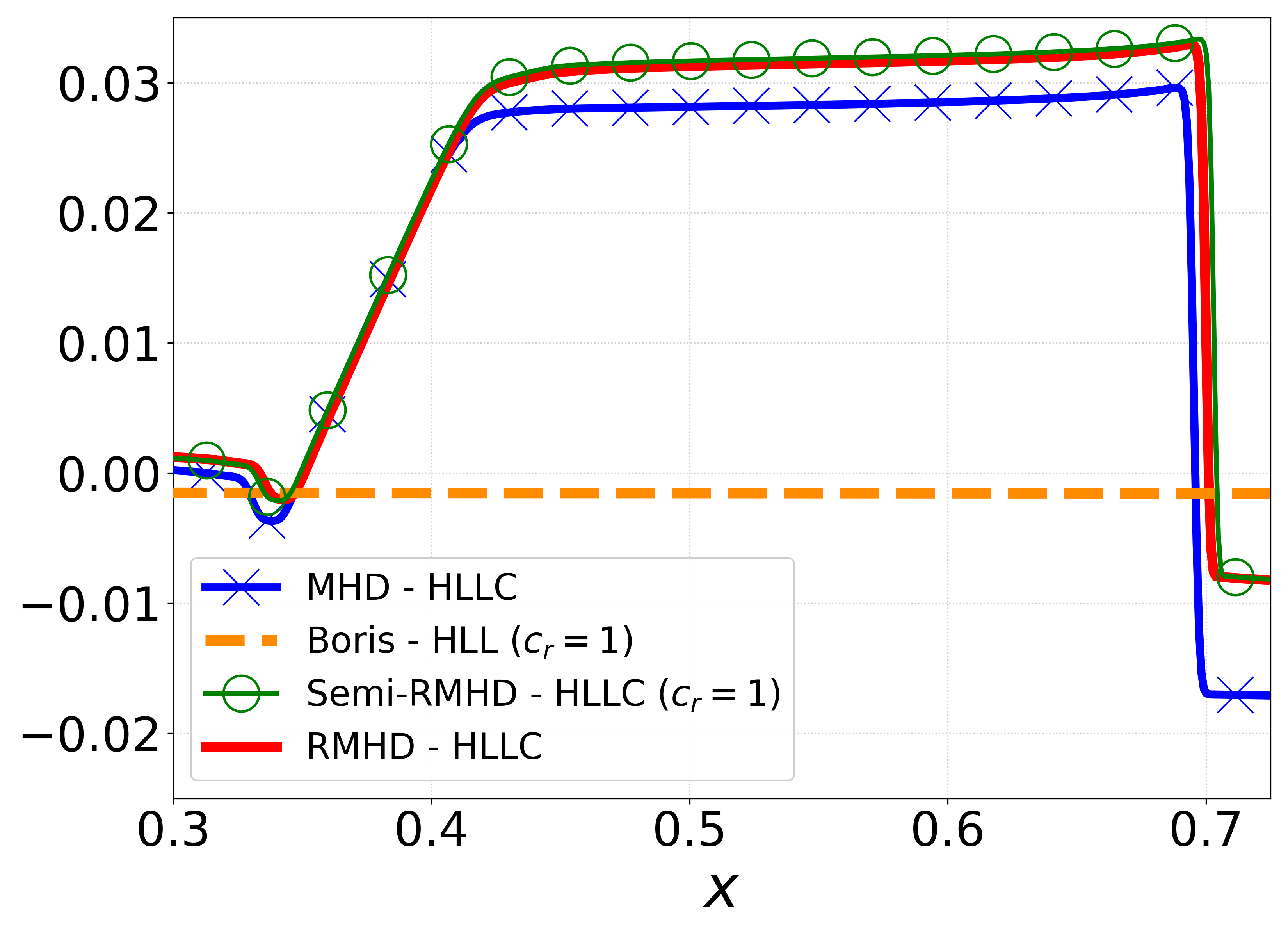}\par
    \includegraphics[width=0.99\columnwidth]{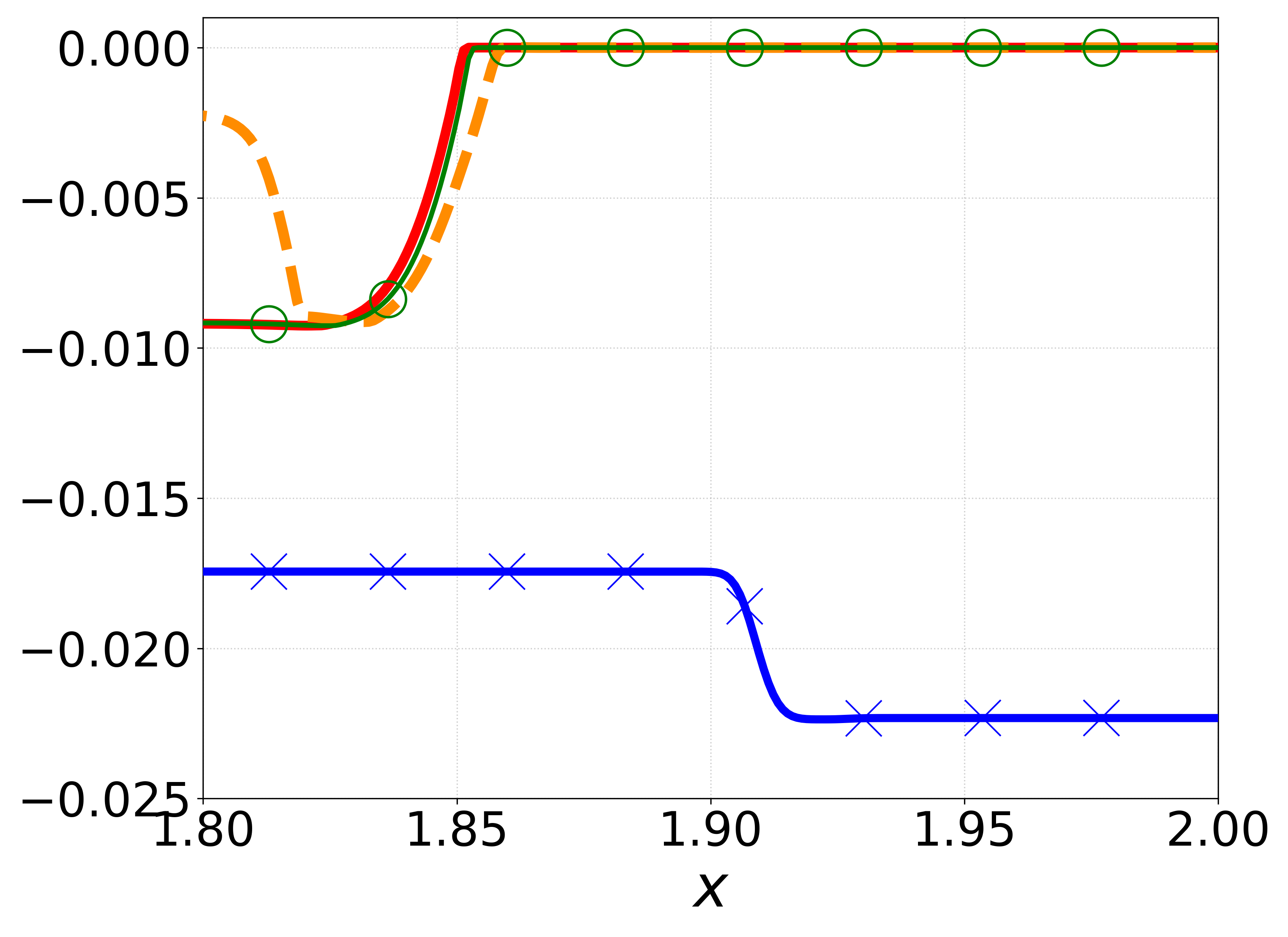}\par     
\end{multicols}
\caption{Solutions for shock tube \emph{Test $1$} from Table \ref{table_1} for density ($\rho$) (top) and $v_x$ (bottom) after time t$=1.5$ are shown here. The solutions displayed here were performed using MHD equations with HLLC solver (blue line with crosses), Boris-simplified equations ($c_r=1$) with HLL solver (orange dashed line), Semi-RMHD equations ($c_r=1$) with HLLC solver (green line with hollow circles) and RMHD equations with an HLLC solver (red solid line). The magnified left, middle and right regions are displayed as left, middle and right plots respectively showing the wave solutions in their respective regions. The solutions using Semi-RMHD equations with an HLLC solver are relatively similar to the solutions using RMHD equations for this test.}
\label{shock_test_1}
\end{figure*}

\begin{enumerate}
    \item \emph{HLL vs HLLC solver} :
        Fig.~\ref{shock_test_1_hllc} shows a high resolution ($3200$ cells) solution for $\rho$ using Semi-RMHD ($c_r=1$) with an HLLC solver, depicted with a green line. For this solution (green line), Fig.~\ref{shock_test_1_hllc} shows the $5$ waves (full plot and inset magnified plots) from left to right. These are: i) a fast left-going rarefaction wave (LRW) that looks like a compound wave, ii) a slow left-going compound wave (CW), iii) a contact discontinuity, iv) a slow right-going shock (S), and v) a fast right-going rarefaction wave (RRW). Fig.~\ref{shock_test_1_hllc} also shows two other low resolution solutions ($200$ cells) using Semi-RMHD HLL (blue dashed line) and HLLC solver (orange). Both these solutions show all the waves, but with significant numerical diffusion. However, the low resolution HLLC solution (orange line) clearly resolves the contact discontinuity better than the low resolution HLL solution (blue dashed solution). 
    \item \emph{Semi-RMHD vs other equations} :
        Fig.~\ref{shock_test_1} shows high resolution ($3200$ cells) solutions for $\rho$ and $v_x$ using MHD (blue line with crosses), Semi-RMHD ($c_r=1$) (green line with hollow circles), RMHD (red line) equations all three with an HLLC solver and Boris-simplified equations ($c_r=1$) with an HLL solver. The left, middle and right plots of both $\rho$ and $v_x$ show the magnified left, middle and right regions respectively. The description of the solutions based on the regions are as follows :
        \begin{itemize}
            \item \emph{Left and Right} - The left and right regions show the fast left-going (LRW) and right-going (RRW) rarefaction waves. MHD LRW and RRW have relatively faster speeds and thus are near the boundaries of the domain. The Boris-simplified LRW and RRW have speeds similar to the Semi-RMHD and RMHD solutions, but the Boris-simplified $\rho$ and $v_x$ solutions for the LRW and RRW differ significantly from the Semi-RMHD and RMHD cases. For both the LRW and RRW, the RMHD and Semi-RMHD solutions do not exactly match but they are fairly similar to each other.   
            \item \emph{Middle} - The middle region shows the slow compound wave (CW), contact discontinuity (CD) and slow shock (S). The Boris-simplified solutions for CW, CD and S are significantly different from the MHD, Semi-RMHD and RMHD solutions. The MHD solutions for $\rho$ and $v_x$ are similar to that of RMHD, however the Semi-RMHD solutions are relatively more similar to RMHD solutions than the MHD solutions. 
        \end{itemize}
        Boris-simplified solutions only match the Semi-RMHD and RMHD solutions for $v_y$, which is not shown in this Figure. 
\end{enumerate}

\subsubsection{Test 2}

The initial conditions for this test are similar to the first test with the exception of $B_x=0$ and a change in the values of $B_z$. This test is especially designed to check the validity of the HLLC solver for the case $B_x=0$ (Appendix \ref{bx_0}). This configuration has a domain $0.0 <$ x $< 1.0 $ with outflow boundary condition at both ends.  The adiabatic index is set to $\Gamma=2.0$.  All solutions are evolved until t$=0.4$. The configuration shows a  fast left-going rarefaction wave (LRW), a fast right-going shock (RS) and a contact discontinuity (CD). Since $B_x=0$, this contact discontinuity has continuous $P_{\rm tot}$ and $v_x$, but allows jumps in $P$, $v_y$, $v_z$, $B_y$ and $B_z$.

\begin{figure*}
\begin{multicols}{2}
    \includegraphics[width=0.9\linewidth]{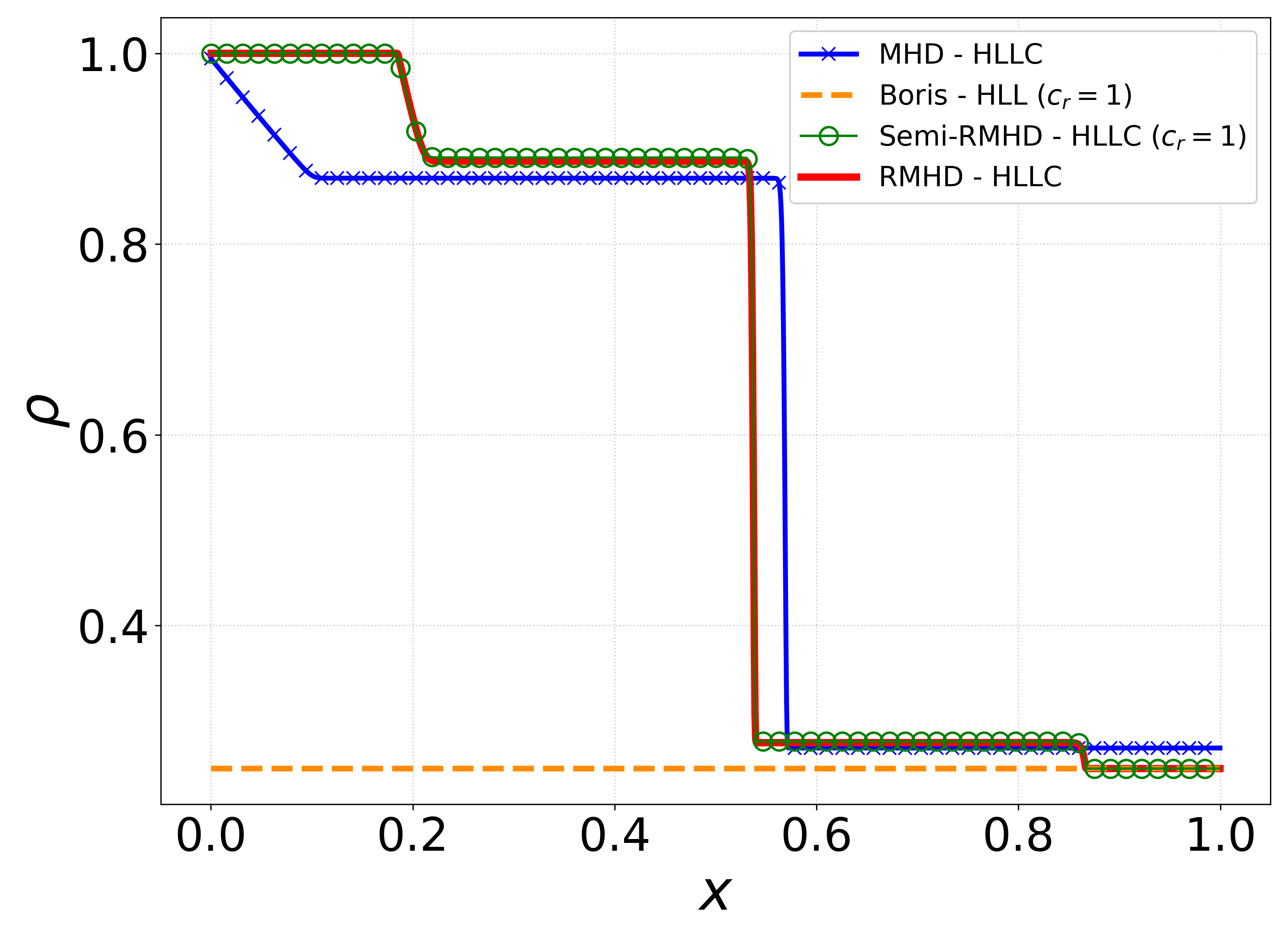}\par 
    \includegraphics[width=0.9\linewidth]{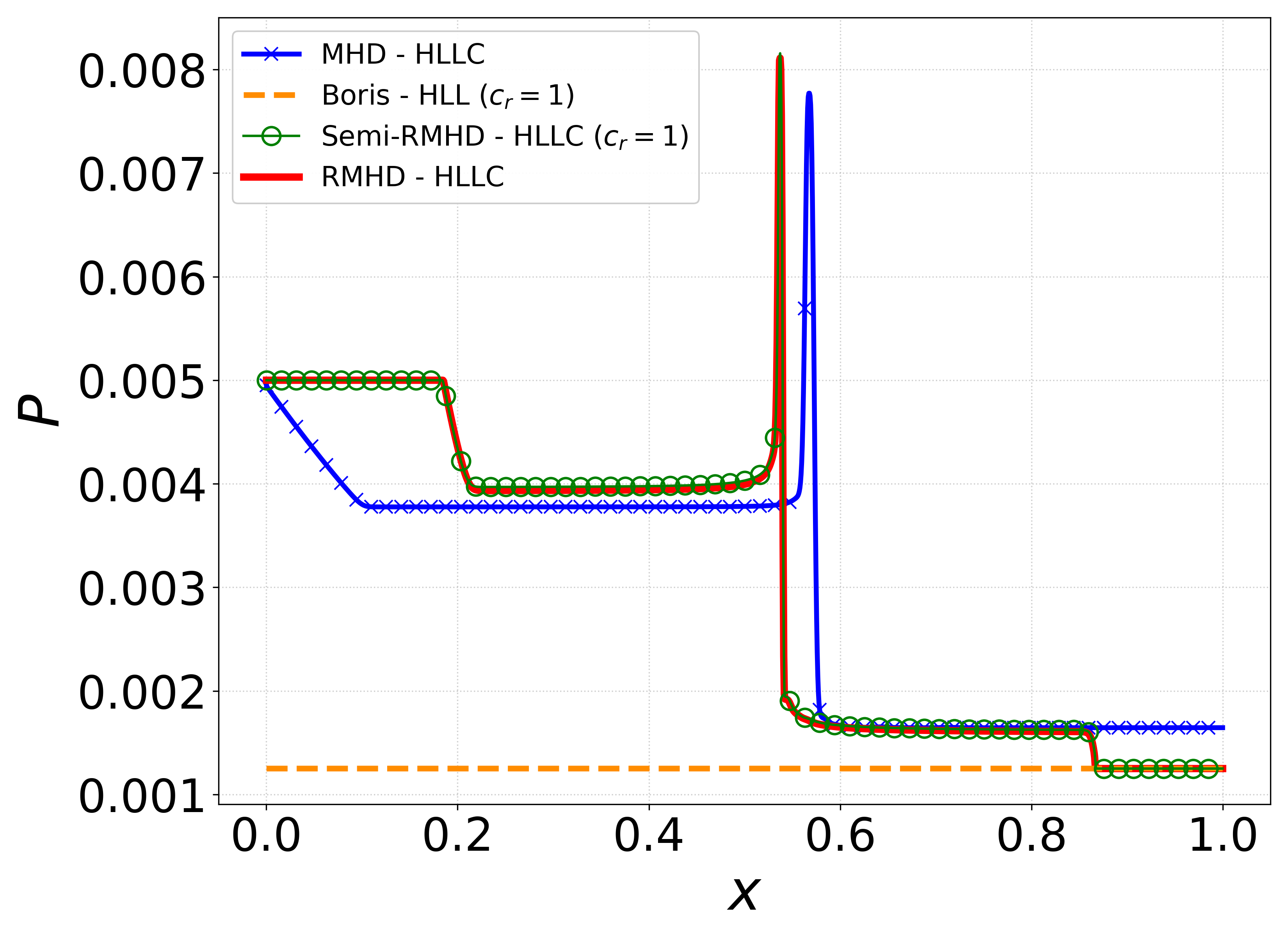}\par 
    \end{multicols}
\begin{multicols}{2}
    \includegraphics[width=0.9\linewidth]{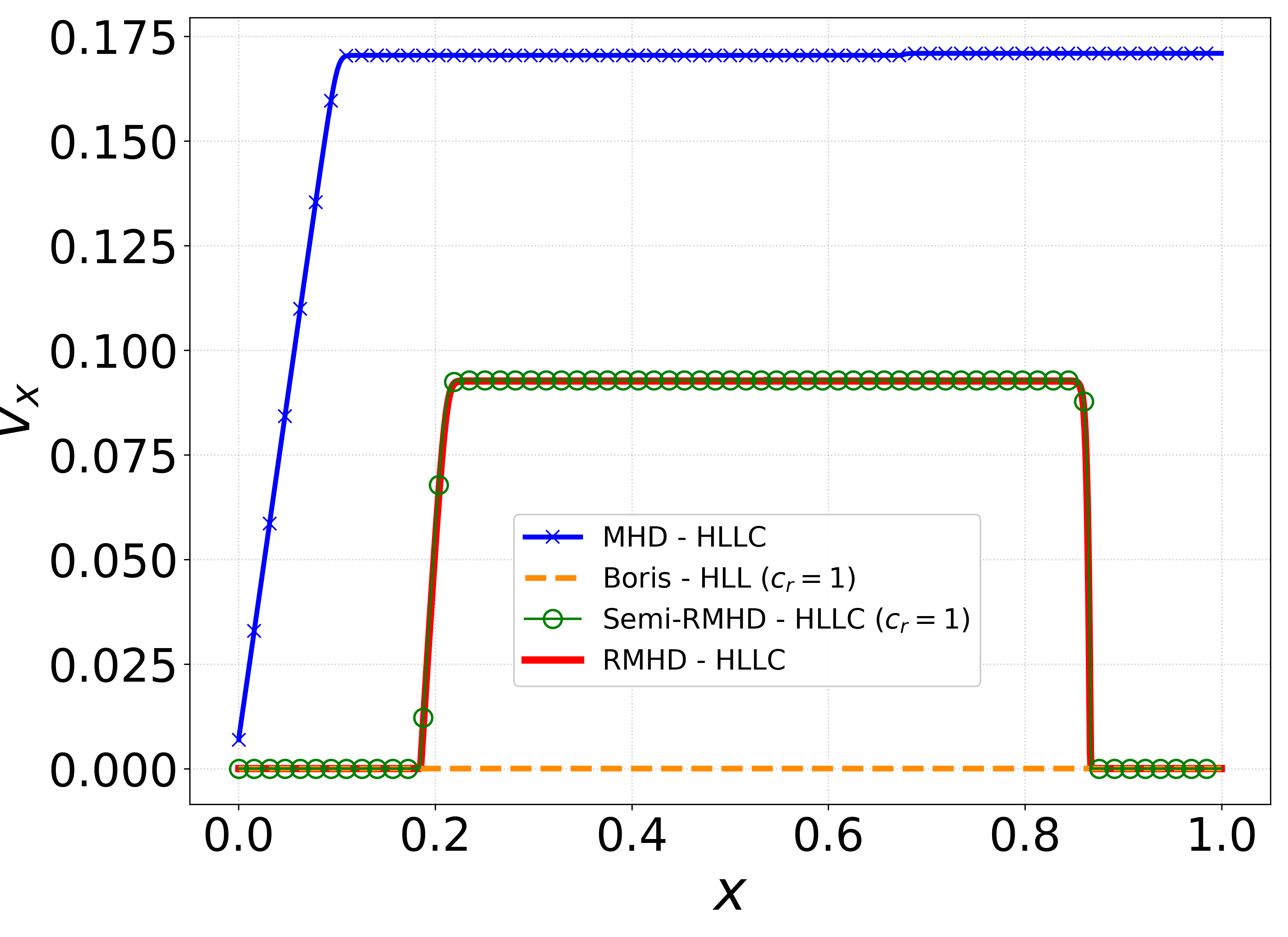}\par
    \includegraphics[width=0.9\linewidth]{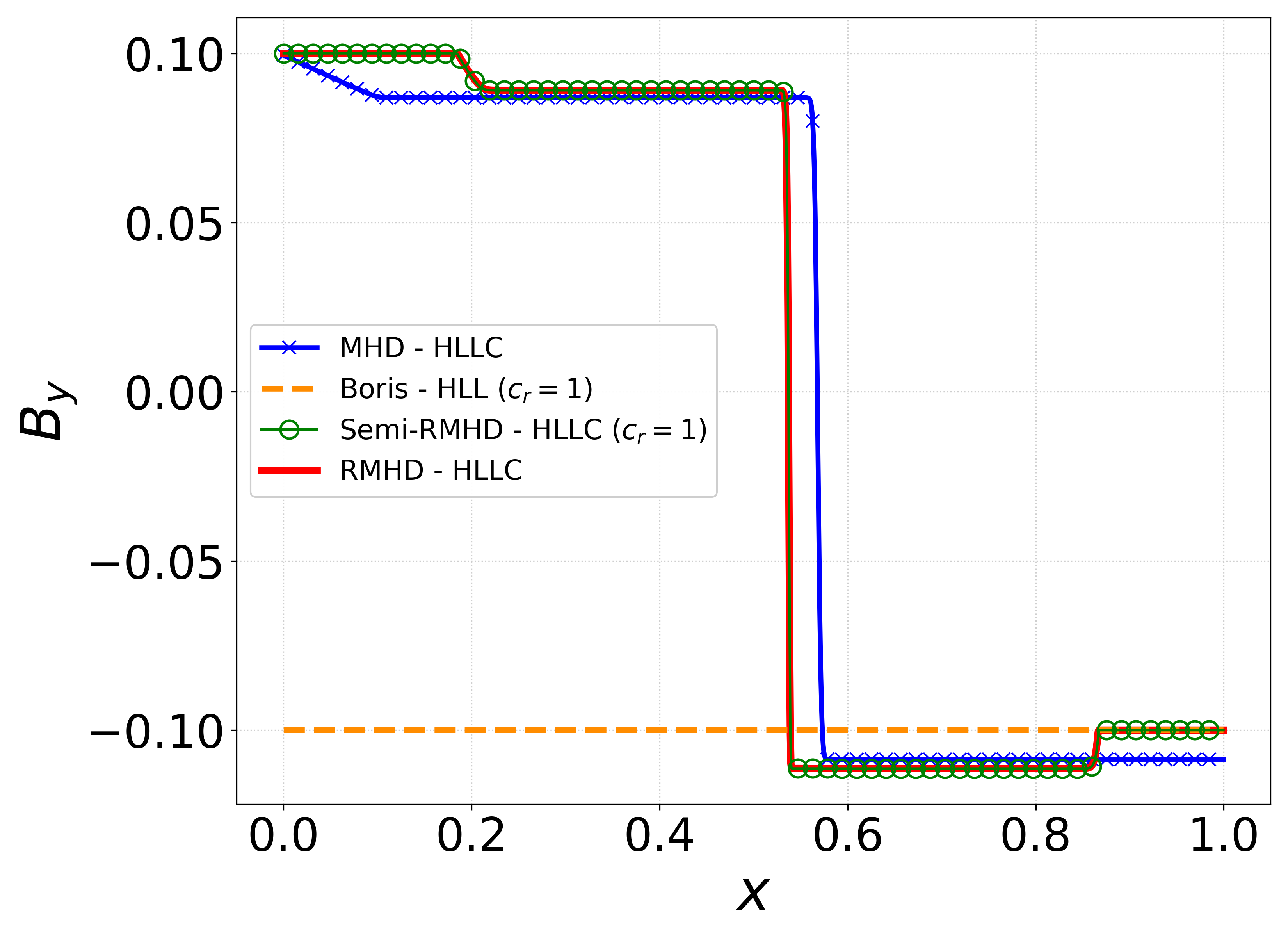}\par
\end{multicols}
\caption{Solutions for shock tube \emph{Test $2$} from Table \ref{table_1} for density ($\rho$), pressure $p$, $v_x$ and $B_y$ after time t$=0.4$ are shown here. The solutions displayed here were performed using MHD equations with HLLC solver (blue line with crosses), Boris-simplified equations ($c_r=1$) with HLL solver (orange dashed line), Semi-RMHD equations ($c_r=1$) with HLLC solver (green line with hollow circles) and RMHD equations with an HLLC solver (red solid line). Semi-RMHD equations with the new HLLC solver correctly models solutions similar to the solutions using RMHD equations even for the degenerate case $B_x=0$.}
\label{shock_test_2}
\end{figure*}

Fig.~\ref{shock_test_2} shows high resolution ($1600$ cells) solutions for $\rho, P, v_x, B_y$ using MHD (blue line with crosses), Semi-RMHD ($c_r=1$) (green line with hollow circles), RMHD (red line) equations all three with an HLLC solver and Boris-simplified equations ($c_r=1$) with an HLL solver. The Boris-simplified solutions do not match any of the other solutions. The MHD solutions and wave speeds for $\rho, P, B_y$  differ from the RMHD solutions. The $v_x$ values of the MHD solutions differ significantly from the RMHD solutions. Thus, the new Semi-RMHD HLLC solver correctly models the waves and produces solutions similar to the RMHD solutions for the degenerate $B_x = 0$ case. 

\subsubsection{Test 3}\label{ST_test_3}

This test is similar to the test $2$ of \cite{mignone_bodo_2006}. This configuration has a domain $-1.0 <$ x $< 2.0 $ with outflow boundary condition at both ends.  The adiabatic index is set to $\Gamma=5.0/3.0$.  All solutions are evolved until $t=1.7$. The configuration shows a fast left-going rarefaction wave (FLRW), a slow left-going rarefaction wave (SLRW), a contact discontinuity (CD), a slow right-going shock (SRS) and a fast right-going shock (FRS).

\begin{figure*}
\begin{multicols}{2}
    \includegraphics[width=0.9\linewidth]{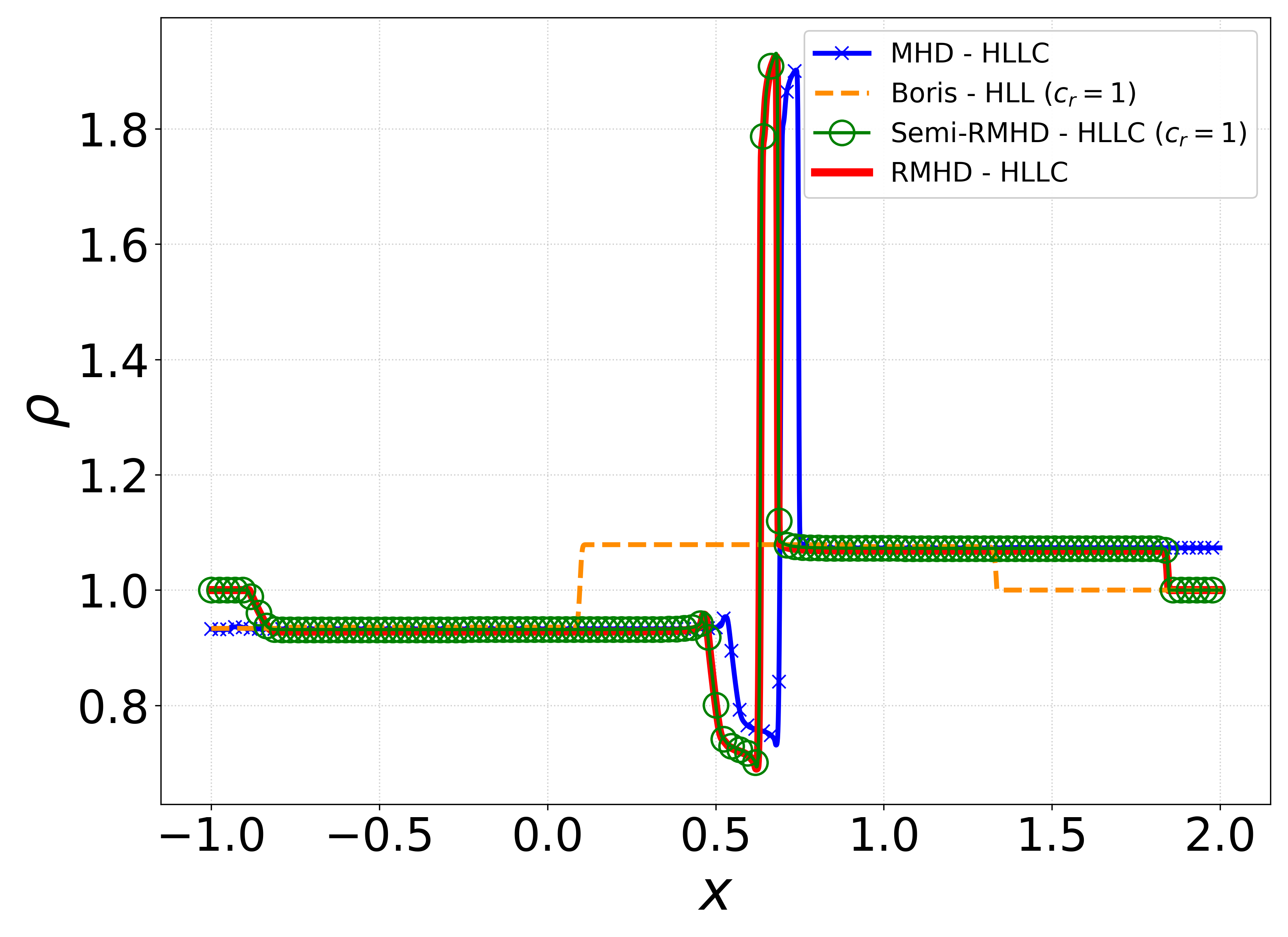}\par 
    \includegraphics[width=0.9\linewidth]{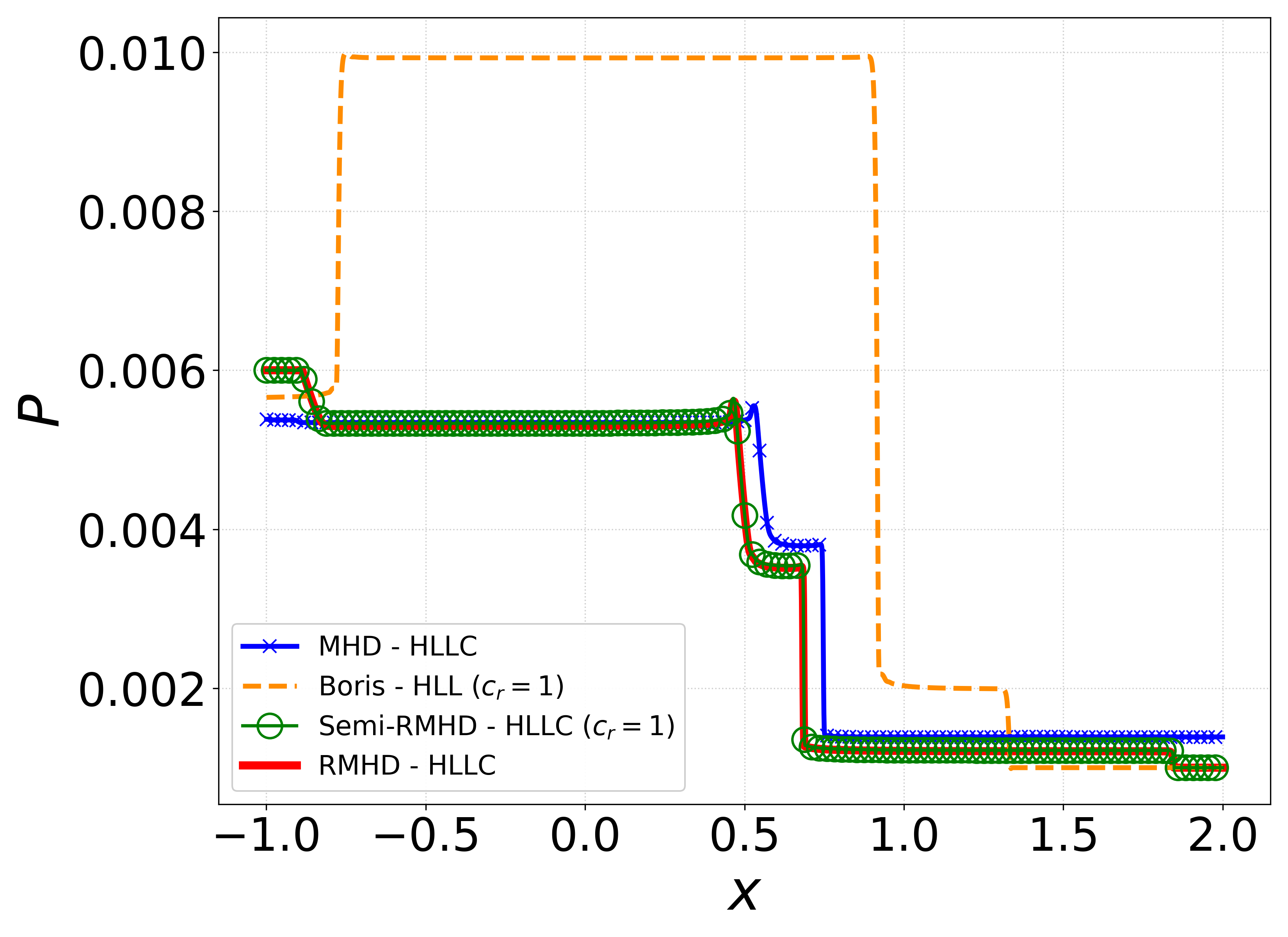}\par 
    \end{multicols}
\begin{multicols}{2}
    \includegraphics[width=0.9\linewidth]{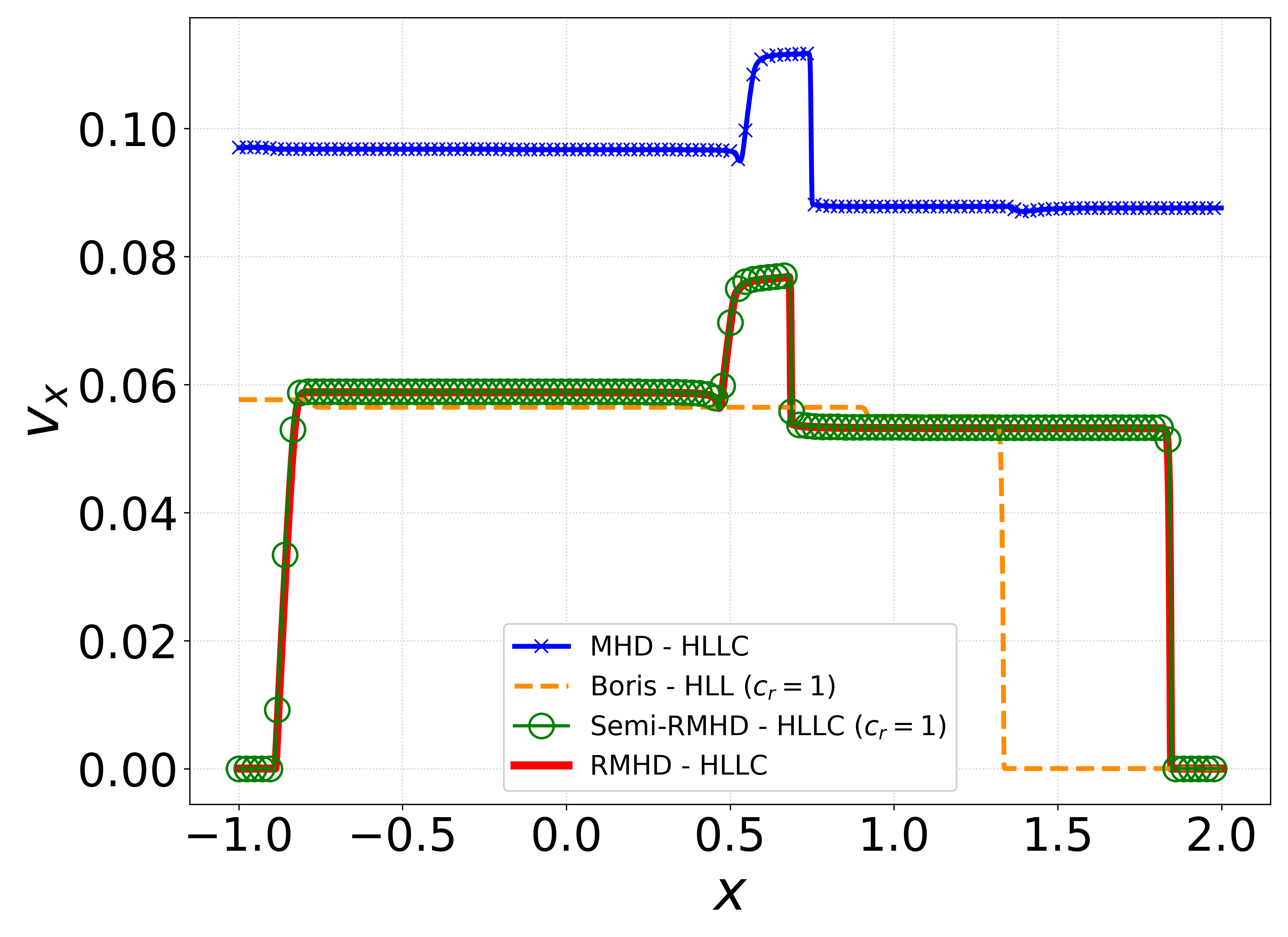}\par
    \includegraphics[width=0.9\linewidth]{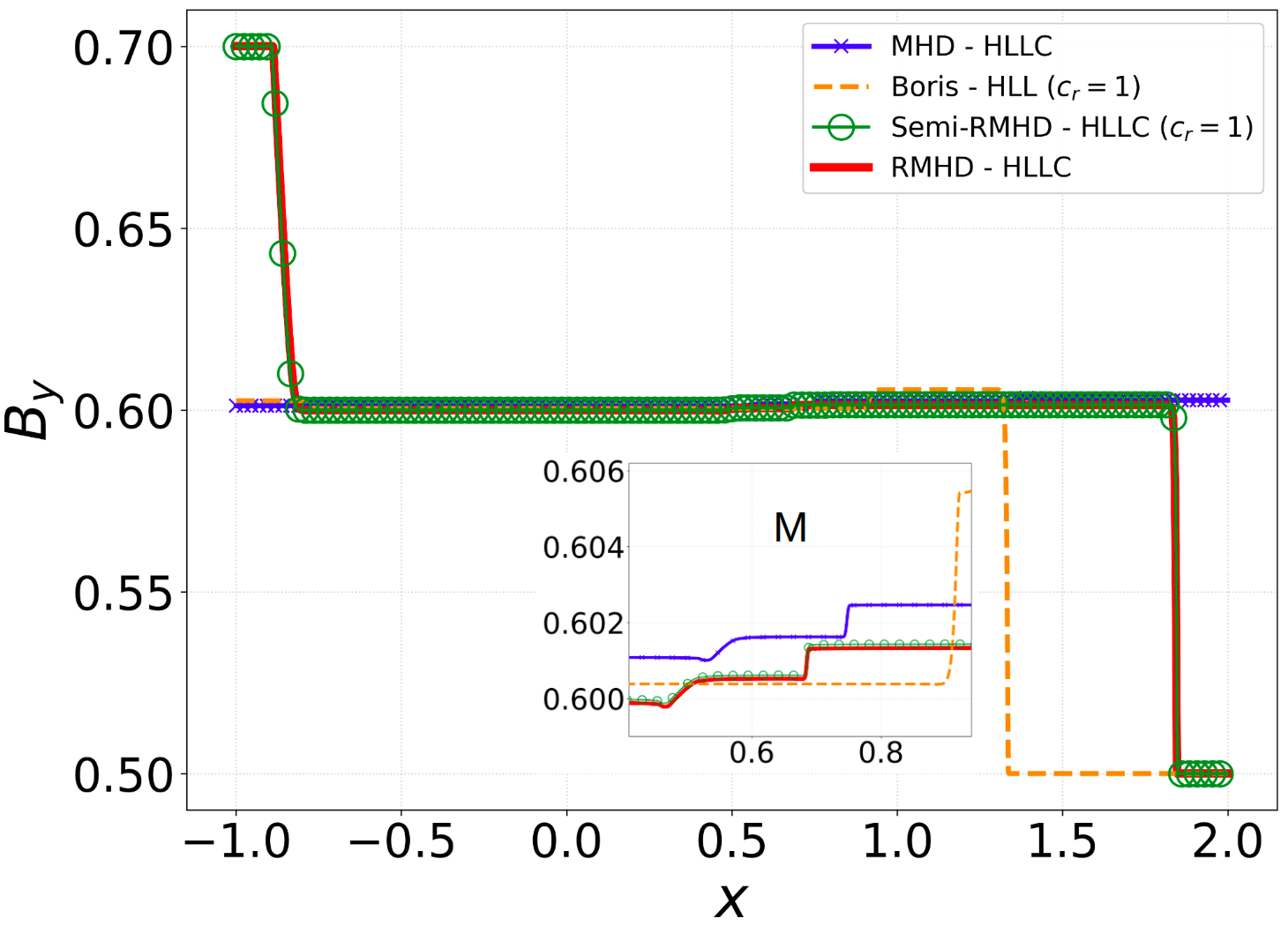}\par
\end{multicols}
\caption{Solutions for shock tube \emph{Test $3$} from Table \ref{table_1} for density ($\rho$), pressure $p$, $v_x$ and $B_y$ after time t$=1.7$ are shown here. The solutions displayed here were performed using MHD equations with HLLC solver (blue line with crosses), Boris-simplified equations ($c_r=1$) with HLL solver (orange dashed line), Semi-RMHD equations ($c_r=1$) with HLLC solver (green line with hollow circles) and RMHD equations with an HLLC solver (red solid line). The inset plot in $B_y$ shows a magnified image of the middle (M) region of the plot . The solutions  using Semi-RMHD equations with an HLLC solver are relatively similar to the solutions using RMHD equations for this test.}
\label{shock_test_3}
\end{figure*}

Fig.~\ref{shock_test_3} shows high resolution ($1600$ cells) solutions for $\rho, P, v_x, B_y$ using MHD (blue line with crosses), Semi-RMHD ($c_r=1$) (green line with hollow circles), RMHD (red line) equations all three with an HLLC solver and Boris-simplified equations ($c_r=1$) with an HLL solver. The Boris-simplified solutions do not match any of the other solutions or the speeds. The MHD solutions and wave speeds for $\rho, P, B_y$  differ from the RMHD solutions, especially for the fast waves. The $v_x$ values using MHD differ significantly from the RMHD solutions. The new Semi-RMHD HLLC solver correctly models the waves and produces solutions similar to the RMHD HLLC solutions.

\subsection{2D tests}

We perform the stationary charged vortex, circularly polarized alfven wave, 2D shock tube and cylindrical blast wave tests to evaluate the performance of the Semi-RMHD equations in two dimensional simulations. 

In order to perform all 2D tests, we have employed the constrained transport (CT) method \citep{Balsara1999,Ld2004,Gardiner2005} to control $\nabla \cdot \mathbf{B}$ errors.
The magnetic field components are evolved on their respective cell faces, while the electric field components are calculated at cell edges.  We use the UCT\_HLL prescription \citep{Zanna2003,Ld2004} to construct the edge-centered electric fields, in which a two-dimensional, four-state HLL Riemann solver combines the electromotive-force contributions from the four surrounding states, accounting for upwind propagation in both transverse directions. The face-centered magnetic fields are subsequently advanced using the discrete curl of the edge-centered electric fields. This staggered-field update preserves the discrete divergence-free condition to machine precision, provided the initial field satisfies this constraint. Cell-centered magnetic fields, when required, are obtained from the face-centered values. We have also performed the same 2D tests using the hyperbolic/parabolic generalized Lagrange multiplier (GLM) method \citep{Dedner2002,Mignone_Petros_2010} of divergence cleaning and obtained satisfactory results. However, only the results using CT method are presented here.

\subsubsection{Stationary charged vortex}

This is an exact equilibrium solution of the ideal RMHD equations first introduced by \cite{mignone_2019}. An equilibrium solution for RMHD  is described in \cite{mignone_2019} and also in Appendix \ref{stationary_charged_vortex}. The final static radial profiles for $E_r, v_z, B_\phi$ and $P$ are noted in eq.~(\ref{vortex_soln_rmhd}). As observed in eq.~(\ref{vortex_soln_rmhd}), all profiles $E_r, v_z, B_\phi$ and $P$ depend on $q_0$, which is the charge at $r=0$, while $P$ profile also depends on $P_0$, which is the pressure at $r=0$.  However, for an ideal Semi-RMHD system, radial derivative of the pressure (eq.~\ref{p_der}) changes to 
\begin{equation}\label{p_der_srmhd}
\frac{\partial P}{\partial r} = \frac{\rho v_{\phi}^2}{r}.
\end{equation}
Thus the radial derivatives for the differences in the RMHD pressure and Semi-RMHD pressure depend on 
\begin{equation}
    \frac{\partial}{\partial r} \left \lbrack (P)_{R} - (P)_{SR} \right\rbrack = \frac{\rho \gamma^2 v_{\phi}^4}{r} + \frac{\Gamma_1 P \gamma^2 v_\phi^2}{r}
\end{equation}
where $v_\phi^2$ and $P$ depends on $q_0$ and $P_0$ respectively. Thus a high $q_{0}$ and $P_0$ means relativistic velocities and sound speeds respectively and a higher deviation from Semi-RMHD. In Semi-RMHD, radial profiles for $E_r, B_z \text{  and  } v_\phi$ remain the same (eq.~\ref{vortex_soln_rmhd}), but the equilibrium pressure profile changes to 
\begin{equation}\label{SR_eq_soln}
    (P)_{SR} = P_0 + \frac{\rho q_0}{8}\ln{\left|\frac{(r^2 + 1 - \frac{q_0}{2})(1+\frac{q_0}{2})}{(r^2 + 1 + \frac{q_0}{2})(1-\frac{q_0}{2})}\right|}.
\end{equation}

We test the new Semi-RMHD solver in PLUTO using the above setup. A Cartesian grid is used with a domain x , y $\in$ $[-10,10]$, to carry out computations with resolution $N\times N$ zones and evolve the system until $t=10$. Boundary values are fixed to the equilibrium solution throughout the integration. VANLEER limiter is used and CFL is set to $0.4$. Density is set to $\rho=1$ everywhere, while the chosen value of the sound speed ($a_0$) is used to define the pressure $P=P_0$ at $r=0$.

\begin{figure*}
\begin{multicols}{3}
    \includegraphics[width=0.98\linewidth]{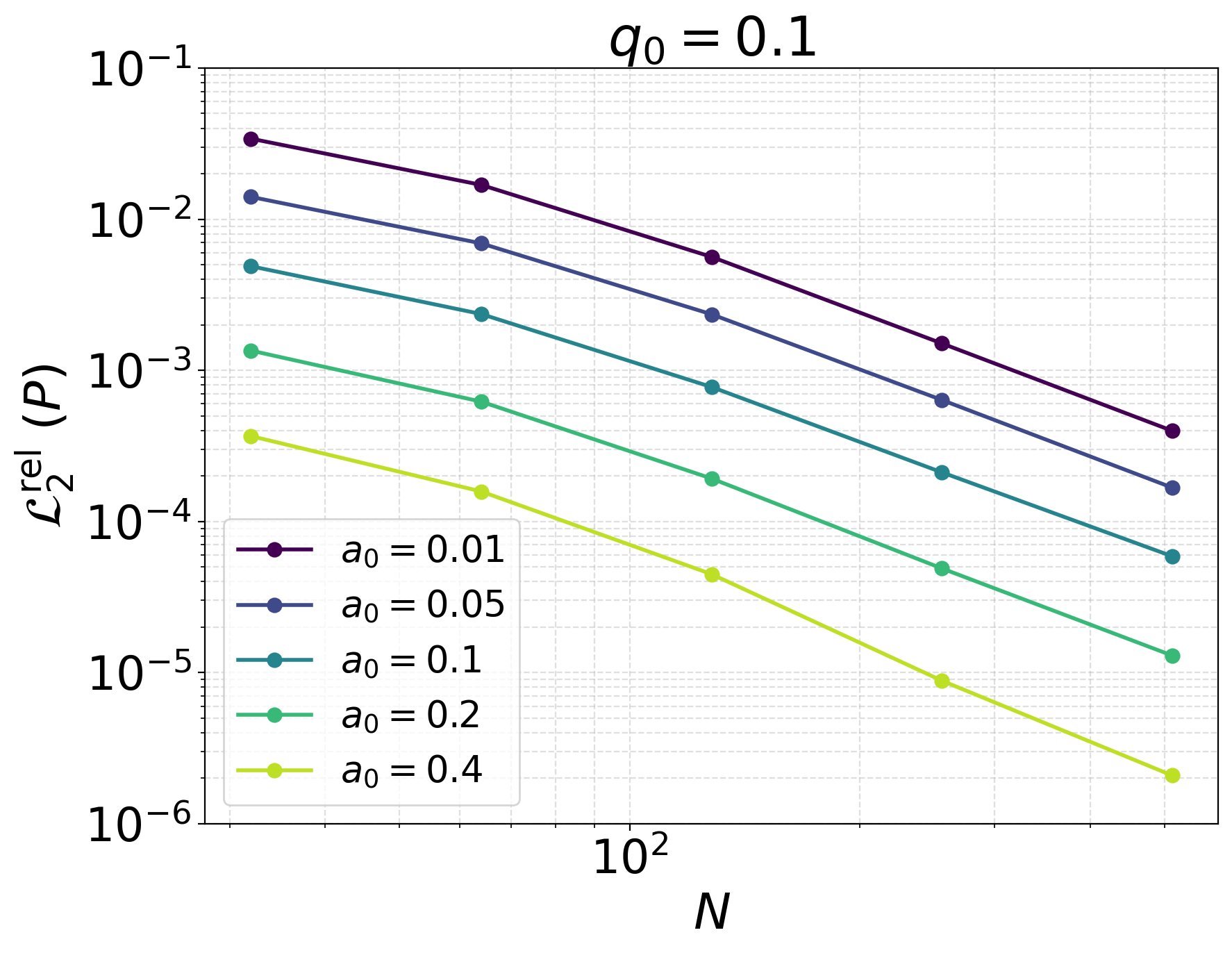}\par 
    \includegraphics[width=0.98\linewidth]{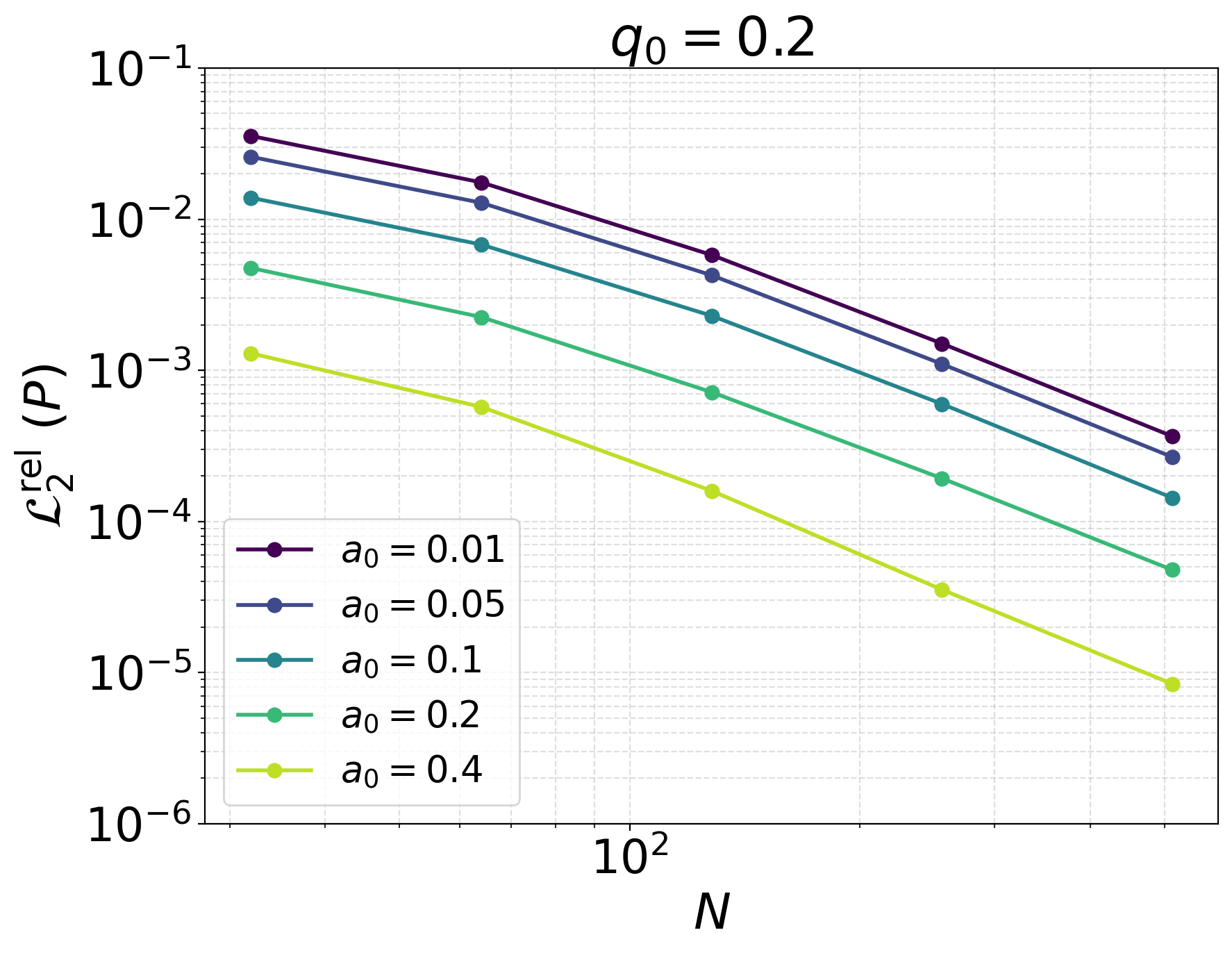}\par 

    \includegraphics[width=0.98\linewidth]{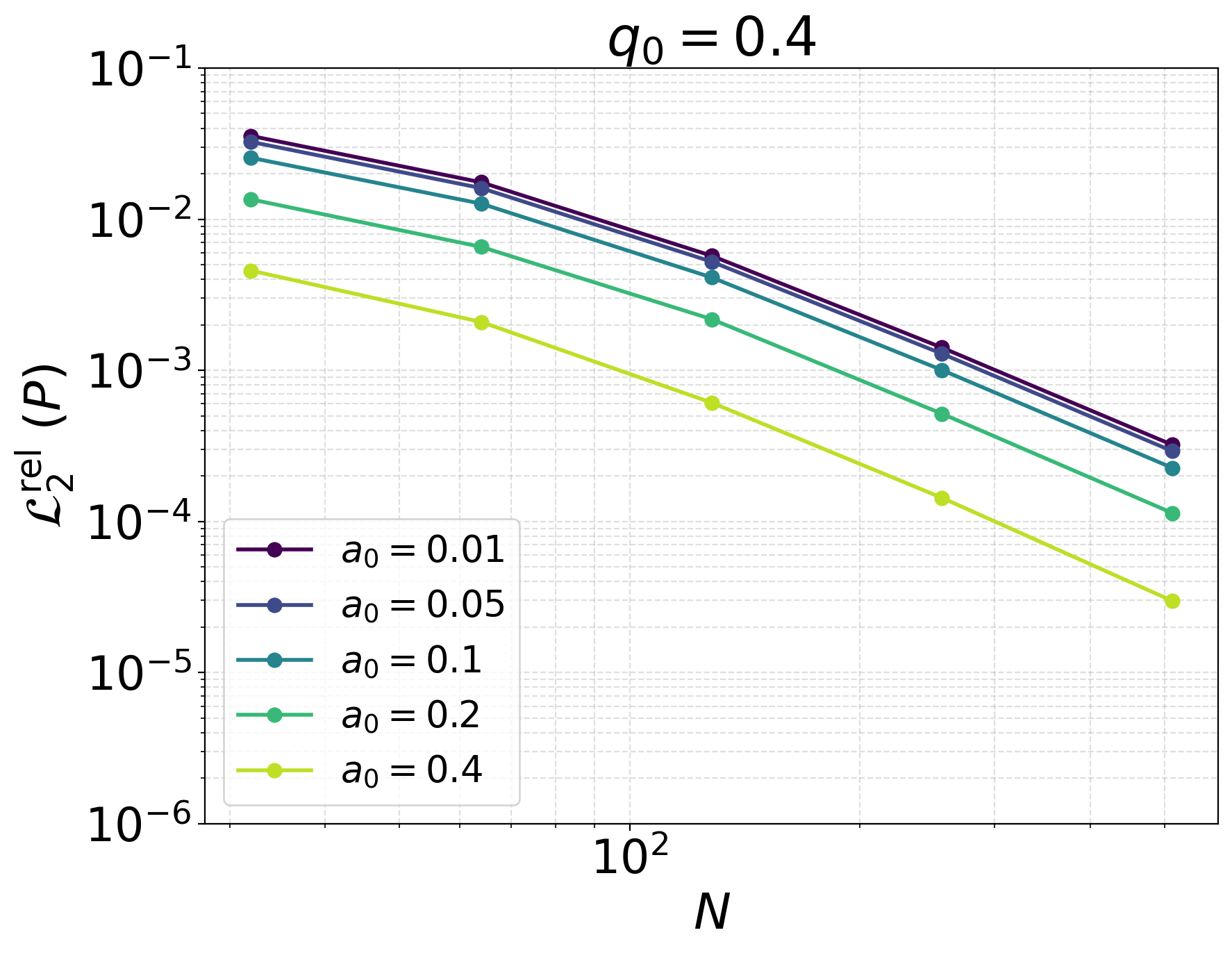}\par    
\end{multicols}
\caption{For the \emph{Stationary charged vortex} test, three plots show the behaviour of $\mathcal{L}^{\rm rel}_2$ ($P$) (comparison of Semi-RMHD equilibria with Semi-RMHD HLL solver solutions) with resolution for five $a_0$ and three $q_0$ values - $q_0=0.1$ (left), $q_0=0.2$ (middle) and $q_0=0.4$ (right). All the simulations are evolved until $t=10$.}
\label{charged_vortex_0}
\end{figure*}

For the first test, we set the initial conditions and the boundary conditions to the Semi-RMHD equilibrium solution ((eq.~\ref{vortex_soln_rmhd}) but with pressure profile (eq.~\ref{SR_eq_soln})). The simulation is then evolved using the Semi-RMHD HLL solver to assess numerical convergence. Fig.~\ref{charged_vortex_0} plots $\mathcal{L}^{\rm rel}_2$ ($P$) (comparison of Semi-RMHD numerical pressure after $t=10$ with analytical Semi-RMHD pressure profile) with resolution ($N$) for a range of $q_0$ and $a_0$ values. The results demonstrate numerical convergence across the range of $q_0$ and $a_0$ values considered although the $\mathcal{L}^{\rm rel}_2$ ($P$) values may differ across this range.

\begin{figure*}
\begin{multicols}{2}
    \includegraphics[width=0.95\linewidth]{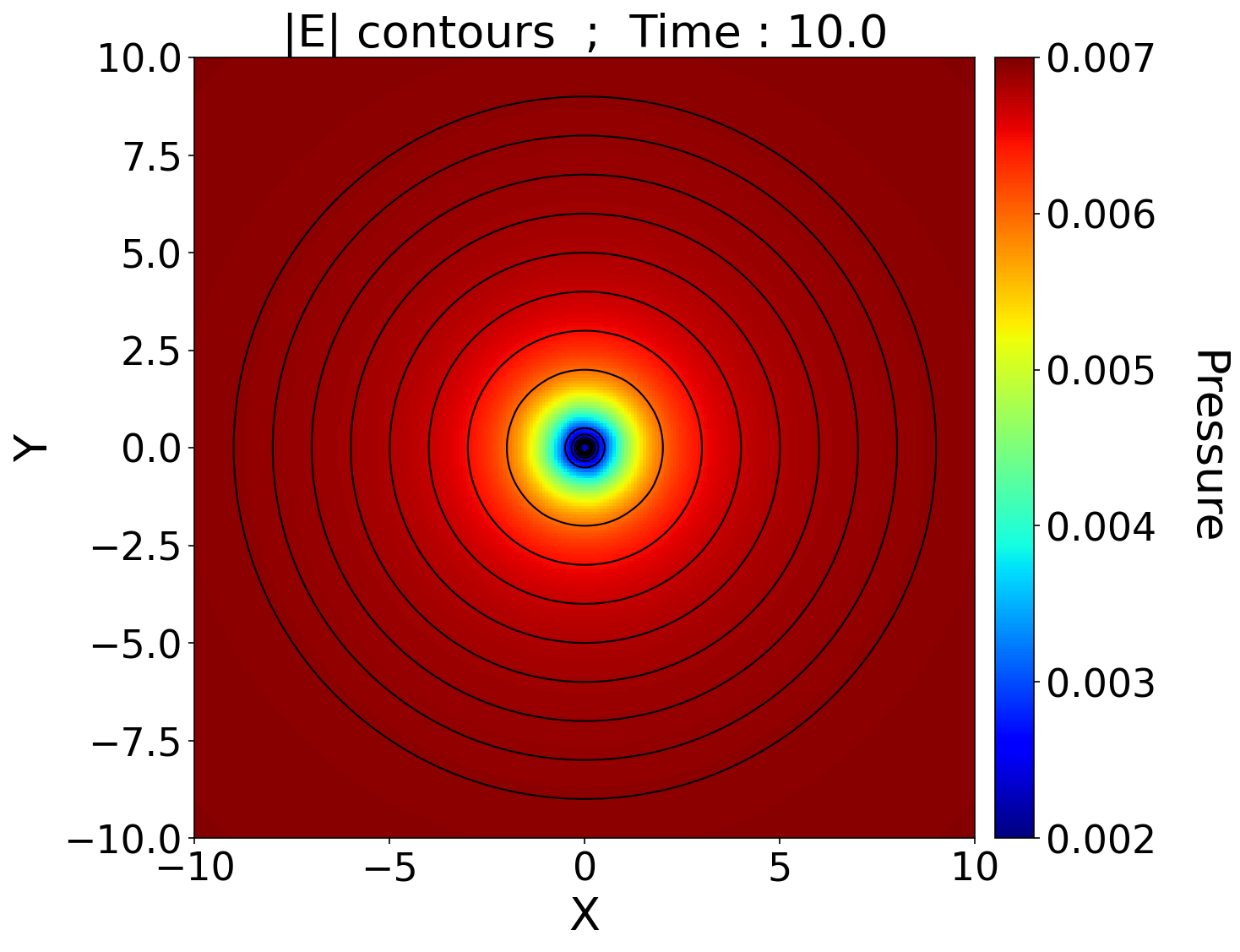}\par 
    \includegraphics[width=0.95\linewidth]{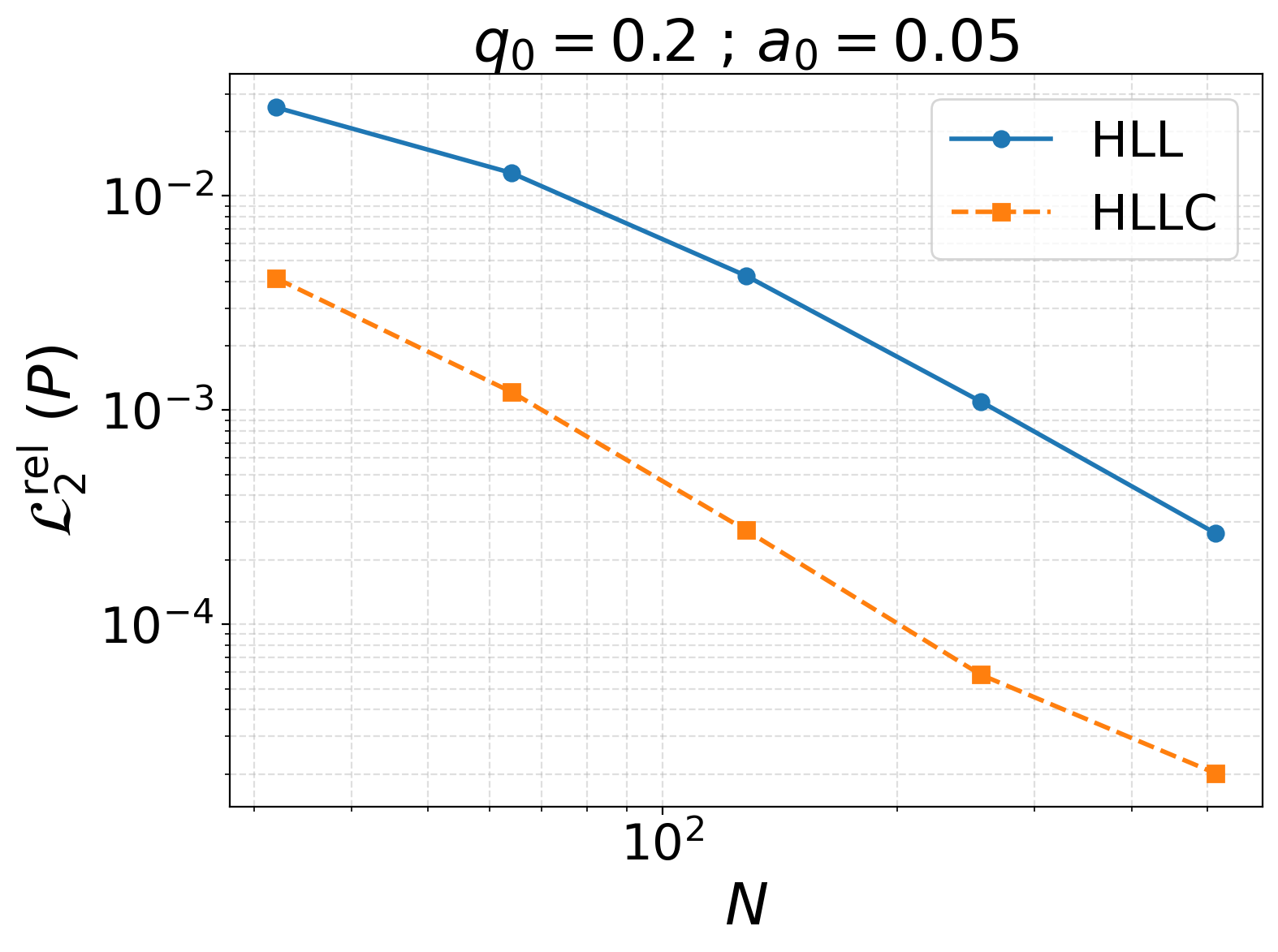}\par 
\end{multicols}
\caption{\emph{Charged vortex} equilibrium solution with $q_0=0.2$ and $a_0=0.05$ is used to test the Semi-RMHD solver in PLUTO. The solutions are run till $t=10$. Radial pressure profile and $|\mathbf{E}|$ contours ($(q_0/2)r_k /(r_k^2 + 1)$ where $k=1,...,9$) are shown in the left plot for resolution N$\times$N $=$ $256\times256$. $\mathcal{L}^{\rm rel}_2$ ($P$) (comparing Semi-RMHD numerical pressure after $t=10$ and analytical RMHD pressure) are shown in the right plot for the HLL (blue solid lines with circles) and HLLC (orange dotted lines with squares) solvers.}
\label{charged_vortex_1}
\end{figure*}

For the second test, we set the initial conditions and the boundary conditions to the RMHD equilibrium solution (eq.~\ref{vortex_soln_rmhd}). We run the RMHD equilibrium solution with $q_0=0.2$ and $a_0=0.05$ till time $t=10$ using the Semi-RMHD HLL and HLLC solvers. The left plot of Fig.~\ref{charged_vortex_1} shows the pressure profile and electric field contours for a solution using the Semi-RMHD HLL solver and N$=256$. The right plot of Fig.~\ref{charged_vortex_1} shows the $\mathcal{L}^{\rm rel}_2$ ($P$) which compares the simulation Semi-RMHD pressures to the analytical RMHD pressure profile $(P)_{R}$ (eq.~\ref{vortex_soln_rmhd}) plotted for different resolutions. The $\mathcal{L}^{\rm rel}_2$ ($P$) reduces with resolution showing the agreement between the solutions. The HLLC solvers show lower $\mathcal{L}^{\rm rel}_2$ ($P$) values than the HLL solvers due to less diffusion. 

\begin{figure*}
\begin{multicols}{3}
    \includegraphics[width=0.98\linewidth]{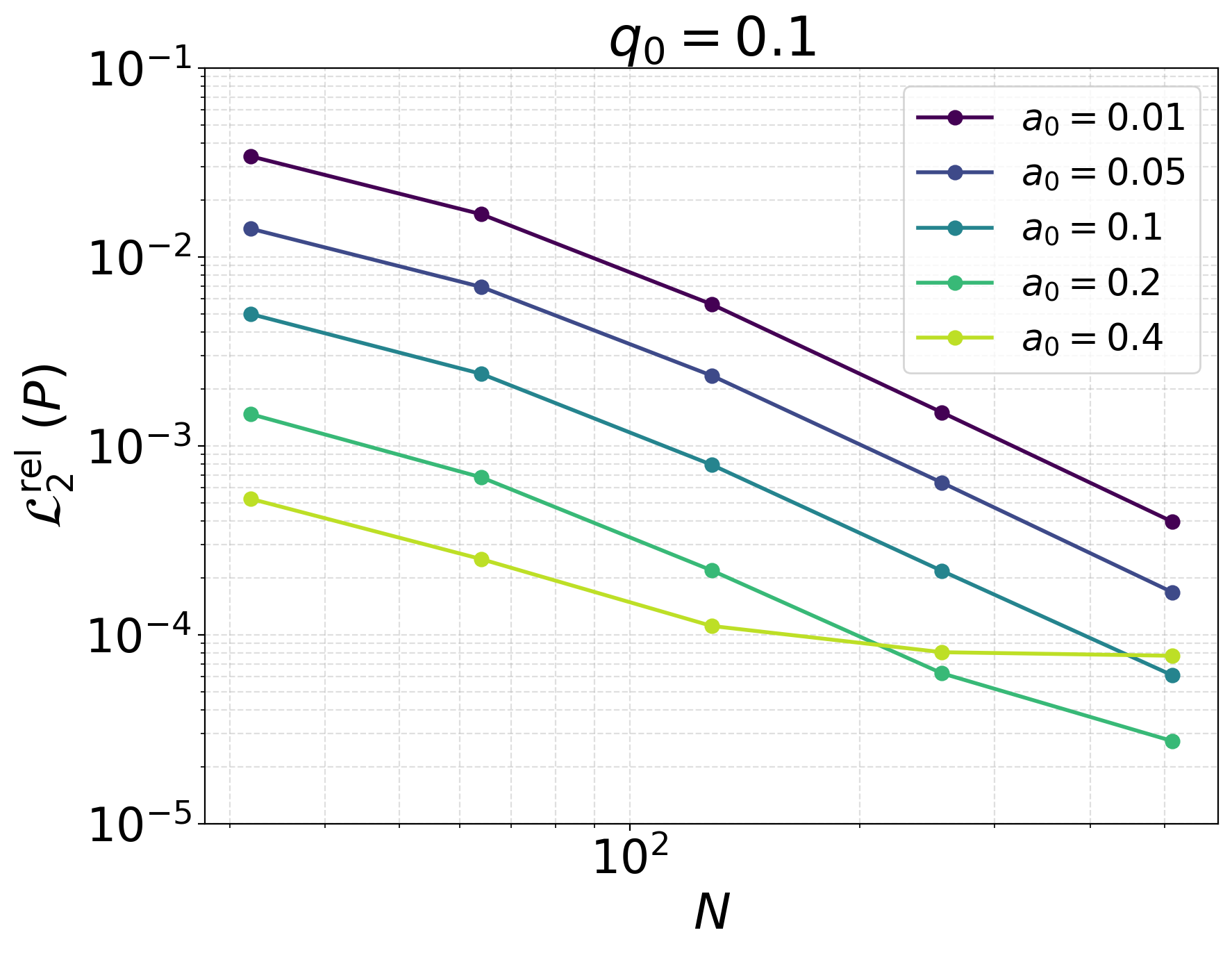}\par 
    \includegraphics[width=0.98\linewidth]{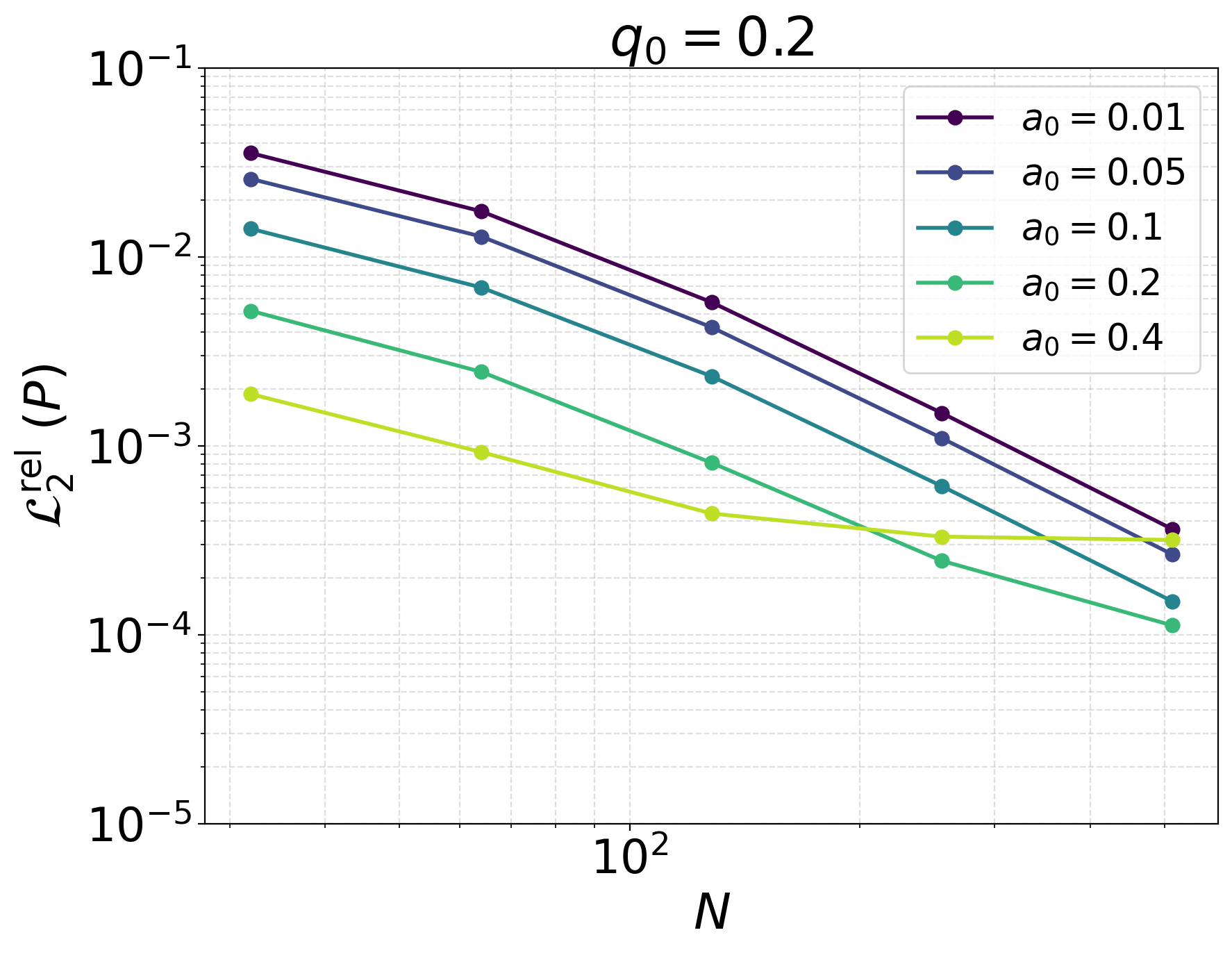}\par 

    \includegraphics[width=0.98\linewidth]{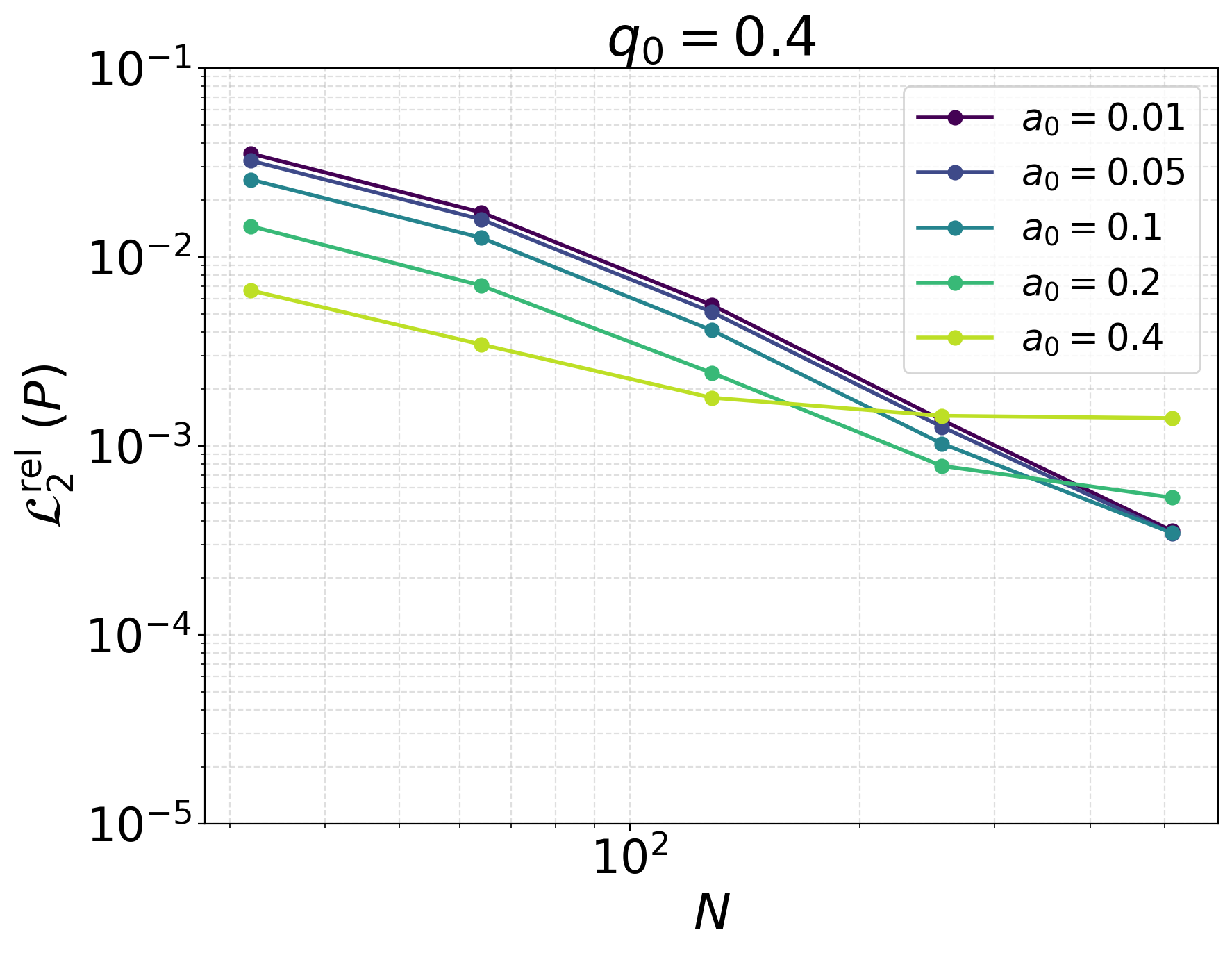}\par    
\end{multicols}
\caption{For the \emph{Stationary charged vortex} test, three plots show the behaviour of $\mathcal{L}^{\rm rel}_2$ ($P$ (comparison of RMHD equilibria with Semi-RMHD HLL solver solutions) with resolution for five $a_0$ and three $q_0$ values - $q_0=0.1$ (left), $q_0=0.2$ (middle) and $q_0=0.4$ (right). All the simulations are evolved until $t=10$.}
\label{charged_vortex_2}
\end{figure*}

Similar to the second test, the third test compares the RMHD equilibria with the Semi-RMHD HLL solvers for a range of $q_0$ and $a_0$ values. Fig.~\ref{charged_vortex_2} plots $\mathcal{L}^{\rm rel}_2$ ($P$) (comparison of Semi-RMHD numerical pressure after $t=10$ with analytical RMHD pressure profile) with resolution ($N$) for a range of $q_0$ and $a_0$ values. All the simulations are evolved until $t=10$. Unlike the results for Fig.~\ref{charged_vortex_0}, comparison of RMHD equilibria with the Semi-RMHD HLL solver shows numerical as well as model errors. Thus by comparing directly with Fig.~\ref{charged_vortex_0}, we can identify that the convergence of $\mathcal{L}^{\rm rel}_2$ ($P$) comparing the Semi-RMHD solver and the RMHD equilibria deviates for $a_0=0.4$ (for all $q_0$ values), $a_0=0.2$ (for $q_0=0.2,0.4$) and $a_0=0.1$ (for $q_0=0.4$). This behaviour is expected as both  relativistic velocities and sound speeds would make the Semi-RMHD numerical solutions deviate from the RMHD analytical solutions.

\subsubsection{Circularly polarized Alfv\'en wave}

This test examines the propagation of circularly polarized Alfv\'en waves along a uniform background magnetic field $\mathbf{B_0}$ in a 1D or 2D domain subject to periodic boundary conditions. \cite{Zanna_2007} proposed this test for RMHD. We follow \cite{Zanna_2007} and derive the Alfv\'en speed of the circularly polarized waves for the Semi-RMHD equations. The initial conditions assume a constant $\rho$, $P$ and $B_x=B_0$. Let the normalized amplitude of the wave be $\eta$. The transverse components of the magnetic field are written as 
\begin{equation}
    B_y = \eta B_0 \cos [k(x-v_A^{\prime} t)], \ \ \ \ B_z = \eta B_0 \sin [k(x-v_A^{\prime} t)],
\end{equation}
where $v_A^{\prime}$ is the Alfv\'en speed of the circularly polarized waves and $k$ is the wavevector. We also assume $v_x=0$ for simplicity. Thus, from the induction equation (from eq.~\ref{cons_source}), we get
\begin{equation}
    v_y = -v_A^{\prime} B_y/B_0, \ \ \ \ v_z = -v_A^{\prime} B_z/B_0.
\end{equation}
The electric field derived from eq.~(\ref{dimensionless_E}) is $E_y=v_A^{\prime} B_z$, $E_z= -v_A^{\prime} B_y$ and $E_x=0$. Thus, the quantities $v^2 = \eta^2 (v_A^{\prime})^2$, $B^2=B_0^2(1+\eta^2)$, and $E^2=\eta^2(v_A^{\prime})^2B_0^2$ are constant. Now, from the transverse components of the momentum equation (from eq.~\ref{cons_source}), we can derive
\begin{equation}
    v_A^{\prime} = \sqrt{\frac{B_0^2}{\rho + \frac{B_0^2}{c_r^2}}},
\end{equation}
which is the dimensionless Semi-RMHD Alfv\'en speed for the circularly polarized waves. 

\begin{figure*}
\begin{multicols}{2}
    \includegraphics[width=0.9\linewidth]{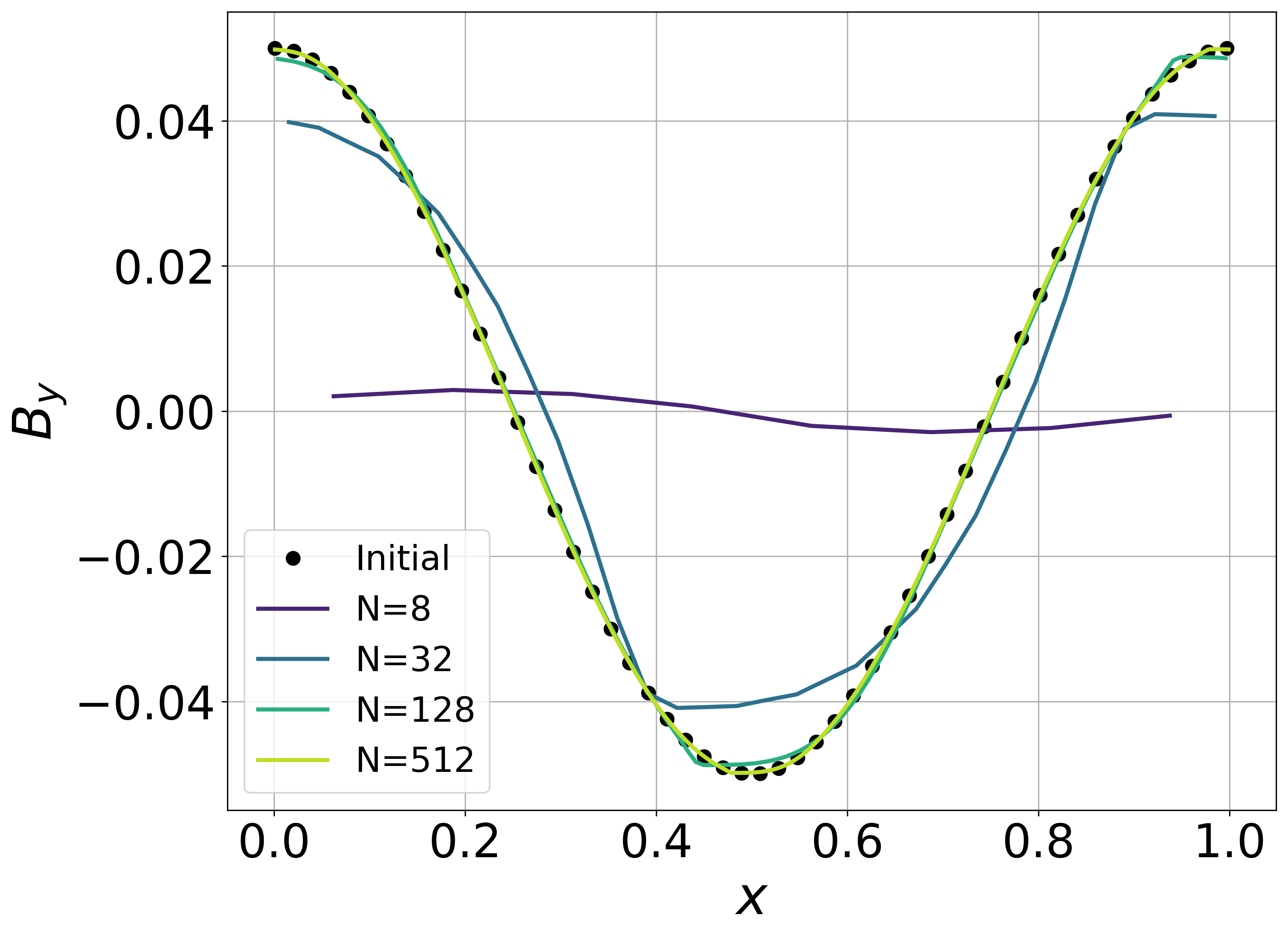}\par 
    \includegraphics[width=0.9\linewidth]{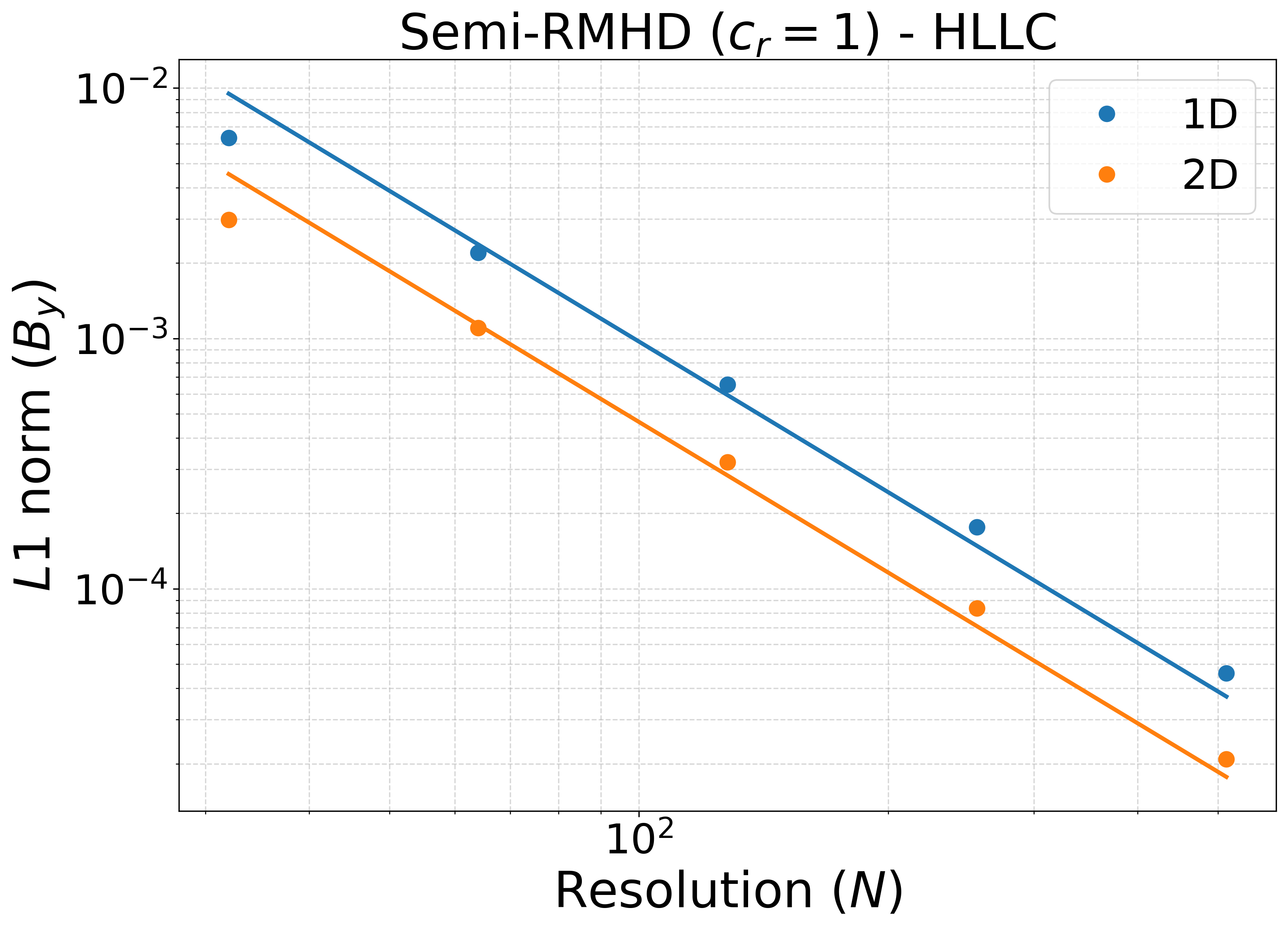}\par 
    \end{multicols}
\caption{Results for the 1D and 2D \textit{circularly polarized Alfv\'en wave test} are plotted here. The left plot shows the initial reference (black points) and the final solution after $4$ wave periods for resolutions $N=8,32,128,512$ for the 1D test. The right plot shows the L1 norm ($B_y$) between the initial reference and the final solution after $4$ time periods as a function of resolution for the 1D (blue points) and 2D (orange points) test. L1 norm ($B_y$) values are fitted with a $C\times N^{-2}$ line to show agreement with second order accuracy for the 1D (blue line) and 2D (orange line) test.}
\label{cp_alfven}
\end{figure*}

The circularly polarized Alfv\'en waves are an exact nonlinear solution to the Semi-RMHD equations. Thus, this test is useful to check the spatial and temporal accuracy of a numerical scheme, by comparing the initial reference and the final solution after a few periods. All the tests described in the following text were performed with the Semi-RMHD HLLC solver. For the 1D test, we have a domain of x $\in$ $[0.0,1.0]$ with N zones. The 1D test performed here assumes the initial conditions $\rho=1$, $P=0.005$, $B_0=1$, $\Gamma=4/3$ and $\eta=0.05$. VANLEER limiter is used and CFL is set to $0.8$. Thus, for $c_r=1$, we have $v_A^{\prime}=1/\sqrt{2}$ and time period $T=L/v_A^{\prime}=\sqrt{2}$. The left plot of Fig.~\ref{cp_alfven} shows the initial $B_y$ and the final solution of $B_y$ at different resolutions propagating for $4$ periods ($t=4\sqrt{2}$) after the initial condition. The lower resolutions show significant diffusion and dispersion errors, which progressively reduce as resolution increases. The right plot of Fig.~\ref{cp_alfven} shows the L1 norm ($B_y$) for $5$ different resolutions, where 
\begin{equation}\label{L1_norm}
    \text{L1 norm } (B_y) = \frac{1}{N_x N_y N_z} \sum^{N_x}_{i=1} \sum^{N_y}_{j=1} \sum^{N_z}_{k=1} |(B_y)_{i,j,k}-((B_y)_{i,j,k})_{0}|
\end{equation}
comparing the initial $(B_y)_0$ and final $B_y$. In this case, $N_x=N$, $N_y=N_z=1$. The $5$ blue points are well fitted by a line $y=C*N^{-2}$ in the logarithmic plot, confirming second order accuracy, as expected for LINEAR reconstruction and RK2 timestepping.

We also perform a 2D test by rotating the 1D circularly polarized Alfv\'en wave by $45^0$ following the prescription of \cite{Mignone_Petros_2010}. We have a 2D domain with N$\times$N zones of $x$ $\in$ $[0.0,1.0]$ and $y$ $\in$ $[0.0,1.0]$. The 2D test performed here assumes the initial conditions $\rho=1$, $P=0.005$, $B_0=1$, $\Gamma=4/3$ and $\eta=0.05$. VANLEER limiter is used and CFL is set to $0.4$. Thus, for $c_r=1$, we have $v_A^{\prime}=1/\sqrt{2}$ and time period $T=2\pi/(|\mathbf{k}|v_A^{\prime})=1.0$. Multiple simulations are performed at multiple resolutions till the waves propagate for $4$ periods ($t=4$) after the initial condition. The right plot of Fig.~\ref{cp_alfven} shows the L1 norm ($B_y$) (eq.~\ref{L1_norm}) for $5$ different resolutions (N$\times$N), comparing the initial and final $B_y$. In this case, $N_x=N$, $N_y=N$ and $N_z=1$. The $5$ orange data points are well fitted by a straight line with a slope $-2$ in the logarithmic plot, confirming second order accuracy, as expected for LINEAR reconstruction and RK2 timestepping.

\subsubsection{2D shock tube test}

We employ the 2D shock tube test to investigate the preservation of planar symmetry by the numerical scheme for obliquely propagating waves. We performed all the tests here with the Semi-RMHD HLLC solver. Here we consider a 2D version of the shock tube test 3 setup (subsection~\ref{ST_test_3}) from Table~\ref{table_1} by rotating the initial discontinuity by $45^0$ with respect to the $x$ direction and following the evolution until $t=1.7\cos{\pi/4}$. Thus, the setup follows the 2D shock tube test of \cite{Mignone_Petros_2010}, with a rotation angle of $45^0$ and with the initial values replaced by those of shock tube test 3. The test is run on a grid of $1500 \times 50$ cells covering the domain $x$ $\in$ $[-1.0,2.0]$, $y$ $\in$ $[-0.049,0.051]$. VANLEER limiter is used and CFL is set to $0.4$. Outflow boundary conditions are assumed at the $x$ boundaries, while translational invariance is imposed at the $y$ boundaries (top and bottom), where for any flow variable $q$, we set $q(i,j)=q(i\pm1,j\mp1)$. 

This 2D test has highly magnetized regions (low initial plasma $\beta$ range $=(6.06-1.33)\times10^{-3}$), which can pose challenges for the CT method. In particular, the magnetic field evolved at cell centres may differ from the field reconstructed from the staggered grid. Such discrepancies can become particularly problematic when the magnetic pressure significantly exceeds the thermal pressure, potentially leading to errors in the recovered thermal pressure, including negative values. To mitigate this issue, we employ the CA2 corrections proposed by \cite{marti2015} for this 2D test. In the first step, the energy is corrected to ensure consistency with the staggered magnetic field. The subsequent recovery of the primitive variables provides an updated fluid velocity, which is then used to apply the remaining relativistic corrections to the energy and momentum variables in the Semi-RMHD formulation. Since the magnetic-field evolution in Semi-RMHD shares the same relativistic treatment as in RMHD, the implementation of the CA2 corrections in Semi-RMHD follows the same procedure as in RMHD. 

\begin{figure*}
\begin{multicols}{3}
    \includegraphics[width=0.99\linewidth]{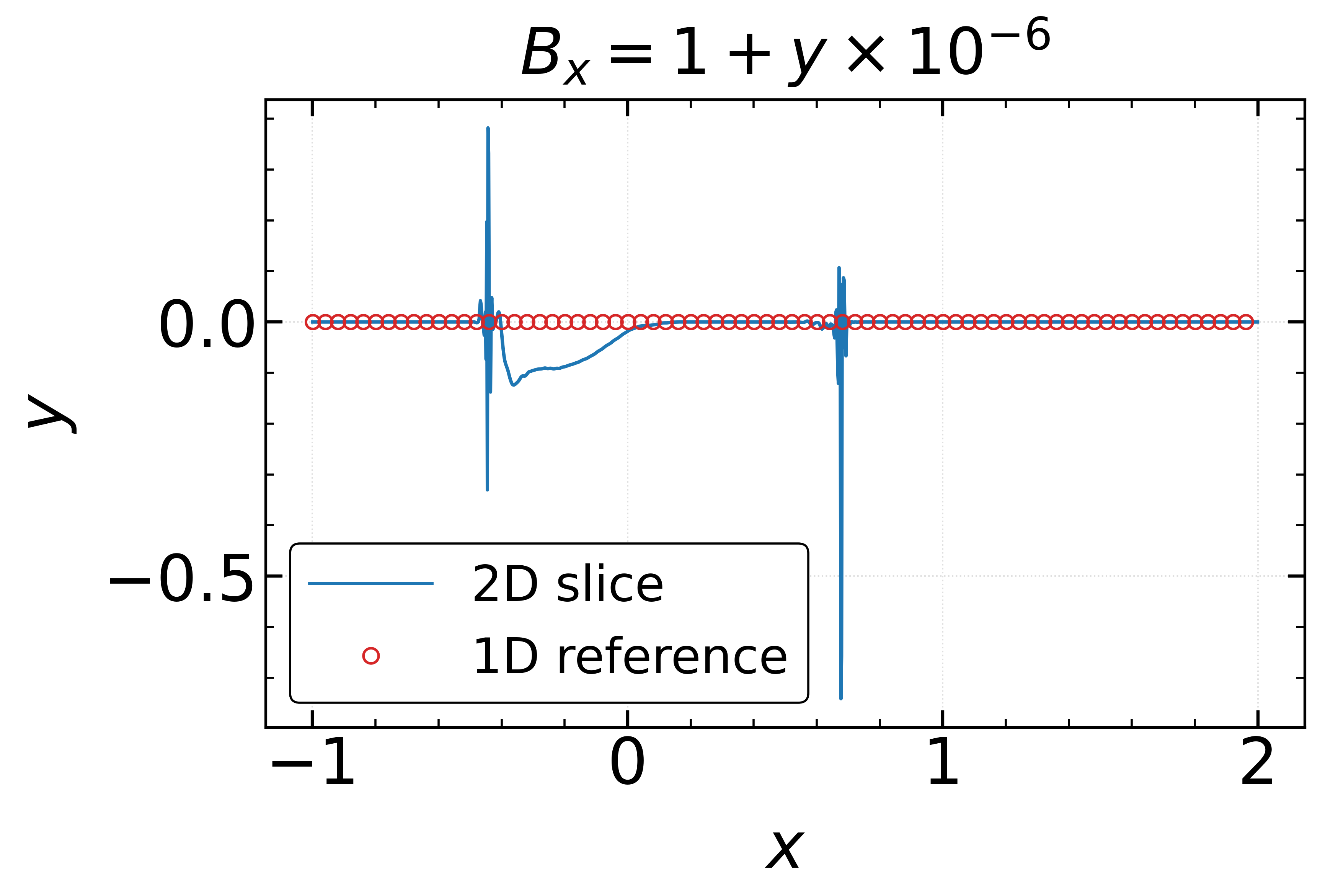}\par \includegraphics[width=0.99\linewidth]{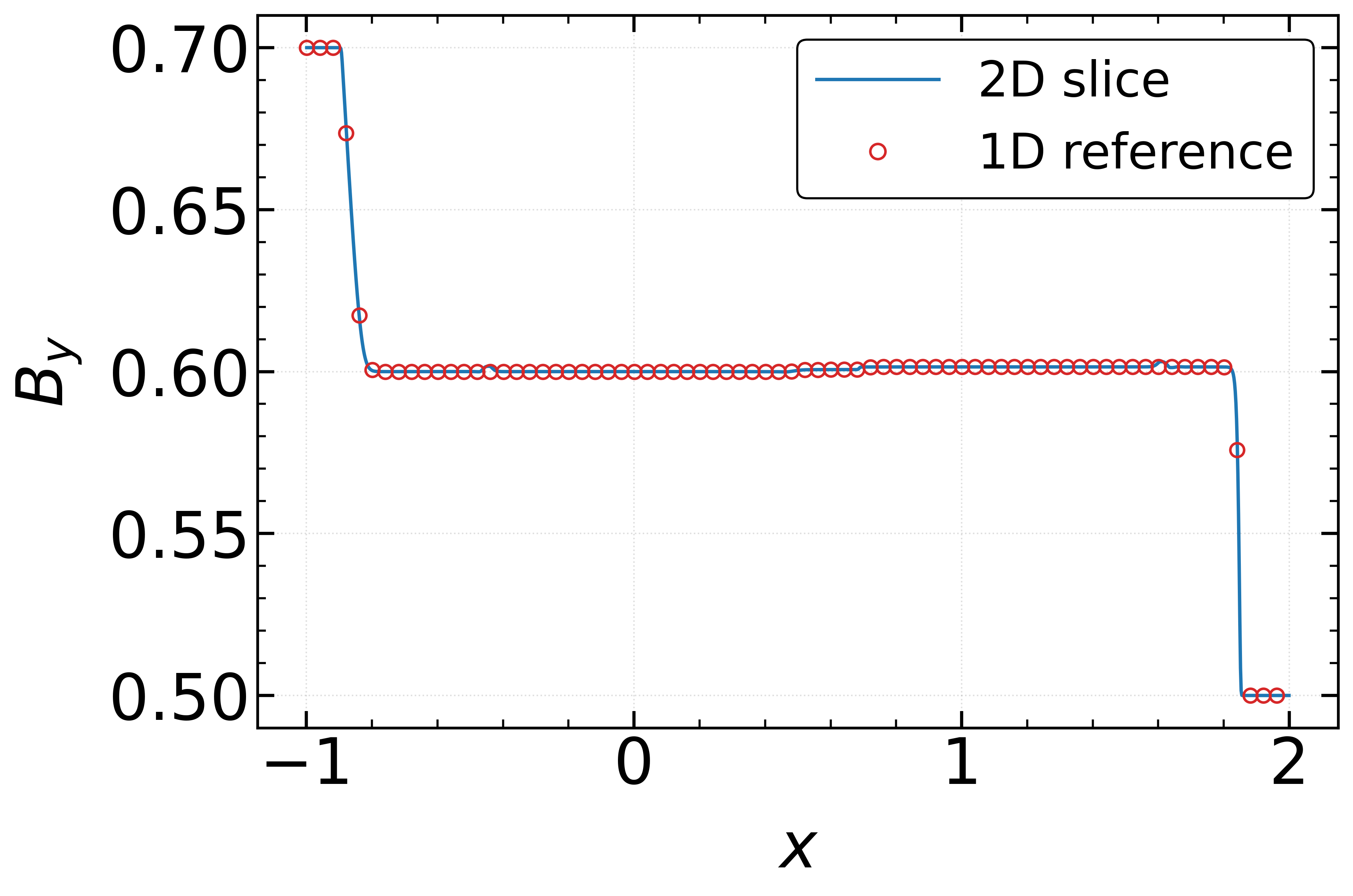}\par \includegraphics[width=0.99\linewidth]{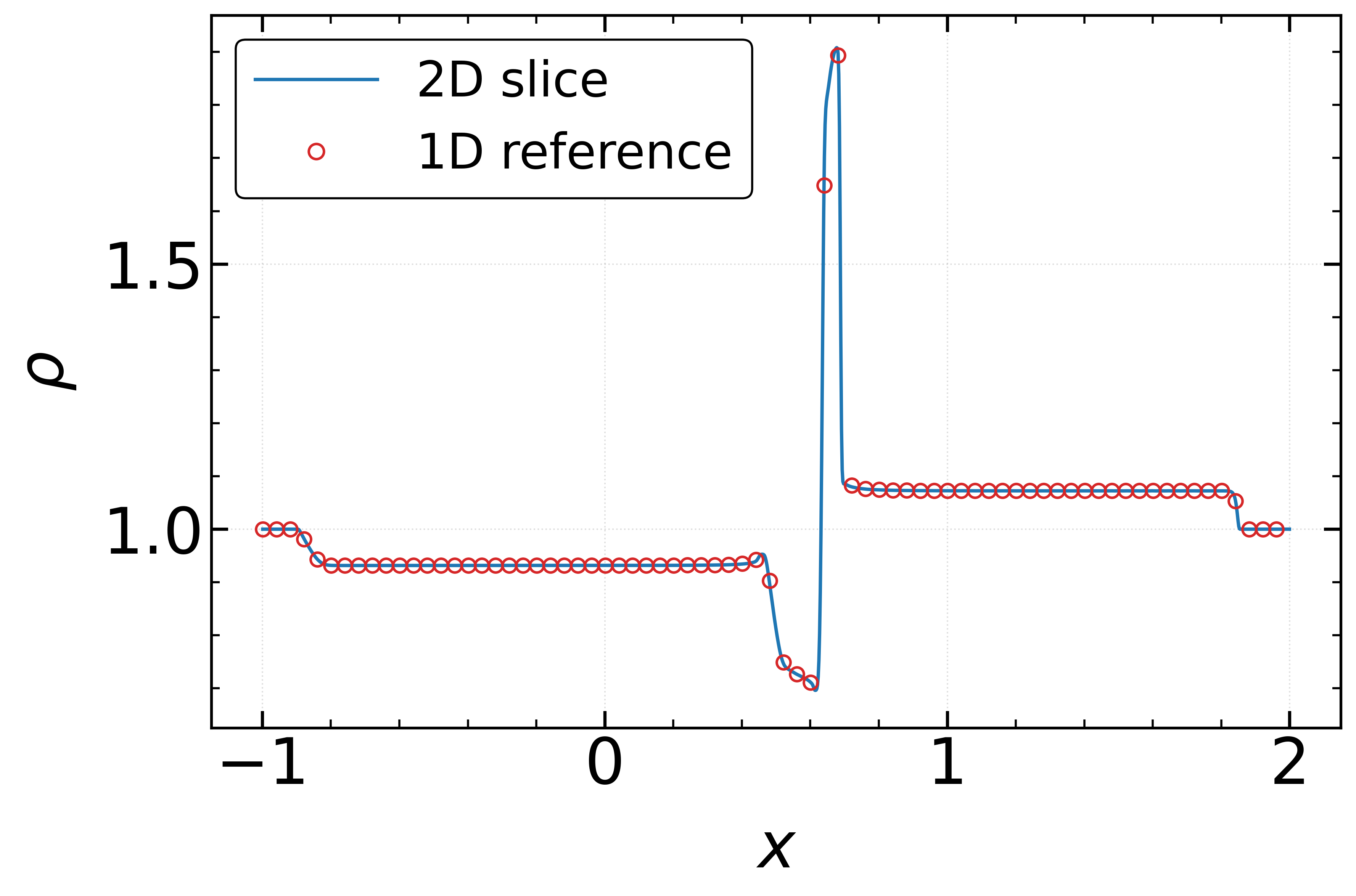}\par     
    \end{multicols}
\begin{multicols}{3}
    \includegraphics[width=0.99\linewidth]{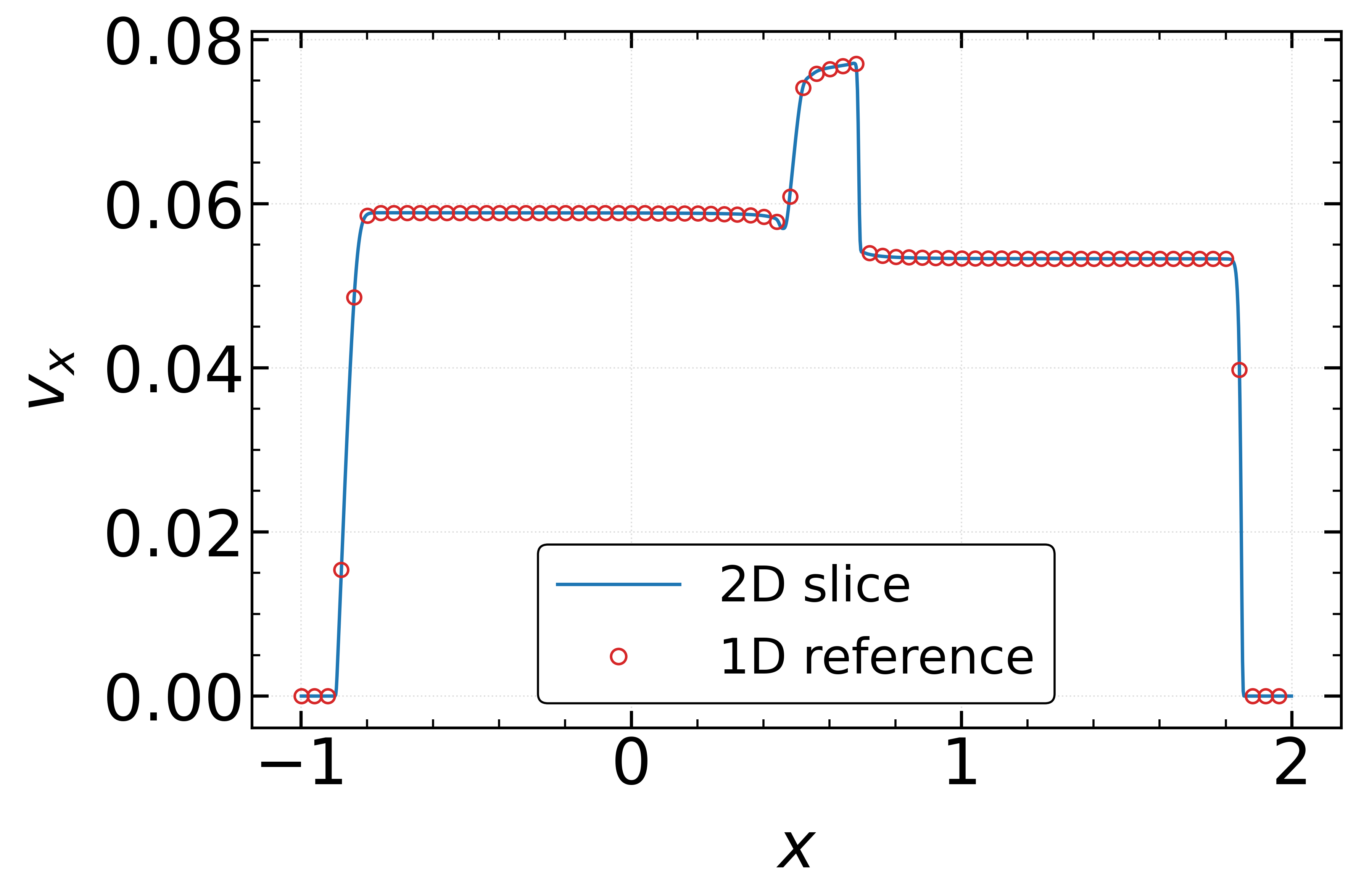}\par 
    \includegraphics[width=0.99\linewidth]{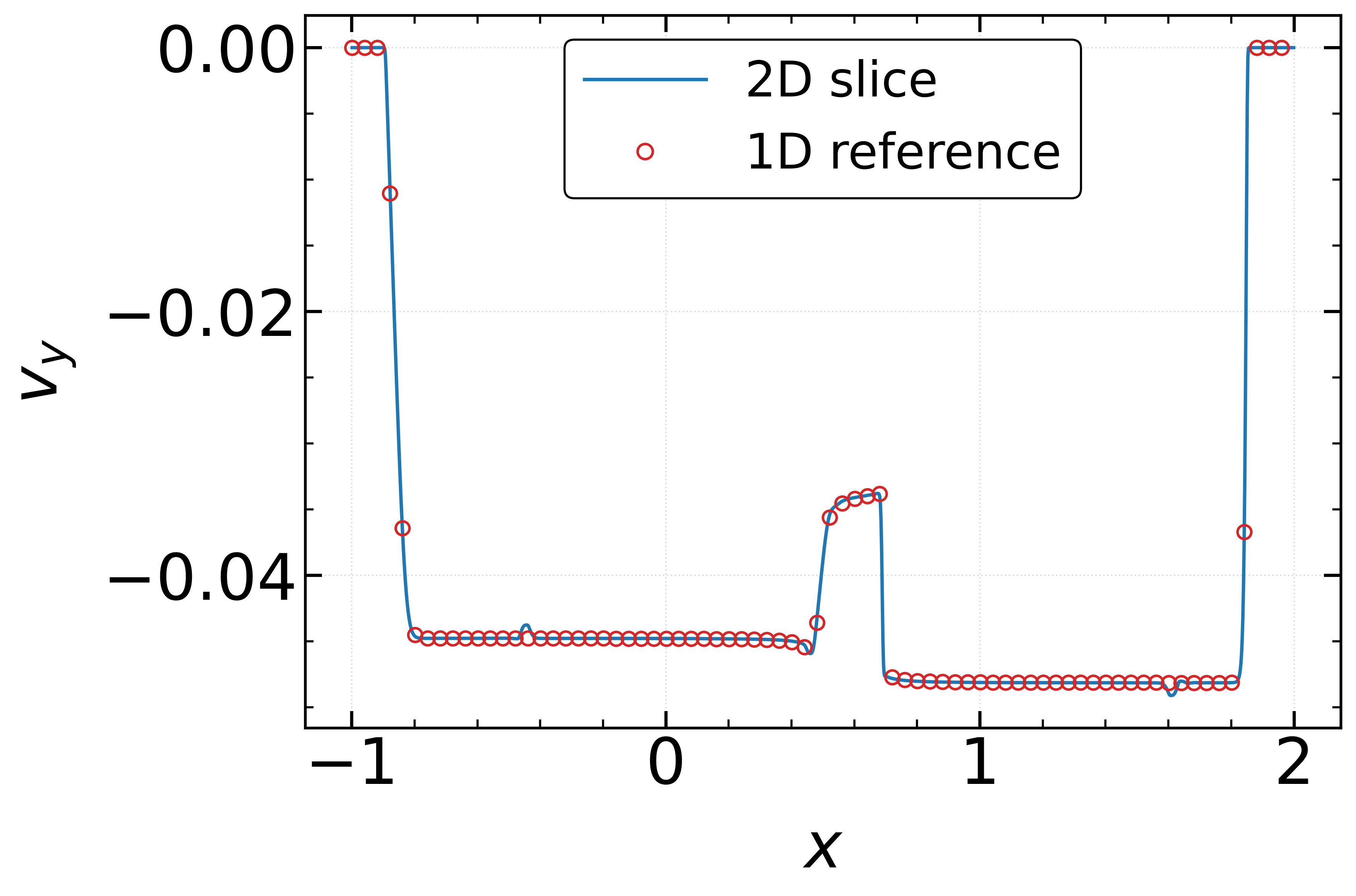}\par
    \includegraphics[width=0.99\linewidth]{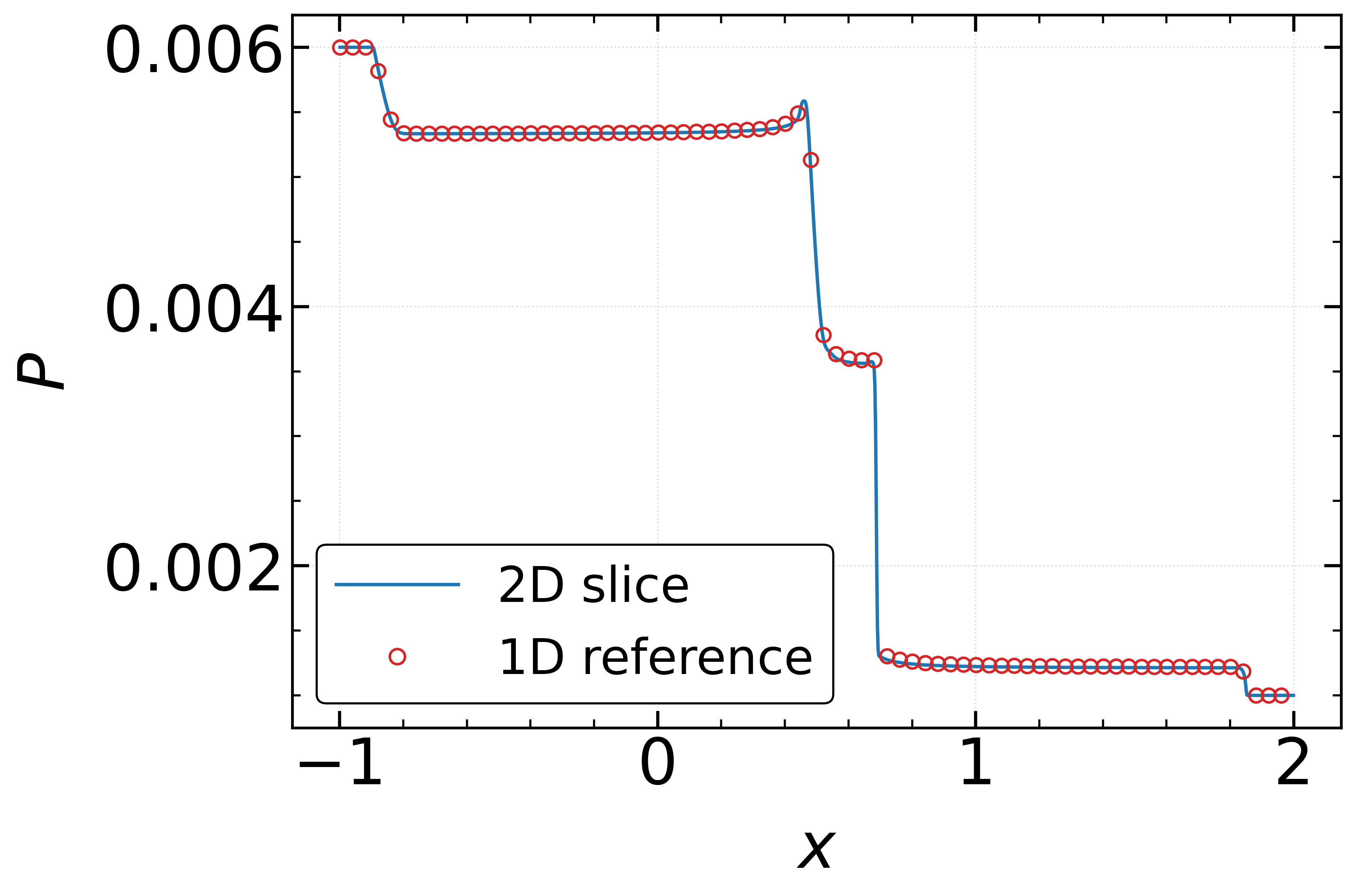}\par
\end{multicols}
\caption{$B_x,B_y,\rho,v_x,v_y$ and $P$ results for the \textit{2D shock tube test} are plotted here. A horizontal slice of the 2D test results at time $t=1.7/\sqrt{2}$ is taken at $y=0$, and the variables are rotated to match the 1D test frame, whose results were taken at $t=1.7$. 2D slice (blue line) results agree well with the 1D (hollow red circles) reference solution, except for minor deviations in $B_x$ and small spurious oscillations in $v_y$.}
\label{inclined_shock_test}
\end{figure*}

We also perform a 1D shock tube test (similar to subsection~\ref{ST_test_3}) with $N=1500$ zones to compare it with the results of the 2D test. For this purpose, we extract a horizontal slice along $y=0$ from the 2D solution at $t=1.7\cos(\pi/4)$ and rotate the vector components into the coordinate frame of the 1D domain. The resulting profiles are presented in Fig.~\ref{inclined_shock_test}. We can see that the 2D results agree well with the 1D results, except for minor deviations in the normal magnetic field $B_x$ and a few spurious artefacts in $v_y$ near the fast waves.

\subsubsection{Cylindrical Blast wave}

 This magnetized blast wave setup in cartesian coordinates is similar to the setup by \cite{komissarov1999,mignone_bodo_2006}. The domain $[-6,6] \times [-6,6]$ is filled with a uniform ($\rho_{\rm out}$ , $P_{\rm out}$) medium with zero velocity (0,0,0) and constant magnetic field ($B_x$,0,0). However, in the region $r< 0.8$, initial conditions have density $\rho_{\rm in}$ and $P_{\rm in}$. The region $0.8<r<1$ has density and pressure values linearly interpolated between the two regions. VANLEER limiter is used for all variables and CFL is set to $0.4$. The domain covers $N\times N$ computational zones. 
 
 For all the tests, we chose the values of $\rho_{\rm out}=0.1$ , $P_{\rm out}=1.9\times10^{-5}$ , $\rho_{\rm in}=1$ , $P_{\rm in}=1.9\times10^{-3}$ so that sound speeds are non-relativistic ($a \lesssim 0.1$). Similar to the previous 2D shock tube test, the domain for this test has high magnetization regions (low plasma beta). Thus, similar to the previous 2D shock tube test, we use the CA2 energy and momentum corrections suggested by \cite{marti2015} to deal with them. In addition, we also use pressure and density floors to deal with the high magnetization regions. To test deviation in conservation at high magnetization for the HLLC solver at resolution $N=300$, we use reflective boundary conditions for the following tests. For $B_x <= 10$, we do not detect any zones with negative pressure during evolution, and the deviation in total energy and total momentum remained below $10^{-8}$. However, as we increase $B_x$ from $10$ to $100$, we find some computational zones with negative pressure errors and during evolution, the deviation in total energy increases from $10^{-8}$ to $10^{-5}$. Thus we perform the following test with $B_x=10$. 

\begin{figure*}
\begin{multicols}{2}
    \includegraphics[width=0.9\linewidth]{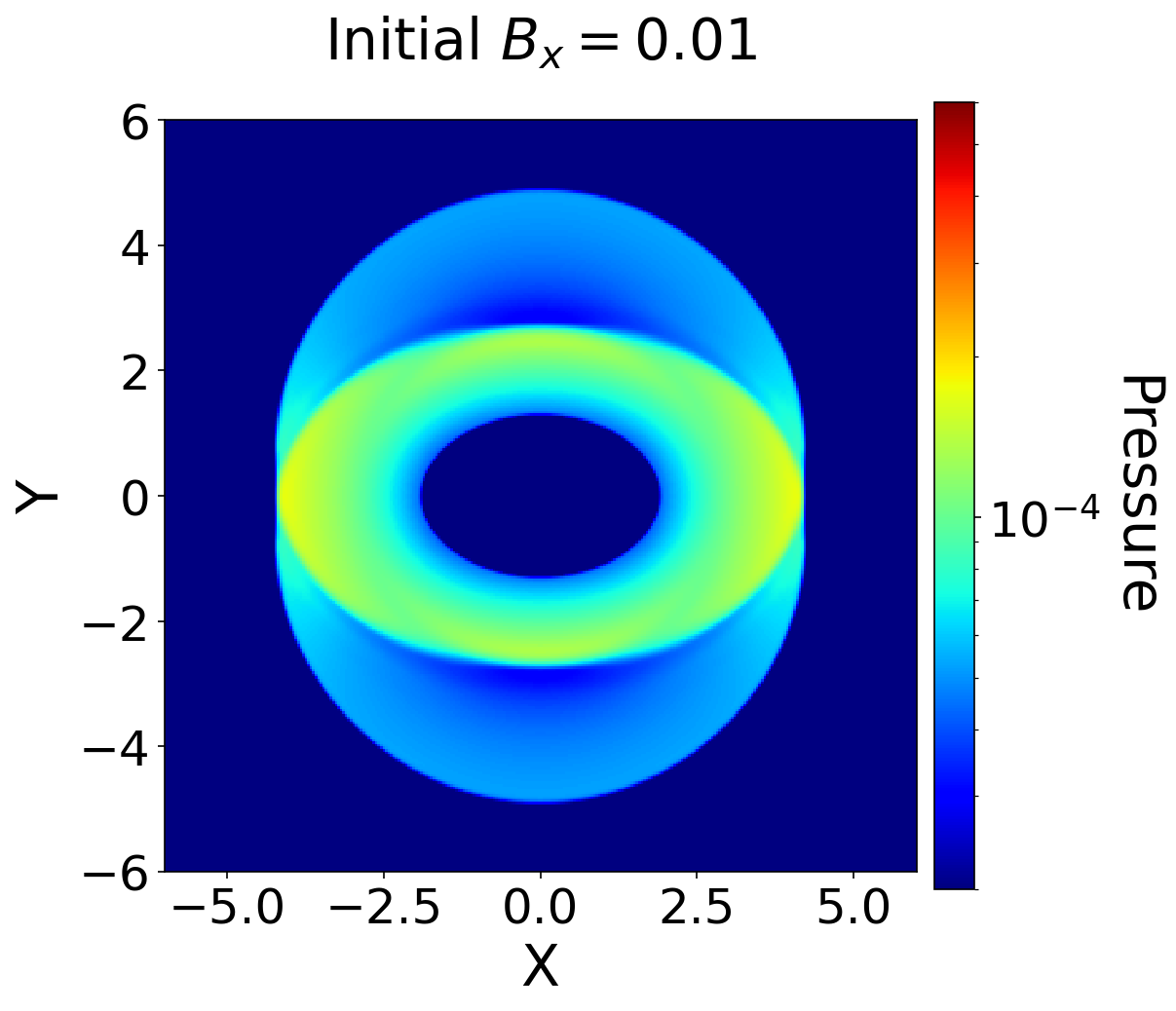}\par 
    \includegraphics[width=0.9\linewidth]{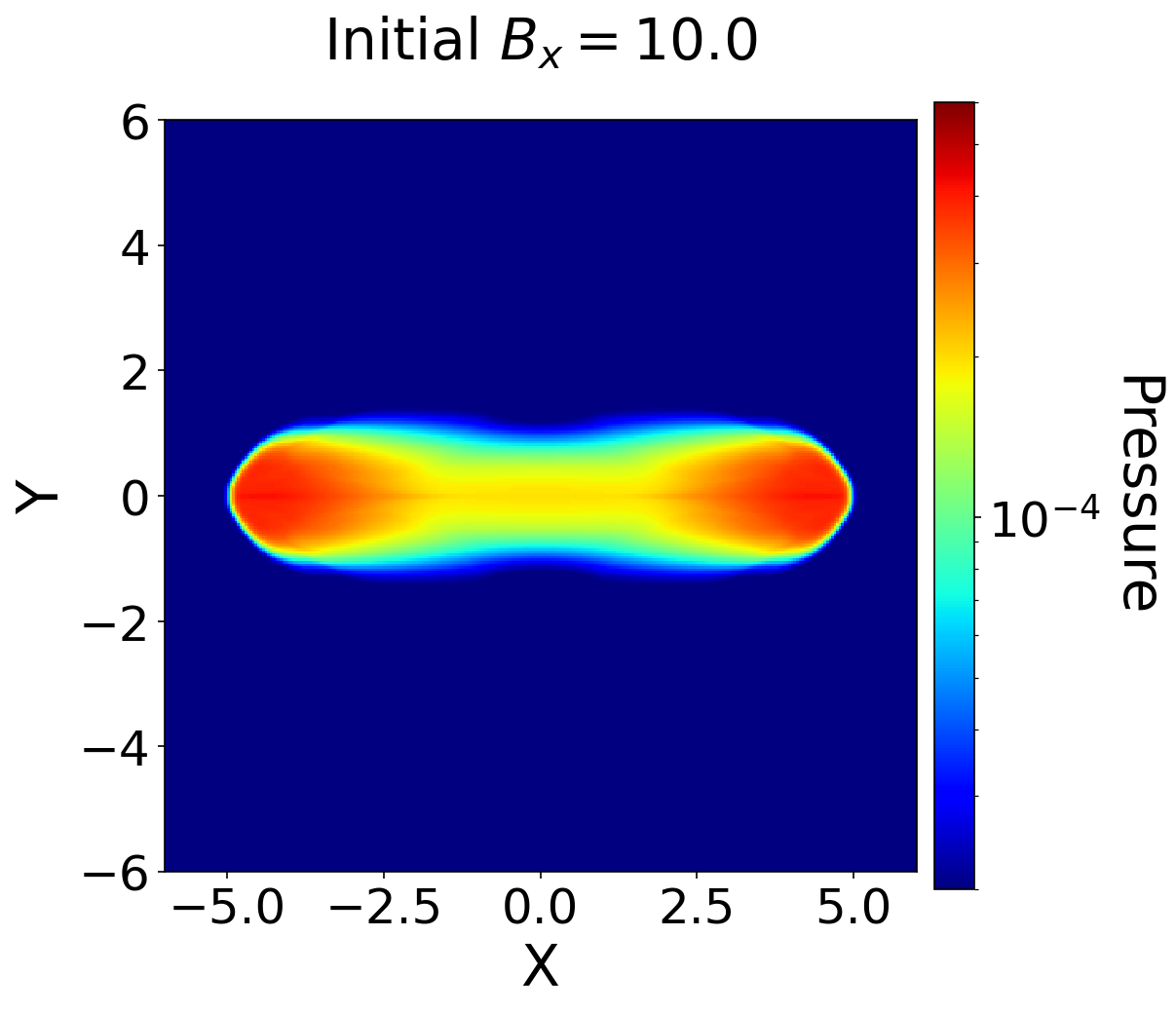}\par 
    \end{multicols}
\caption{\emph{Cylindrical magnetized blast wave} is evolved until time $t=60$ using Semi-RMHD equations and HLLC Riemann solver. Pressure colormaps at the final time are displayed for the low magnetization case (left) and the high magnetization case (right).}
\label{blast_wave_3}
\end{figure*}

 All the tests hereafter set outflow boundary conditions at all the boundaries. For the following first case, we use $N=300$. Fig.~\ref{blast_wave_3} shows the evolution of the blast wave using the Semi-RMHD equations and HLLC solver, for two different initial magnetic fields. Both are evolved until $t=60$. For the low $B_x = 0.01$ case, the blast wave is relatively more spherical than the extreme directional nature shown by the high $B_x=10$ case. Because of this, there are significant differences in the pressure profiles shown for the two cases. 

\begin{figure*}    \includegraphics[width=0.98\linewidth]{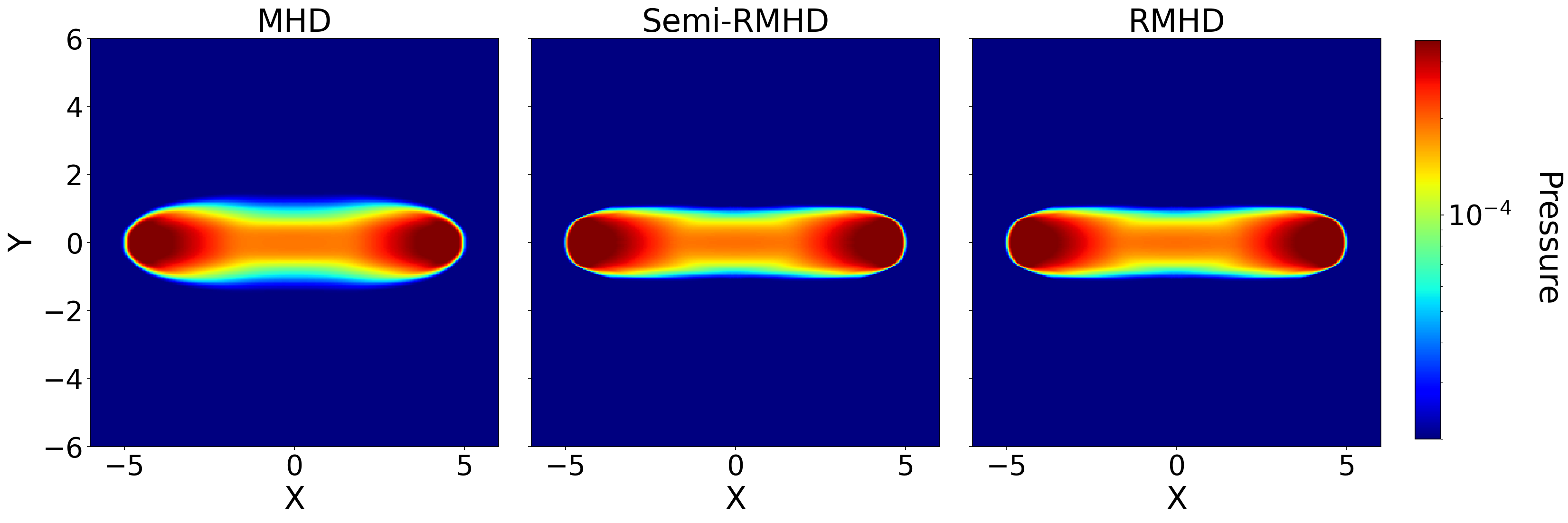}\par
\caption{For the \emph{Cylindrical blast wave} test, three plots use the MHD (left),Semi-RMHD (middle) and RMHD (right) equations to show the pressure colormap after time $t=60$ for resolution $N=300$. All are solved using HLLC Riemann solvers.}
\label{blast_wave_1}
\end{figure*}

\begin{figure*}
\begin{multicols}{2}
\includegraphics[width=0.98\linewidth]{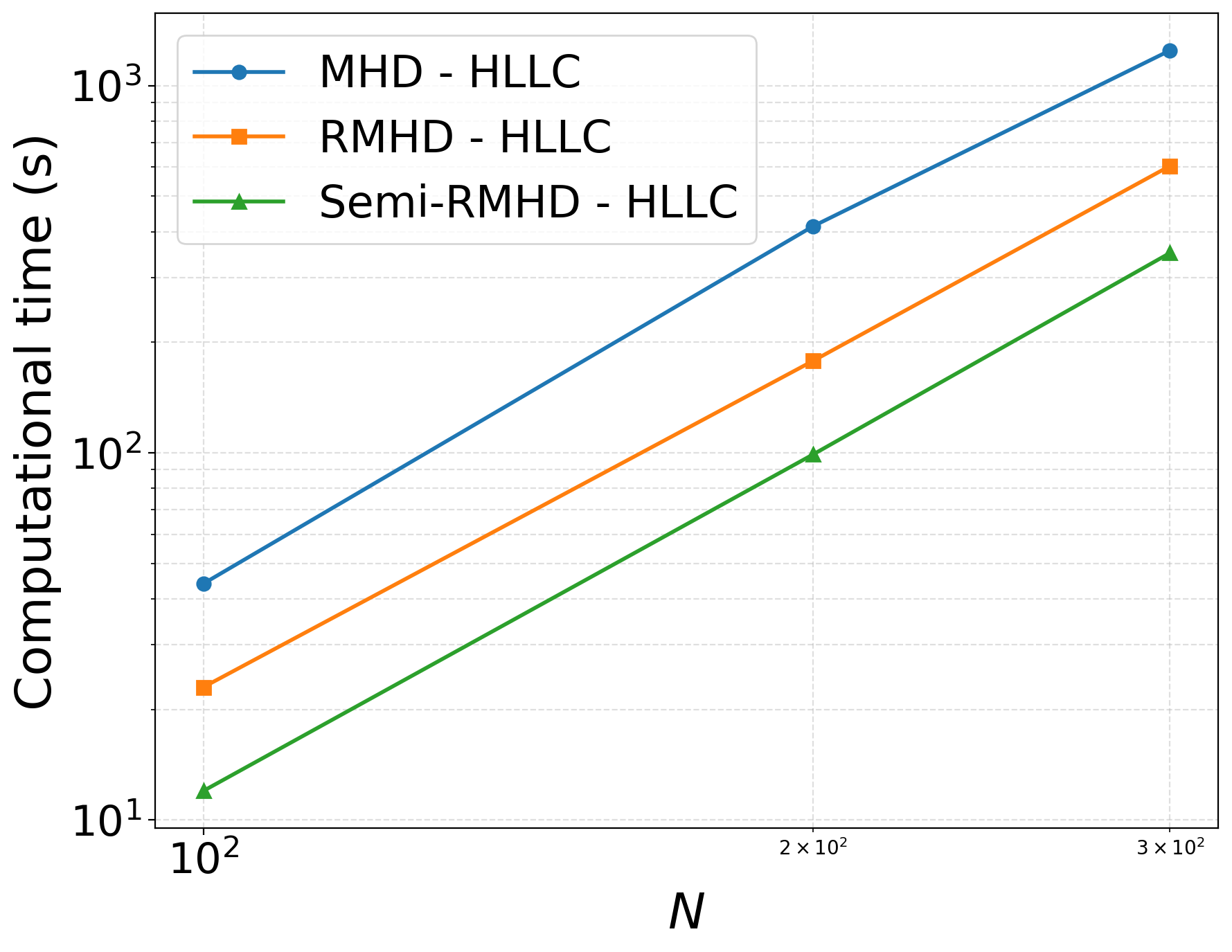}\par
\includegraphics[width=0.98\linewidth]{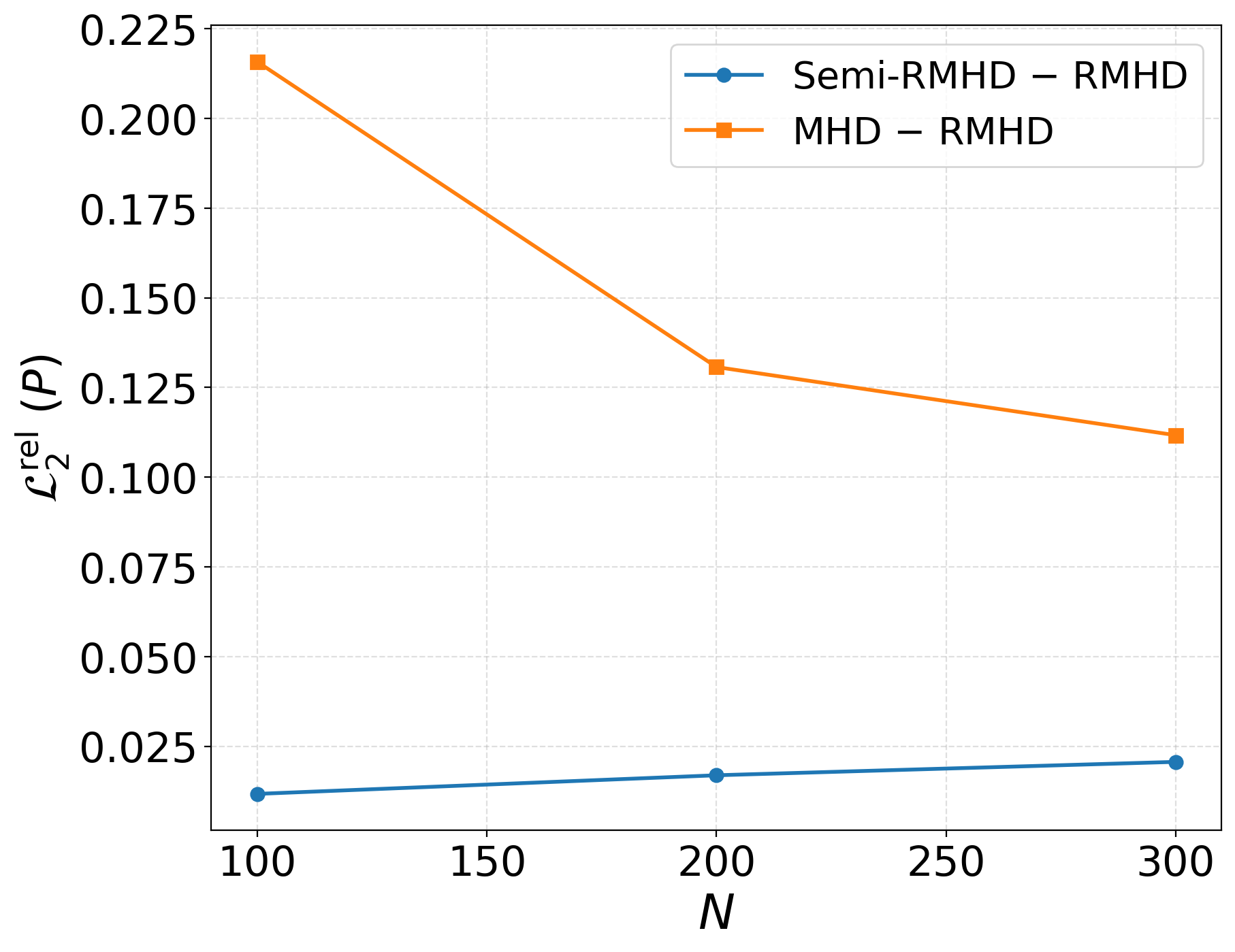}\par
\end{multicols}
\caption{Computational time required to run the \emph{Cylindrical blast wave} simulation is calculated and plotted here for MHD, Semi-RMHD and RMHD HLLC solvers for three values of resolution (Left plot). The $\mathcal{L}^{\rm rel}_2$ ($P$) comparing MHD, Semi-RMHD and RMHD solutions for the same simulations are plotted as a function of resolution (right plot).}
\label{blast_wave_2}
\end{figure*}

For the second test, we fix $B_x=1.0$. We solve the MHD, Semi-RMHD and RMHD equations using the HLLC Riemann solver. These simulations are evolved until time $t=60$. Fig.~\ref{blast_wave_1} shows the pressure colormaps for solutions of the MHD (left), Semi-RMHD (middle) and RMHD (right) equations. Fig.~\ref{blast_wave_2} shows the computational time required to run the simulations using the three different equations (left plot) and the $\mathcal{L}^{\rm rel}_2$ ($P$) comparing the solutions using the MHD, Semi-RMHD and RMHD equations (right plot). Thus the Semi-RMHD HLLC solver requires less computational time than both the MHD and RMHD solvers. The blast wave solution (non-Alfv\'enic slow part) using the Semi-RMHD equations is relatively more similar to the RMHD solutions than the solutions using MHD equations. 

\section{Conclusion}
In this work, we have implemented the Semi-RMHD equations and their Boris simplification in the PLUTO code. We have also derived and implemented a new HLLC Riemann solver for the full Semi-RMHD equations, including the degenerate case of vanishing normal magnetic field. We have also provided an artificially reduced speed of light ($c_r$) for the Semi-RMHD formulation. We have performed a series of 1D and 2D numerical tests to validate the implementation and investigate the range of applicability of the Semi-RMHD equations by comparing their solutions with those obtained using MHD and RMHD. Additionally, we have also compared the solutions using Boris simplification of Semi-RMHD equations to the results using Semi-RMHD equations through multiple 1D tests. Few 1D tests also explore the results for Semi-RMHD with $c_r < 1$.

The 1D Alfvén and Fast and Slow wave tests, including extensive parameter surveys, demonstrate that the Semi-RMHD solutions approach RMHD solutions in the high Alfvén speed regime and MHD solutions at relatively low Alfvén speeds. The agreement with RMHD also depends on the bulk fluid velocity and sound speed, with larger values generally resulting in greater deviations. The Fast and Slow wave tests further demonstrate that the Boris simplification can produce significantly different pressure and velocity profiles compared to the full Semi-RMHD and RMHD formulations. The static equilibrium test shows that the MHD solution suffers from greater numerical diffusion than the Semi-RMHD, RMHD and Boris-simplified solutions, since the diffusion is proportional to wave speeds. The static equilibrium test shows lower numerical diffusion for Semi-RMHD ($c_r=0.1$) case and lesser computational costs due its lower wave speeds. However, it should only be applied to such steady state problems for accurate solutions. Furthermore, the new HLLC solver exhibits lower numerical diffusion than HLL, with performance comparable to the RMHD HLLC solver in high Alfvén speed regime. The 1D shock tube tests demonstrate that the Semi-RMHD HLLC solver resolves the contact discontinuity more accurately than HLL, correctly handles the degenerate case of zero normal magnetic field, and produces solutions in good agreement with RMHD. In contrast, for the shock tube tests, the Boris-simplified solutions exhibit significant differences in the wave structures and fluid variables.

The 2D stationary charged vortex tests demonstrate numerical convergence towards the analytical Semi-RMHD equilibrium solution. Comparisons with the RMHD equilibrium further reveal the differences between the two formulations, particularly for increasingly relativistic fluid velocities and sound speeds. The circularly polarized Alfvén wave tests demonstrate second order convergence in both 1D and 2D, consistent with the adopted reconstruction and time integration schemes. Additionally, the 2D shock tube test shows good agreement between the 2D solution and the corresponding 1D reference solution, demonstrating the ability of the numerical scheme to preserve planar symmetry, with minor deviations in the normal magnetic field. Finally, the cylindrical blast wave simulations demonstrate that the Semi-RMHD pressure profiles are considerably closer to the RMHD solutions than the MHD solutions. Moreover, the Semi-RMHD calculations require less computational time than both MHD and RMHD for the cases considered. 

Overall, the results establish the Semi-RMHD implementation in PLUTO as an efficient framework for investigating astrophysical plasmas with relativistic Alfvén speeds and non-relativistic bulk velocities and sound speeds. The new HLLC solver provides improved resolution while retaining good agreement with RMHD solutions within the intended regime of validity. The results also emphasize that the choice of formulation and reduced speed of light must be guided by the physical conditions of the problem.

\section*{Acknowledgements}

We gratefully acknowledge the use of high performance computing facilities at IUCAA, Pune\footnote{\href{http://hpc.iucaa.in}{http://hpc.iucaa.in}}. We acknowledge financial support from the Indo-Italian Mobility Grant INT/Italy/P-61/2025 (ER) (G), which funded SY's research visit to the Observatory of Torino and contributed to strengthening the scientific collaboration. We also acknowledge the financial support by INAF Theory Grant 2024 (PI F. Tavecchio). 

\section*{DATA AVAILABILITY}
No new data was generated in support of this research.




\bibliographystyle{mnras}
\bibliography{example} 




\appendix

\section{Dimensionless Semi-RMHD equations} \label{dimensionless_semirmhd}
The dimensionless Semi-RMHD equations in 3D are as follows.
\begin{equation}\label{cons_source}
    \frac{\partial \mathbf{U}}{\partial t} + \sum_k \frac{\partial \mathbf{F^{k}(U)}}{\partial x^{k}} = \mathbf{Q} 
\end{equation}

where
\begin{equation}
    \mathbf{U} = (\rho,m_{x},m_{y},m_{z},B_{x},B_{y},B_{z},e)
\end{equation}
is the vector of conservative variables and $F^{k}$ are the fluxes along the $x^{k} \equiv \{x,y,z\}$ directions such that 
\begin{equation}
    F^{x}(U) = 
    \begin{pmatrix}
        \rho v_{x}\\[0.6em]
        m_{x} v_{x} + P_{\rm tot} - B_{x}^{2} (1 - \frac{v^{2}}{c_r^2}) - \frac{1}{c_r^2}(\mathbf{v}\cdot\mathbf{B})B_{x} v_{x} \\[0.6em]
        m_{y} v_{x} - B_{x} B_{y} (1 - \frac{v^{2}}{c_r^2}) - \frac{1}{c_r^2}(\mathbf{v}\cdot\mathbf{B})B_{x} v_{y} \\[0.6em]
        m_{z} v_{x} - B_{x} B_{z} (1 - \frac{v^{2}}{c_r^2}) - \frac{1}{c_r^2}(\mathbf{v}\cdot\mathbf{B})B_{x} v_{z} \\[0.6em]
        0 \\[0.6em]
        v_{x} B_{y} - B_{x} v_{y}\\[0.6em]
        v_{x} B_{z} - B_{x} v_{z}\\[0.6em]
        (e + P_{\rm tot})v_{x} -(\mathbf{v}\cdot\mathbf{B})B_{x} 
    \end{pmatrix}    
\end{equation}
and similar expressions hold for $F^{y}(U)$ and $F^{z}(U)$ by cyclic permutations of the indices. Here 
\begin{equation}\label{dimensionless_E}
    \mathbf{E}=-\mathbf{v} \times \mathbf{B}.
\end{equation}
\begin{align}\label{eq.momentum}
    \mathbf{m} &= \rho \mathbf{v} + \frac{1}{c_r^2} (\mathbf{E}\times\mathbf{B}) = \rho \mathbf{v} + \frac{1}{c_r^2} (B^{2}\mathbf{v}-(\mathbf{v\cdot B})\mathbf{B}) \\
    &= \rho \mathbf{v}\cdot\left\lbrack \mathbf{I} + \frac{V_A^2}{c_r^2} \left(\mathbf{I} - \mathbf{b}\mathbf{b}  \right)   \right\rbrack 
\end{align}
\begin{equation}
    P_{\rm tot} = P + \frac{1}{2} \left(B^{2} - \frac{E^2}{c_r^{2}}\right) = P + \frac{1}{2} \left(B^{2} - \frac{1}{c_r^{2}}(v^{2}B^{2}-(\mathbf{v\cdot B})^{2}) \right),    
\end{equation}
\begin{align}\label{energy_eqn}
    e & = \frac{1}{2} \rho v^{2} + \frac{P}{\Gamma - 1} + \frac{1}{2} \left(B^{2} + \frac{E^2}{c_r^{2}}  \right) \notag \\ & = \frac{1}{2} \rho v^{2} + \frac{P}{\Gamma - 1} + \frac{1}{2} \left(B^{2} + \frac{1}{c_r^{2}}(v^{2}B^{2}-(\mathbf{v\cdot B})^{2})  \right),
\end{align}
\begin{equation}\label{app_source_term}
    \mathbf{Q} = \left(0,\left(1 - \frac{1}{c_r^2}\right) \mathbf{E}(\mathbf{\nabla \cdot E}),\mathbf{0},0\right)
\end{equation}
and
\begin{equation}\label{div_const} 
    \nabla \cdot \mathbf{B} = 0
\end{equation}
Eq.~(\ref{cons_source}) along with the divergence constraint in eq.~(\ref{div_const_eqn}) and the equation of state  (EOS) form the closed set of  Semi-RMHD equations. One can see that as the artificially reduced speed of light tends to the true speed of light ($c_r=1$), the source term eq.~(\ref{app_source_term}) goes to zero. 

Thus, when $c_r=1$, the HLL or HLLC Riemann solver is used to calculate the numerical fluxes, which are then added to the conservative variables at each timestep without including any additional source terms. But, for $c_r\neq 1$, an additional source term $\mathbf{Q}$ is included in the momentum equation, part of which is calculated as $\mathbf{E}_{i,j,k} (\nabla \cdot \mathbf{E})_{i,j,k}$, where $\mathbf{E}_{i,j,k}$ is calculated from eq.~\ref{dimensionless_E} with cell centered variables $\mathbf{v}_{i,j,k}$ and $\mathbf{B}_{i,j,k}$, while $(\nabla \cdot \mathbf{E})_{i,j,k}$ is calculated from 
\begin{align}
    (\nabla\cdot\mathbf{E})_{i,j,k}
    = \frac{1}{\Delta V_{i,j,k}}
    \Big[&
    A^{(1)}_{i+1/2} E^{(1)}_{i+1/2}
    - A^{(1)}_{i-1/2} E^{(1)}_{i-1/2}
    \nonumber\\
    &+ A^{(2)}_{j+1/2} E^{(2)}_{j+1/2}
    - A^{(2)}_{j-1/2} E^{(2)}_{j-1/2}
    \nonumber\\
    &+ A^{(3)}_{k+1/2} E^{(3)}_{k+1/2}
    - A^{(3)}_{k-1/2} E^{(3)}_{k-1/2}
    \Big],
\end{align}
where $A^{(d)}$ denotes the corresponding face area, $E^{(d)}$ is the interface electric field, and $\Delta V_{i,j,k}$ is the cell volume. Here, we assume the interface electric field to be 
\begin{equation}
    \mathbf{E}_{i+1/2,j,k}
    =
    \frac{1}{2}
    \left(
    \mathbf{E}_{L}+\mathbf{E}_{R}
    \right),
\end{equation}
such that
\begin{equation}
    \mathbf{E}_{L} = -\mathbf{v}_{L} \times \mathbf{B}_{L},
    \qquad
    \mathbf{E}_{R} = -\mathbf{v}_{R} \times \mathbf{B}_{R}.
\end{equation} , where $\mathbf{v}_L$, $\mathbf{B}_L$ and $\mathbf{v}_R$, $\mathbf{B}_R$ are the reconstructed left and right vectors at the interface respectively.

\section{Eigenvalues of Semi-RMHD equations}\label{semirmhd_wave_speeds}

In this section, we have listed the eigenvalues for the Semi-RMHD equations calculated by \cite{Gombosi_2002} using the Semi-RMHD primitive variable equations with the modified source term eq.~(\ref{mod_source_term}). The eigenvalues here are rewritten in dimensionless units with reduced speed of light $c$. The first two eigenvalues are
\begin{equation}
    \lambda_{1,2}=v_{x}
\end{equation}
They correspond to the entropy wave and $\nabla \cdot \mathbf{B}$ wave and are unmodified bySemi-RMHD. The next two eigenvalues are
\begin{equation}\label{eq.Alfven}
\lambda_{3,4} =
\gamma_A^2 \left( v_x + v_{E,x} \right) \pm \sqrt{ \gamma_A^2 V_{A,x}^2 - \gamma_A^4 \left( v_x + v_{E,x} \right)^2}.
\end{equation}
where
\begin{align}
    & V_{A}^2 = \frac{B^2}{\rho}, \quad \gamma_{A}^2 = \frac{1}{1+\frac{V_{A}^2}{c_r^2}} \\ & V_{A,x}^2 = \frac{B_{x}^2}{\rho}, \quad \mathbf{v_E} = \frac{V_{A}^2}{2c_r^2}\mathbf{v_{\perp}}.
\end{align}
They correspond to the Alfv\'en waves. The final four eigenvalues corresponding to the fast and slow waves can be derived from the roots of the polynomial eq.~(46) from \cite{Gombosi_2002} which is
\begin{equation}\label{p4_eqn}
[(\lambda - v_x)^4 - a^2 (\lambda - v_x)^2] - (c_r^2 - \lambda^2) \frac{V_{A}^{2}}{c_r^2} [(\lambda - v_x)^2 - a^2 b_{x}^{2}] = 0
\end{equation}
where
\begin{equation*}
    \mathbf{b} = \frac{\mathbf{B}}{|\mathbf{B}|},
\end{equation*}
and $a$ is the sound speed, for ideal EOS it is 
\begin{equation*}
    a = \sqrt{\frac{\Gamma P}{\rho}}.
\end{equation*}
However, after examining the properties of the fast and slow waves in different regimes, \cite{Gombosi_2002} proposed an approximate solution of the polynomial eq.~(\ref{p4_eqn}) given by the slow and fast magnetosonic wave speeds 
\begin{equation}\label{slow_eqn}
\lambda_{s+,s-} \approx v_x \pm \sqrt{\frac{\gamma_A^2( \bar{a}^2 + \bar{V}_A^2) - \sqrt{\gamma_A^4 (\bar{a}^2 + \bar{V}_A^2)^2 - 4 \gamma_A^2 a^2 \bar{V}_{A,x}^2}}{2}}
\end{equation}

\begin{equation}\label{fast_eqn}
\lambda_{f+,f-} \approx \gamma_A^2 v_x \pm \sqrt{\frac{\gamma_A^2( \bar{a}^2 + \bar{V}_A^2) + \sqrt{\gamma_A^4 (\bar{a}^2 + \bar{V}_A^2)^2 - 4 \gamma_A^2 a^2 \bar{V}_{A,x}^2}}{2}}
\end{equation}
respectively, where
\begin{equation*}
    \bar{V}_A^2 = V_{A}^2\left(1 - \gamma_{A}^2 \frac{v_x^2}{c_r^2}\right), \quad \bar{V}_{A,x}^2 = V_{A,x}^2\left(1 - \gamma_{A}^2 \frac{v_x^2}{c_r^2}\right),
\end{equation*}
and 
\begin{equation*}
    \bar{a}^2 = a^2\left(1 + \frac{V_{A,x}^2}{c_r^2}\right).
\end{equation*}

\cite{Gombosi_2002} found that these expressions are accurate to within about $2\%$ for the parameter range $0 < a < c_r/3$, $0 < u_x < c_r/3$, and $0 < V_A < 3c_r$, while in the parameter range $c_r/3 < a < c_r$,
$c_r/3 < u_x < c_r$, and $0 < V_A < 3c_r$ the approximation is still valid to within $\sim 15\%$.

\section{HLLC Riemann Solver}\label{hllc_solver}
The HLLC solver for Semi-RMHD has been derived in a manner similar to the RMHD HLLC solver by \cite{mignone_bodo_2006}. \\

The solution on the $x/t = 0$ axis is
\begin{equation}\label{u_eqn}
    U(0,t) =
\left\{
	\begin{array}{llll}
		U_{L}  & \mbox{if } S_{L} \geq 0 \\
		U^{\ast}_{L} & \mbox{if } S_{L} \leq 0 \leq S^{\ast}  \\
            U^{\ast}_{R} & \mbox{if } S^{\ast} \leq 0 \leq S_{R} \\
            U_{R} & \mbox{if } S_{R} \leq 0
	\end{array}
\right.
\end{equation}
where $S_{L}$ and $S_{R}$ are respectively, the minimum and maximum characteristic signal velocities and $S^{\ast}$ is the velocity of the middle contact wave. The corresponding intercell numerical fluxes are   
\begin{equation}\label{f_eqn}
    f =
\left\{
	\begin{array}{llll}
		F_{L}  & \mbox{if } S_{L} \geq 0 \\
		F^{\ast}_{L} & \mbox{if } S_{L} \leq 0 \leq S^{\ast}  \\
            F^{\ast}_{R} & \mbox{if } S^{\ast} \leq 0 \leq S_{R} \\
            F_{R} & \mbox{if } S_{R} \leq 0
	\end{array}
\right.
\end{equation}
The intermediate fluxes $F^{\ast}_{L}$ and $F^{\ast}_{R}$ are expressed in terms of $U^{\ast}_{L}$ and $U^{\ast}_{R}$ through the Rankine–Hugoniot jump conditions:
\begin{equation*}
    S_{L}(U^{\ast}_{L} - U_{L}) = F^{\ast}_{L} - F_{L}
\end{equation*}
\begin{equation}\label{RK_eqn}
    S_{\ast}(U^{\ast}_{R} - U^{\ast}_{L}) = F^{\ast}_{R} - F^{\ast}_{L}
\end{equation}
\begin{equation*}
    S_{R}(U_{R} - U^{\ast}_{R}) = F_{R} - F^{\ast}_{R}
\end{equation*}\
where $F^{\ast}_{L,R} \neq F(U^{\ast}_{L,R})$. Consistency condition is obtained by adding the previous equations together
\begin{equation}\label{u_consist_eqn}
    \frac{(S^{\ast}-S_{L})U^{\ast}_{L} +  (S_{R}-S^{\ast})U^{\ast}_{R}}{S_{R}-S_{L}} = U^{hll}
\end{equation}
where
\begin{equation*}
   U^{hll} = \frac{S_{R}U_{R} - S_{L}U_{L} + F_{L} - F_{R}}{S_{R}-S_{L}} 
\end{equation*}
Similarly from the Rankine-Hugoniot jump conditions, we can find the following equation
\begin{equation}\label{f_consist_eqn}
    \frac{(S^{\ast}-S_{L})F^{\ast}_{L}S_{R} +  (S_{R}-S^{\ast})F^{\ast}_{R}S_{L}}{S_{R}-S_{L}} = S^{\ast}F^{hll}
\end{equation}
where
\begin{equation*}
    F^{hll} = \frac{S_{R}F_{L} - S_{L}F_{R} + S_{L}S_{R}(U_{R} - U_{L})}{S_{R}-S_{L}}
\end{equation*}
\par Speed of the contact wave is assumed to be equal to the normal velocity across the Riemann fan $S^{\ast} \equiv v^{\ast}_{x}$. From Rankine Hugoniot condition for the divergence constraint, normal component of the magnetic field, $B_{x}$ is continuous at the interface, so that $B^{\ast}_{x} \equiv B_{x,L} \equiv B_{x,R}$. Presenting the solution for two cases for non zero and zero normal magnetic field as follows

\subsection{\texorpdfstring{$B^{\ast}_{x} \neq 0$}{B*x != 0}}
Eq.~(\ref{u_consist_eqn}) and eq.~(\ref{f_consist_eqn}) provide $14$ relations.  Six additional conditions come by imposing continuity of total pressure, velocity and magnetic field components across the contact discontinuity. This gives us a freedom of $20$ independent unknowns, $10$ per state. We introduce following unknowns for each state :
\begin{equation}
    \{\rho^{\ast}, v^{\ast}_{x}, v^{\ast}_{y}, v^{\ast}_{z}, B^{\ast}_{y}, B^{\ast}_{z}, m^{\ast}_{y}, m^{\ast}_{z}, e^{\ast}, P^{\ast}_{tot} \} 
\end{equation}
The normal component of momentum is not an independent variable, it is equal to
\begin{equation}\label{mx_eqn}
    m^{\ast}_{x} = \rho^{\ast} v^{\ast}_{x} + \frac{(B^{\ast})^{2} v^{\ast}_{x}}{c_r^2} - \frac{(\mathbf{v^{\ast}}\cdot\mathbf{B^{\ast}}) B^{\ast}_{x}}{c_r^2}
\end{equation}
Thus the state vector solution to Riemann problem is written as 
\begin{equation}
    \mathbf{U^{\ast}} = (\rho^{\ast},m^{\ast}_{x}, m^{\ast}_{y},m^{\ast}_{z},B^{\ast}_{y}, B^{\ast}_{z},e^{\ast})^{t}
\end{equation}
while flux vector is
\begin{equation}
    \mathbf{F^{\ast}} = 
    \begin{pmatrix}
        \rho^{\ast} v^{\ast}_{x}\\[0.6em]
        m^{\ast}_{x} v^{\ast}_{x} + P^{\ast}_{tot} - B_{x}^{\ast 2} (1 - \frac{(v^{\ast})^{2}}{c_r^2}) - \frac{1}{c_r^2}(\mathbf{v^{\ast}}\cdot\mathbf{B^{\ast}})B^{\ast}_{x} v^{\ast}_{x} \\[0.6em]
        m^{\ast}_{y} v^{\ast}_{x} - B^{\ast}_{x} B^{\ast}_{y} (1 - \frac{(v^{\ast})^{2}}{c_r^2}) - \frac{1}{c_r^2}(\mathbf{v^{\ast}}\cdot\mathbf{B^{\ast}})B^{\ast}_{x} v^{\ast}_{y} \\[0.6em]
        m^{\ast}_{z} v^{\ast}_{x} - B^{\ast}_{x} B^{\ast}_{z} (1 - \frac{(v^{\ast})^{2}}{c_r^2}) - \frac{1}{c_r^2}(\mathbf{v^{\ast}}\cdot\mathbf{B^{\ast}})B^{\ast}_{x} v^{\ast}_{z} \\[0.6em]
        v^{\ast}_{x} B^{\ast}_{y} - B^{\ast}_{x} v^{\ast}_{y}\\[0.6em]
        v^{\ast}_{x} B^{\ast}_{z} - B^{\ast}_{x} v^{\ast}_{z}\\[0.6em]
        (e^{\ast} + P^{\ast}_{tot})v^{\ast}_{x} -(\mathbf{v^{\ast}}\cdot\mathbf{B^{\ast}})B^{\ast}_{x} 
    \end{pmatrix}    
\end{equation}
Further on let us use L and R as subscripts for left and right solutions across the contact discontinuity. Six conditions across the contact discontinuity are \\
\begin{align}
    & v^{\ast}_{x,L} = v^{\ast}_{x,R} \quad ; \quad v^{\ast}_{y,L} = v^{\ast}_{y,R} \quad ; \quad v^{\ast}_{z,L} = v^{\ast}_{z,R} \notag\\ & B^{\ast}_{y,L} = B^{\ast}_{y,R} \quad ; \quad B^{\ast}_{z,L} = B^{\ast}_{z,R} \quad ; \quad P^{\ast}_{tot,L} = P^{\ast}_{tot,R}.
\end{align}
For these quantities, suffix L and R is unnecessary. 
From consistency condition eq.~(\ref{u_consist_eqn}), we find that
\begin{align}
    B^{\ast}_{y} = B^{hll}_{y} \quad ; \quad B^{\ast}_{z} = B^{hll}_{z}
\end{align}
 From the fifth and sixth components of the flux consistency condition eq.~(\ref{f_consist_eqn}), we find that
\begin{equation}\label{Bxvy_eqn}
   B^{\ast}_{x} v^{\ast}_{y} = B^{hll}_{y} v^{\ast}_{x} - F^{hll}_{B_{y}} 
\end{equation}
\begin{equation}\label{Bxvz_eqn}
    B^{\ast}_{x} v^{\ast}_{z} = B^{hll}_{z} v^{\ast}_{x} - F^{hll}_{B_{z}}
\end{equation}
Using consistency condition eq.~(\ref{u_consist_eqn}) for $m_{x}$ and $\rho$, we get
\begin{align}\label{mxhll_eqn}
    m^{hll}_{x} = & \ \rho^{hll} v^{\ast}_{x} + \frac{1}{c_r^2}(B^{\ast 2}_{x} + (B^{hll}_{y})^{2} + (B^{hll}_{z})^{2}) v^{\ast}_{x} - \frac{1}{c_r^2}v^{\ast}_{x}(B^{\ast}_{x})^{2} \notag\\ & - \frac{1}{c_r^2} B^{hll}_{y} B^{\ast}_{x} v^{\ast}_{y} - \frac{1}{c_r^2} B^{hll}_{z} B^{\ast}_{x} v^{\ast}_{z}
\end{align}
Substituting terms from eq.~(\ref{Bxvy_eqn}) and eq.~(\ref{Bxvz_eqn}) in the eq.~(\ref{mxhll_eqn}) and rearranging, we get
\begin{equation}\label{vxstar_eqn}
    v^{\ast}_{x} = \frac{m^{hll}_{x} - \frac{1}{c_r^2} B^{hll}_{z} F^{hll}_{B_{z}} - \frac{1}{c_r^2} B^{hll}_{y} F^{hll}_{B_{y}}}{\rho^{hll}}
\end{equation}
Now, $v^{\ast}_{y}$ and $v^{\ast}_{z}$ can be found from eq.~(\ref{Bxvy_eqn}) and eq.~(\ref{Bxvz_eqn}) respectively. 
From flux consistency condition eq.~(\ref{f_consist_eqn}), $\rho^{\ast}$ can be calculated as follows
\begin{equation}
    \rho^{\ast}_{K} = \frac{S_{K} \rho^{hll} - F^{hll}_{\rho}}{S_{K} - v^{\ast}_{x}}
\end{equation}
where K is L or R which stands for left or right.\\
Using formula for normal component of momentum eq.~(\ref{mx_eqn}), we can now find $m^{\ast}_{x,L}$ and $m^{\ast}_{x,R}$. 
Now using Rankine Hugoniot conditions, we find
\begin{equation}\label{mystar_eqn}
    m^{\ast}_{y,K} = \frac{-B^{\ast}_{x}(B^{hll}_{y}(1 - \frac{v^{\ast 2}}{c_r^2}) + \frac{1}{c_r^2}(\mathbf{v^{\ast}}\cdot\mathbf{B^{\ast}})v^{\ast}_{y}) + S_{K} m_{y,K} - F_{m_{y},K}}{S_{K} - v^{\ast}_{x}}
\end{equation}
\begin{equation}\label{mzstar_eqn}
    m^{\ast}_{z,K} = \frac{-B^{\ast}_{x}(B^{hll}_{z}(1 - \frac{v^{\ast 2}}{c_r^2}) + \frac{1}{c_r^2}(\mathbf{v^{\ast}}\cdot\mathbf{B^{\ast}})v^{\ast}_{z}) + S_{K} m_{z,K} - F_{m_{z},K}}{S_{K} - v^{\ast}_{x}}
\end{equation}
where K is L or R which stands for left or right. Here $m_{y,K}$, $m_{z,K}$, $F_{m_{y},K}$ and $F_{m_{z},K}$ are momentum and fluxes at the extreme left or extreme right states. \\
From flux consistency condition eq.~(\ref{f_consist_eqn}) for $m_{x}$, we can write 
\begin{align}
    F^{hll}_{m_{x}} = &\ \frac{(v^{\ast}_{x}-S_{L})m^{\ast}_{x,L}S_{R} +  (S_{R}-v^{\ast}_{x})m^{\ast}_{x,R}S_{L}}{S_{R}-S_{L}} + P^{\ast}_{tot} \notag\\& - B_{x}^{\ast 2} (1 - \frac{(v^{\ast})^{2}}{c_r^2}) - \frac{1}{c_r^2} (\mathbf{v^{\ast}}\cdot\mathbf{B^{\ast}})B^{\ast}_{x} v^{\ast}_{x}
\end{align}
Rearranging, we get
\begin{align}\label{ptotstar_eqn}
     P^{\ast}_{tot} = & F^{hll}_{m_{x}} - \frac{(v^{\ast}_{x}-S_{L})m^{\ast}_{x,L}S_{R} +  (S_{R}-v^{\ast}_{x})m^{\ast}_{x,R}S_{L}}{S_{R}-S_{L}} \notag\\ & + B_{x}^{\ast 2} (1 - \frac{(v^{\ast})^{2}}{c_r^2}) + \frac{1}{c_r^2}(\mathbf{v^{\ast}}\cdot\mathbf{B^{\ast}})B^{\ast}_{x} v^{\ast}_{x}
\end{align}
From Rankine Hugoniot condition for energy, we find
\begin{equation}
    e^{\ast}_{K} = \frac{P^{\ast}_{tot} v^{\ast}_{x} -(\mathbf{v^{\ast}}\cdot\mathbf{B^{\ast}})B^{\ast}_{x} + S_{K} e_{K} - F_{e,K}}{S_{K} - v^{\ast}_{x}}
\end{equation}
where K is L or R which stands for left or right. Here $e_{K}$ and $F_{e,K}$ are energy and energy flux at the extreme left or extreme right states.

\subsection{\texorpdfstring{$B^{\ast}_{x} = 0$}{B*x = 0}} \label{bx_0}
Eq.~(\ref{u_consist_eqn}) and eq.~(\ref{f_consist_eqn}) provide 14 relations. Two additional conditions come by imposing continuity of total pressure (tangential discontinuity). This gives us a freedom of 16 independent unknowns, 8 per state. Fluxes now have no transverse velocity terms. Thus we only have following unknowns that can be calculated:
\begin{equation}
    \{\rho^{\ast}, v^{\ast}_{x}, B^{\ast}_{y}, B^{\ast}_{z}, m^{\ast}_{y}, m^{\ast}_{z}, e^{\ast}, P^{\ast}_{tot} \}
\end{equation}
The normal component of momentum is not an independent variable, it is equal to
\begin{equation}\label{mx_deg_eqn}
    m^{\ast}_{x} = \rho^{\ast} v^{\ast}_{x} + \frac{1}{c_r^2}(B^{\ast})^{2} v^{\ast}_{x}
\end{equation}
Thus the state vector solution to Riemann problem is written as 
\begin{equation}
    \mathbf{U^{\ast}} = (\rho^{\ast},m^{\ast}_{x}, m^{\ast}_{y},m^{\ast}_{z},B^{\ast}_{y}, B^{\ast}_{z},e^{\ast})^{t}
\end{equation}
while flux vector is
\begin{equation}
    \mathbf{F^{\ast}} = 
    \begin{pmatrix}
        \rho^{\ast} v^{\ast}_{x}\\[0.6em]
        m^{\ast}_{x} v^{\ast}_{x} + P^{\ast}_{tot} \\[0.6em]
        m^{\ast}_{y} v^{\ast}_{x} \\[0.6em]
        m^{\ast}_{z} v^{\ast}_{x} \\[0.6em]
        v^{\ast}_{x} B^{\ast}_{y} \\[0.6em]
        v^{\ast}_{x} B^{\ast}_{z} \\[0.6em]
        (e^{\ast} + P^{\ast}_{tot})v^{\ast}_{x} 
    \end{pmatrix}    
\end{equation}
Further on let us use L and R as subscripts for left and right solutions across the contact discontinuity. Two conditions across the contact discontinuity 
\begin{align}
    v^{\ast}_{x,L} = v^{\ast}_{x,R} \quad ; \quad P^{\ast}_{tot,L} = P^{\ast}_{tot,R}
\end{align}
For these quantities, suffix L and R is unnecessary. Using Rankine Hugoniot jump conditions, we find 
\begin{equation}
    A^{\ast}_{K} = A_{K}\frac{(S_K -v_{x,K})}{(S_{K} - v^{\ast}_{x})}
\end{equation}
where K is L or R which stands for left or right and $A \equiv \{\rho^{\ast}, m^{\ast}_{y},m^{\ast}_{z},B^{\ast}_{y}, B^{\ast}_{z}\}$.
From the consistency condition eq.~(\ref{u_consist_eqn}) and eq.~(\ref{f_consist_eqn}),
we can also use
\begin{equation}\label{general_deg_eqn}
    A^{\ast}_{K} = \frac{S_{K} A^{hll} - F^{hll}_{A}}{S_{K} - v^{\ast}_{x}}
\end{equation} 
for calculating $A \equiv \{\rho^{\ast}, m^{\ast}_{y},m^{\ast}_{z},B^{\ast}_{y}, B^{\ast}_{z}\}$.
Using consistency condition eq.~(\ref{u_consist_eqn}) and formula for normal component of momentum eq.~(\ref{mx_deg_eqn}), we get
\begin{equation}\label{mxhll_deg_eqn}
    m^{hll}_{x} = v^{\ast}_{x} \left(\rho^{hll} + \frac{1}{c_r^2} \frac{(v^{\ast}_{x}-S_{L})B^{\ast 2}_{L} +  (S_{R}-v^{\ast}_{x})B^{\ast 2}_{R}}{S_{R}-S_{L}} \right)
\end{equation}
Substituting terms for $B^{\ast}_{y,K}$ and $B^{\ast}_{z,K}$ from eq.~(\ref{general_deg_eqn}) in the above eq.~(\ref{mxhll_deg_eqn}) and rearranging we get
\begin{equation}\label{vxstar_root_deg_eqn}
    e(v^{\ast}_{x})^{3} + f(v^{\ast}_{x})^{2} + g(v^{\ast}_{x}) + h = 0
\end{equation}
where
\begin{equation*}
    e = c_r^{2}\rho^{hll}
\end{equation*}
\begin{align*}
    f = & \quad 2(F^{hll}_{B_{y}} B^{hll}_{y} + F^{hll}_{B_{z}} B^{hll}_{z}) - c_r^{2} m^{hll}_{x} \\& - (S_{L} + S_{R})(c_r^{2}\rho^{hll} + (B^{hll}_{y})^{2} + (B^{hll}_{z})^{2})
\end{align*}
\begin{align*}
    g = & \quad S_{L} S_{R}(c_r^{2}\rho^{hll} + (B^{hll}_{y})^{2} + (B^{hll}_{z})^{2}) + c_r^{2}m^{hll}_{x}(S_{R} + S_{L}) \\ & - ((F^{hll}_{B_{y}})^{2} + (F^{hll}_{B_{z}})^{2})
\end{align*}
\begin{equation*}
    h = -c_r^{2} m^{hll}_{x} S_{R} S_{L}
\end{equation*}
From eq.~(\ref{vxstar_root_deg_eqn}), we need to find the real root of $v^{\ast}_{x}$. After calculating $v^{\ast}_{x}$, we can find $A \equiv \{\rho^{\ast}, m^{\ast}_{y},m^{\ast}_{z},B^{\ast}_{y}, B^{\ast}_{z}\}$ for left and right states from eq.~(\ref{general_deg_eqn}).\\
From the formula for normal component of momentum eq.~(\ref{mx_deg_eqn}), we can now find $m^{\ast}_{x,L}$ and $m^{\ast}_{x,R}$. 
From flux consistency condition eq.~(\ref{f_consist_eqn}), we can now calculate
\begin{equation}\label{ptot_deg_eqn}
     P^{\ast}_{tot} = F^{hll}_{m_{x}} - \frac{(v^{\ast}_{x}-S_{L})m^{\ast}_{x,L}S_{R} +  (S_{R}-v^{\ast}_{x})m^{\ast}_{x,R}S_{L}}{S_{R}-S_{L}} 
\end{equation}

From Rankine Hugoniot condition for energy, we find
\begin{equation}\label{e_deg_eqn}
    e^{\ast}_{K} = \frac{P^{\ast}_{tot} v^{\ast}_{x} + S_{K} e_{K} - F_{e,K}}{S_{K} - v^{\ast}_{x}}
\end{equation}
where K is L or R which stands for left or right. Here $e_{K}$ and $F_{e,K}$ are energy and energy flux at the extreme left or extreme right states.

\subsection{Remarks}
We highlight certain important remarks below concerning the implementation and use of the HLLC solver.:
\begin{itemize}
    \item The cubic eq.~\ref{vxstar_root_deg_eqn} is solved using Cardano's formula to find $v_x^\ast$. For the cubic equation $ex^3 + fx^2 + gx+ h$,
    $e \neq 0$ since it has $\rho^{hll}$. The discriminant $Z = (q^2 / 4) + (p^3/27)$ is calculated using $q = (2f^3 - 9efg + 27e^2h) / (27e^3)$ and $p=(3eg - f^2) / (3e^2)$. If $Z>0$, the equation has one real root, which is the $v_x^\ast$. However, if $Z<0$, the equation has three distinct real roots. In this case, we deem any of the $3$ roots to be valid only if they are in the range ($S_{L},S_{R}$). If $2$ or $3$ roots are found to be valid, then the root closest to $v_{x,\rm guess} = m_{x}^{hll}/(\rho^{hll}+(1/c_r^2)((B_y^{hll})^2 + (B_z^{hll})^2))$ (motivated from eq.~\ref{mxhll_deg_eqn}) is selected to be $v_{x}^{\ast}$. If $Z=0$, the equation has either two identical real roots and a distinct real root or three identical real roots. In this case as well, we check the range ($S_{L},S_{R}$) and the root closest to $v_{x,\rm guess}$ to find $v_{x}^{\ast}$. In all the tests performed in this work, we find that $Z<=0$, and from the three distinct real roots, the valid root and the root closest to $v_{x,\rm guess}$ is selected. 
    \item When \(B_x^\ast \rightarrow 0\), the tangential velocities obtained from Eqs.~(\ref{Bxvy_eqn}) and (\ref{Bxvz_eqn}) become unbounded. This limitation of the HLLC solver was also highlighted by \cite{mignone_bodo_2006} in the context of RMHD. This discrepancy occurs because in the \(B_x^\ast \rightarrow 0\) limit, the contact wave, Alfv\'en waves and slow waves travel at the fluid speed thus making $B_{y}$ and $B_{z}$ discontinuous across the contact wave. To overcome this issue, we have employed a numerical fix by using a threshold for the dimensionless \(B_x^\ast\). For \(|B_x^\ast| > 10^{-6}\), we employ the expressions corresponding to Case \(B_x^\ast \neq 0\), whereas for \(|B_x^\ast| \leq 10^{-6}\), we use the expressions derived for Case \(B_x^\ast = 0\). When $|B_{x}^\ast|$ is small but slightly larger than $10^-6$, the Case \(B_x^\ast \neq 0\) may yield an unphysical velocity, such that $(v_x^\ast)^2 + (v_y^\ast)^2 + (v_z^\ast)^2 > 1.0$. In such instances, we switch to the HLL solver. 
\end{itemize}

\section{Wave speed comparison}\label{wave_speed_tests}

\begin{figure*}
\includegraphics[width=0.9\linewidth]{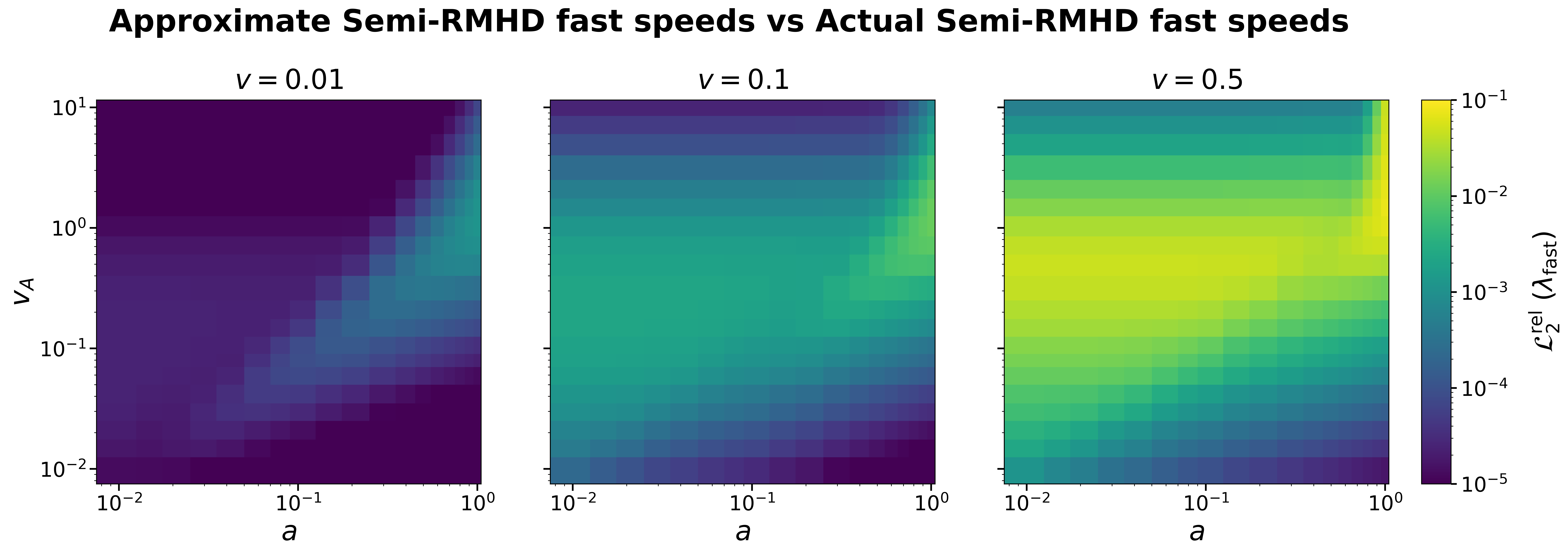}
\caption{$\mathcal{L}^{\rm rel}_2$ (eq.~\ref{L2}) for the fast wave speeds to compare actual Semi-RMHD wave speeds and approximate Semi-RMHD wave speeds are displayed here. The comparison is done using a colormap of $\mathcal{L}^{\rm rel}_2$ for a range of parameters $V_A$ ($0.01-10$) and $a$ ($0.01-1$). Three different colormaps for $v=0.01$ (left), $v=0.1$ (middle) and $v=0.5$ (right) are plotted here to explore the variation of the differences between the solutions with $v$.}
\label{fast_diff}
\end{figure*}

Since, the HLL and the HLLC solvers just use the fast wave speeds, we will make a comparison of the fast wave speed of the complete Semi-RMHD system (without ignoring $(1/c^2)\mathbf{v}(\mathbf{\nabla \cdot E})$ term) with the approximate fast wave speed suggested by \cite{Gombosi_2002} for Semi-RMHD in different physical parameter regimes. We have calculated the eigenvalues of the complete Semi-RMHD characteristic matrix using \textit{linalg.eigvals} from python module SCIPY \citep{2020SciPy-NMeth}. The fast wave speed comparisons have been plotted in Fig.~\ref{fast_diff} and the comparisons have been done using $\mathcal{L}^{\rm rel}_2$ of the fast wave speeds ($c_r=1$). The approximate wave speeds appear to perform satisfactorily in the physical parameter range in which Semi-RMHD is valid.

\begin{figure}    
\includegraphics[width=0.98\linewidth]{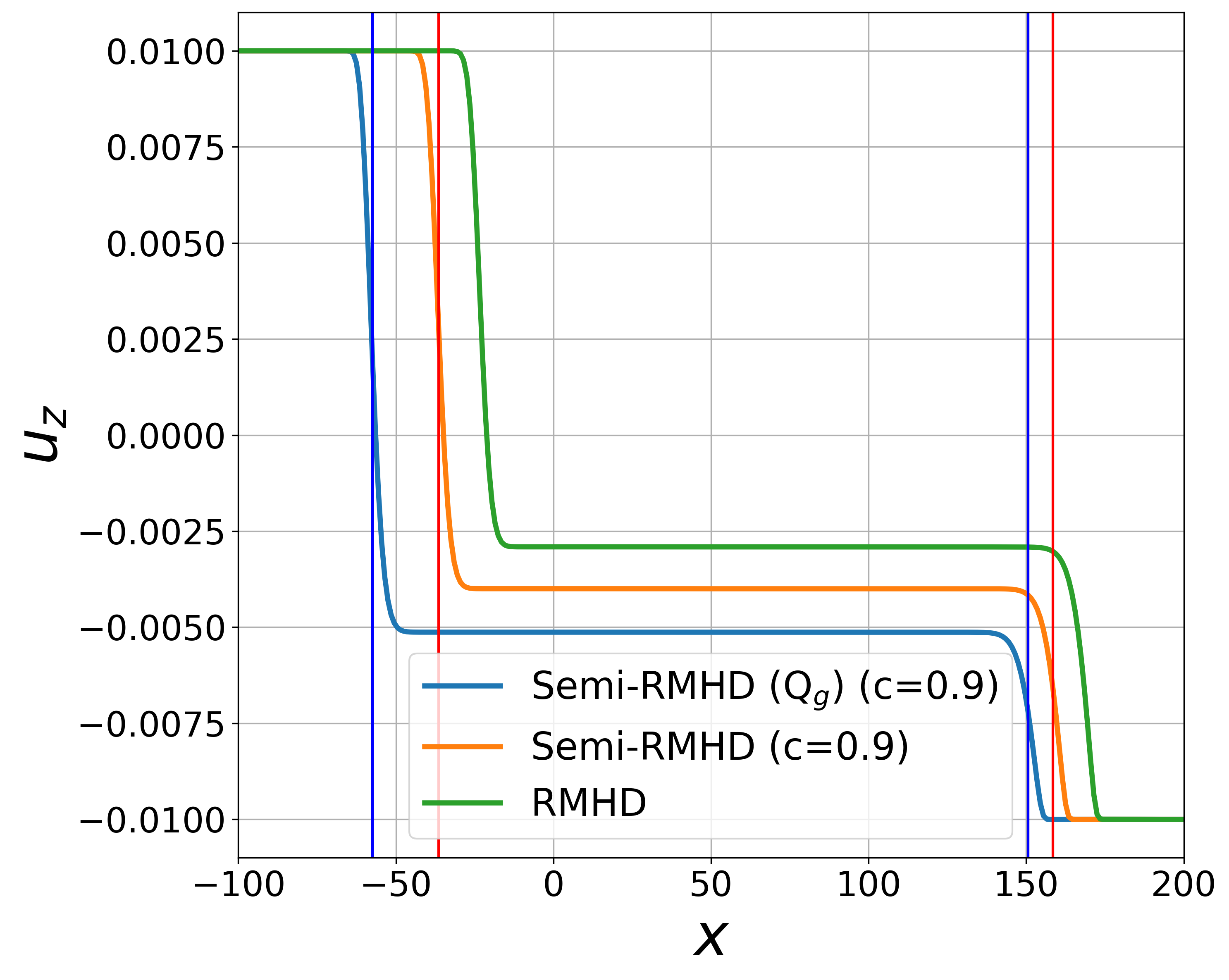}
\caption{Figure shows the solutions for the Alfv\'en wave test (see Sec.~\ref{sec.Alfven}) at time $t=200$. Both the Semi-RMHD solutions use the approximate fast wave speeds derived by \protect\cite{Gombosi_2002}. The solutions for the Semi-RMHD equations with $c_r=0.9$, and with $Q_g$ and $Q$  source terms, are presented in blue and orange respectively. The blue vertical lines predicts the positions of the Alfv\'en wave correctly using the eigenvalues [Eq.~(\ref{eq.Alfven})] for Semi-RMHD equations with source term $Q_g$. The red vertical lines predicts the positions of the Alfv\'en wave correctly using the eigenvalues for the actual Semi-RMHD equations with source term $Q$.}
\label{alf_wave_comp_gomb}
\end{figure}

Using the approximate fast wave speeds as leftmost or the rightmost wave speeds for Semi-RMHD, the Alfv\'en wave test is performed for three different cases with the initial conditions of the setup suggested by \cite{Gombosi_2002}. The results plotted after time $t=200$ are displayed in Fig.~\ref{alf_wave_comp_gomb}. The three cases are
\begin{itemize}
    \item Semi-RMHD with the source term from eq.~(\ref{mod_source_term}) with $c_r=0.9$ and using approximate fast wave speeds.
    \item Semi-RMHD with the source term from eq.~(\ref{source_term}) with $c_r=0.9$ and using approximate fast wave speeds.
    \item RMHD
\end{itemize}
The positions of the Alfv\'en waves using the analytical Alfv\'en wave speeds derived by \cite{Gombosi_2002} by ignoring the $\mathbf{E(\nabla \cdot E)}$ term are indicated in Fig.~\ref{alf_wave_comp_gomb} using blue vertical lines. They match the wave positions of the Semi-RMHD Alfv\'en wave solutions using the $Q_g$ (eq.~\ref{mod_source_term}) source term. This is expected as the $Q_g$ source term deliberately ignores the $\mathbf{E(\nabla \cdot E)}$ term. The positions of the Alfv\'en waves using the Alfv\'en wave speeds calculated for the actual Semi-RMHD system by including the $\mathbf{E(\nabla \cdot E)}$ term are indicated in Fig.~\ref{alf_wave_comp_gomb} using red vertical lines. They match the wave positions of the Semi-RMHD Alfv\'en wave solutions using the $Q$ (eq.~\ref{source_term}) source term, regardless of the reason that the approximate fast wave speeds were used. Thus, we use and recommend the source term $Q$ from eq.~(\ref{source_term}) (which includes the $\mathbf{E(\nabla \cdot E)}$ terms) for all the tests in the paper, since it models the Alfv\'en solutions relatively better. This is also evident in the fact that the Semi-RMHD $Q$ solutions (orange lines) are closer to the RMHD solutions (green lines) than the Semi-RMHD $Q_g$ solutions.

\section{Stationary charged vortex}\label{stationary_charged_vortex}

Solution is described in cylindrical coordinates ($r,\phi,z$) with constant density, velocity $\mathbf{v} = (0,v_{\phi},0)$, Magnetic field $\mathbf{B}=(0,0,B_z)$ and thus $E_r = - v_{\phi}B_z$. Only a radial dependence is assumed, thus the equations that need to be solved are just  
\begin{equation}\label{p_der}
\frac{\partial P}{\partial r} = \frac{w \gamma^2 v_{\phi}^2}{r},
\end{equation}
and 
\begin{equation}\label{H_sq_der}
\frac{\partial H^2}{\partial r} = \frac{2}{r} E_r^2,
\end{equation}

where, $H^2(r) = B_z^2(r) - E_r^2(r)$. The $H^2(r)$ function can be chosen arbitrarily provided the following conditions are met: (i) $H^2(r) > 0$, guarantees subluminal velocity (ii) $\left.\frac{\mathrm{d}H^2(r)}{\mathrm{d}r}\right|_{r = 0} \ge 0$ ensures $E_r^2 \ge 0$. The equality sign holds at $r = 0$ where the electric field must vanish. A simple form chosen by \cite{mignone_2019} was
\begin{equation}\label{H_form}
H^2(r) \equiv B_z^2 - E_r^2 = 1 - \frac{q_0^2}{4} \frac{1}{r^2 + 1},
\end{equation}

where $q_0$ is the charge at $r = 0$. Using eq.~(\ref{H_form}), $E_r$ can be
found by differentiating $H^2(r)$ with respect to $r$ (eq.~\ref{H_sq_der}), $B_z$ and $v_\phi$ follow from eq.~(\ref{H_form}) and the ideal condition while gas
pressure can be obtained by solving the differential eq.~(\ref{p_der}).

The final result is:
\begin{equation}\label{vortex_soln_rmhd}
\begin{cases}
(E_r)_R = \dfrac{q_0 r}{2(r^2 + 1)}, \\[12pt]
(B_z)_R = \dfrac{\sqrt{(r^2 + 1)^2 - q_0^2 / 4}}{r^2 + 1}, \\[12pt]
(v_\phi)_R = -\dfrac{q_0 r}{2\sqrt{(r^2 + 1)^2 - q_0^2 / 4}}, \\[12pt]
(P)_R = -\dfrac{\rho}{\Gamma_1} + \left(P_0 + \dfrac{\rho}{\Gamma_1}\right) \left[ \dfrac{4r^2 + 4 - q_0^2}{(r^2 + 1)(4 - q_0^2)} \right]^{\Gamma_1 / 2}, 
\end{cases}
\end{equation}
where $\Gamma_1 = \dfrac{\Gamma}{\Gamma - 1}$. Here $P=P_0$ is the pressure at $r=0$.


\bsp	
\label{lastpage}
\end{document}